\documentclass{article} 
\usepackage{iclr2027_conference,times}

\usepackage{amsthm}
\usepackage{listings}
\usepackage{xcolor}
\usepackage{wrapfig}

\usepackage{bbm}

\definecolor{codegreen}{rgb}{0,0.6,0}
\definecolor{codegray}{rgb}{0.5,0.5,0.5}
\definecolor{codepurple}{rgb}{0.58,0,0.82}
\definecolor{backcolour}{rgb}{0.95,0.95,0.92}

\lstdefinestyle{mystyle}{
    backgroundcolor=\color{backcolour},   
    commentstyle=\color{codegreen},
    keywordstyle=\color{magenta},
    numberstyle=\tiny\color{codegray},
    stringstyle=\color{codepurple},
    basicstyle=\ttfamily\footnotesize,
    breakatwhitespace=false,         
    breaklines=true,                 
    captionpos=b,                    
    keepspaces=true,                 
    numbers=left,                    
    numbersep=5pt,                  
    showspaces=false,                
    showstringspaces=false,
    showtabs=false,                  
    tabsize=2
}

\usepackage{
aliascnt
}

\theoremstyle{definition}

\newtheorem{theorem}{Theorem}[section]

\newaliascnt{proposition}{theorem}
\newtheorem{proposition}[proposition]{Proposition}
\aliascntresetthe{proposition}

\newaliascnt{definition}{theorem}
\newtheorem{definition}[definition]{Definition}
\aliascntresetthe{definition}

\newtheorem{remark}[theorem]{Remark}

\newtheorem{lemma}[theorem]{Lemma}

\newtheorem{example}[theorem]{Example}
\newtheorem{corollary}[theorem]{Corollary}

\usepackage{soul}
\usepackage{enumitem}
\usepackage{quiver}
\usepackage{adjustbox}
\usepackage{multirow}
\usepackage{wrapfig}
\usepackage{subcaption}
\usepackage{caption}
\usepackage{rotating}      
\usepackage{bigdelim}      

\usepackage{amsmath, tikz}

\usepackage{bbold}

\usetikzlibrary{positioning, quotes}
\usetikzlibrary{calc}
\usepackage{xcolor}

\usepackage{algorithm}
\usepackage[noend]{algpseudocode}
\usepackage[normalem]{ulem}
\usepackage{wrapfig}

\usepackage[textsize=scriptsize,linecolor=orange!40, backgroundcolor=yellow!15, bordercolor=orange!40]{todonotes}

\usepackage{mathtools} 

\usepackage{tcolorbox}
\usepackage{colortbl}
\tcbuselibrary{skins}
\definecolor{lb}{RGB}{31,119,180}

\tcbset{tab2/.style={enhanced,fonttitle=\bfseries,
colback=white,colframe=gray,colbacktitle=white,
coltitle=black,center title}}

\newtcolorbox{resbox}{
    standard jigsaw,
    opacityback=0,
    boxrule=1pt,
    top=0.9ex,
    bottom=0.9ex,
    colbacktitle=circTeal!12!white,
    colframe=circTealDark
}

\definecolor{circTealDark}{RGB}{43,112,102}
\definecolor{circTeal}{RGB}{72,157,149}
\definecolor{circTealLight}{RGB}{235,247,245}
\definecolor{circTealVeryLight}{RGB}{246,251,250}
\definecolor{circOrange}{RGB}{201,105,42}
\definecolor{circRule}{RGB}{190,214,210}

\tcbset{
overviewtable/.style={
    enhanced,
    tabularx={>{\raggedright\arraybackslash}X
              >{\raggedleft\arraybackslash}p{0.19\linewidth}},
    boxrule=0.7pt,
    arc=1.2mm,
    colback=white,
    colframe=circTealDark,
    colbacktitle=circTealDark,
    coltitle=white,
    fonttitle=\bfseries,
    left=1.2mm,
    right=1.2mm,
    top=0.8ex,
    bottom=0.8ex,
    title={},
    borderline west={2.2pt}{0pt}{circTealDark},
}
}

\newcommand{\overviewgroup}[1]{%
    \rowcolor{circTealLight}
    \multicolumn{2}{l}{%
        \textcolor{circTealDark}{\bfseries #1}}%
}

\newcommand{\overviewref}[1]{%
    \bfseries #1}

\definecolor{lb}{RGB}{31,119,180}
\usepackage{booktabs}       
\usepackage{tcolorbox}
\usepackage{tabularx}
\usepackage{colortbl}
\tcbuselibrary{skins}

\usepackage{adjustbox}

\usepackage{wrapfig}

\usepackage[colorlinks=True, linkcolor=lb, citecolor=teal]{hyperref}

\tcbset{tab2/.style={enhanced,fonttitle=\bfseries,
colback=white,colframe=gray,colbacktitle=white,
coltitle=black,center title}}

\usepackage{tikz}
\usetikzlibrary{positioning, quotes}

\usepackage{amsmath,amsfonts,bm}

\def\eqref#1{equation~\ref{#1}}

\def\1{\bm{1}}

\DeclareMathAlphabet{\mathsfit}{\encodingdefault}{\sfdefault}{m}{sl}
\SetMathAlphabet{\mathsfit}{bold}{\encodingdefault}{\sfdefault}{bx}{n}

\DeclareMathOperator*{\argmin}{arg\,min}

\def\Rbb{{\mathbb{R}}}
\def\Cbb{{\mathbb{C}}}
\def\Zbb{{\mathbb{Z}}}
\def\Hbb{{\mathbb{H}}}

\usepackage{hyperref}
\usepackage{url}

\def\ztitle{Circular Topological Transforms: \\
Geometric Chirality {\em with} Completeness}
\title{\ztitle}

\author{Jorge Luiz Franco$^{1,2,*}$, Mattie Ji$^{3,}$\thanks{Equal Contributions.},$\ $ Indradyumna Roy$^{2}$,  Vikas Garg$^{2,4}$ \\
$^1$Universidade de São Paulo, $^2$Aalto University, $^3$University of Pennsylvania, $^4$YaiYai Ltd.\\
\texttt{jorge.luiz@usp.br},\qquad \texttt{mji13@sas.upenn.edu},\\ \texttt{indradyumna.roy@aalto.fi},\qquad \texttt{vgarg@csail.mit.edu}
}

\iclrfinalcopy 
\begin{document}

\maketitle

\begin{abstract}
Geometric graphs such as point clouds, 3D shapes, and molecular conformations require representations that are both (1) \emph{$\operatorname{SE}(n)$-complete}, that representations agree if and only if they differ only by translations and rotations, and (2) \emph{chirality-aware}, that distinct geometries and their mirror images remain distinguishable. Existing approaches do not provide both properties at scale. Many $\operatorname{SE}(n)$-invariant geometric networks are limited by geometric Weisfeiler--Leman expressivity and capture chirality only locally, while popular topological directional transforms, such as the persistent homology transform (PHT), are injective (can distinguish any shape), but therefore not $\operatorname{SE}(n)$-complete. In this work, we propose \emph{Circular Topological Transforms} (CIRCUiT), a principled methodology that turns admissible injective directional transforms such as the PHT to be both $\operatorname{SE}(n)$-complete and chirality-aware on shape classes admitting an equivariant frame. Our construction organizes directional information into ordered circular scans invariant to proper rotations, whereas reflections reverse the scan on appropriate discretizations. We also show that two naive approaches (group averaging and best-directions canonicalization) to symmetrizing directional transforms will fail to detect chirality. Applying our methodology to the PHT, \textsc{Circ-PHT} achieves perfect chirality-sensitive retrieval on multiple molecular benchmarks and captures long-range chirality across all tested graph distances without the increase in graph density required by the evaluated equivariant transformer. Code is available at \url{https://github.com/Aalto-QuML/Circuit}.
\end{abstract}

\section{Introduction}
\label{sec:intro}

Geometric graphs represent molecular conformations
\citep{gasteiger2020directional,atz2021geometric}, physical systems
\citep{sanchez2020learning,satorras2021egnn}, point clouds
\citep{wang2019dynamic}, and 3D shapes \citep{monti2017geometric,bronstein2017geometric}
through Euclidean coordinates \citep{bronstein2021geometric,joshi2023expressive}.
Their representations should be \emph{complete} (distinguishing shapes
not related by translations and proper
rotations) and \emph{chirality-aware} (distinguishing mirror images). 
Chirality is essential in domains such as stereochemistry (enantiomer
bioactivity and toxicity; \citealp{nguyen2006chiral,gainski2023chienn,dumitrescu2025fmg})
and shape analysis (differentiating mirrored parts;
\citealp{wang2025chi,roell2024differentiable}).
More broadly, many $n$-body physical systems exhibit
$\operatorname{SE}(3)$ symmetry \citep{sanchez2020learning,satorras2021egnn}.
We therefore seek $\operatorname{SE}(3)$-invariant representations that
preserve completeness and chirality.

\begin{wrapfigure}{r}{0.30\columnwidth}
    \vspace{-2\baselineskip}
    \centering
    \includegraphics[width=\linewidth]{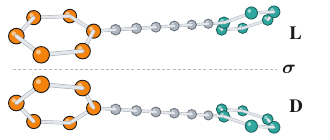}
    \caption{Long-range chirality from two achiral groups.}
    \label{fig:motrange}
    \vspace{-1.2\baselineskip}
\end{wrapfigure}

Chirality can arise from geometric arrangements of varying spatial extent
\citep{cahn1966specification,eliel1994stereochemistry}.
In \emph{central chirality}, handedness depends on the arrangement
of a vertex's immediate neighbours, whereas in \emph{axial}, \emph{planar}, and
\emph{helical chirality}, it depends on the relative orientation of
potentially distant substructures that may themselves be achiral.
We term these \emph{local} and \emph{long-range chirality},
respectively. In Figure~\ref{fig:motrange}, two achiral terminal groups
determine molecular handedness across a bridge, as in allenes and
atropisomers. Increasing their separation makes chirality dependent
on geometric information beyond local neighbourhoods.
Thus, representations must be \emph{reflection-sensitive} and, for
long-range chirality, \emph{capture
global geometry}. Existing representations satisfy these requirements only partially.

\begin{wrapfigure}{l}{0.4\columnwidth}
    \vspace{-2.2\baselineskip}
    \centering
    \includegraphics[width=\linewidth]{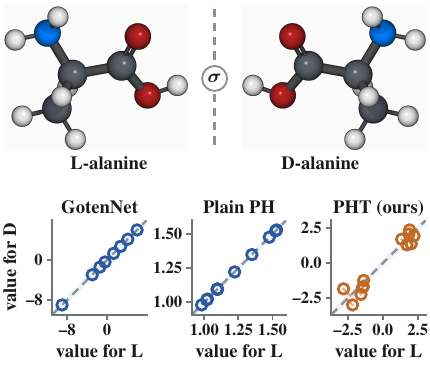}
    \vspace{-1.5\baselineskip}
    \caption{Descriptors of D- versus L-alanine. Only PHT distinguishes them.}
    \label{fig:motchiral}
    \vspace{-1.2\baselineskip}
\end{wrapfigure}

\textbf{Where current geometric descriptors fall short.}
Geometric neural networks encode spatial information and symmetry,
but face three limitations.
\emph{Reflection sensitivity.}
Coordinate-free message-passing networks often  cannot detect geometric chirality (see \cite{gainski2023chienn} for more discussions), while $\operatorname{E}(3)$-invariant models (EGNN, \citealp{satorras2021egnn}; GotenNet,
\citealp{aykent2025gotennet}) conflate mirror images by construction
(Figure~\ref{fig:motchiral}).
\emph{Completeness.}
$\operatorname{SE}(3)$-equivariant models (AlphaFold2,
\citealp{jumper2021highly}; EquiformerV2,
\citealp{liao2024equiformerv2}) can distinguish mirror images,
but equivariance alone does not guarantee completeness,
as illustrated by the geometric WL hierarchy
\citep{joshi2023expressive}. Recent work by \citet{li2025completenessinvariantgeometricdeep} establishes $\mathrm{SE}(3)$-completeness for point clouds through GeoNGNN-C, under assumptions including fully connected distance graphs and injective intermediate functions.
\emph{Global geometry.}
Radius-cutoff architectures access distant vertices through
successive local interactions, introducing information bottlenecks
\citep{alon2020bottleneck}.
Increasing the cutoff can substantially increase graph
density and computational cost, incur over-squashing
\citep{li2024long}, and require prior knowledge of the
spatial range (Section~\ref{sec:exp-results}).

\vspace{-5pt}
\paragraph{Where current topological descriptors fall short.}
Persistent homology (PH) from topological data analysis (TDA) captures multiscale topological features
such as components, loops, and voids
\citep{edelsbrunner2012persistent}.
PH-based descriptors have previously been used to augment the expressivity of
graph representations
(PersLay, \citealp{carriere2020perslay};
RePHINE, \citealp{immonen2023rephine};
SpectRe, \citealp{ji2025graph}).
However, these discard Euclidean geometry.
\emph{Directional transforms} instead preserve geometry by computing
topological descriptors along viewing directions on the shape.
The persistent homology transform (PHT) and Euler characteristic
transform (ECT) \citep{turner2014fmht} are canonical examples.
They are injective on suitable shape classes
\citep{turner2014fmht,Ghrist2018,CurryMukherjeeTurner2022},
capture global geometry, and distinguish mirror images
(Figure~\ref{fig:motchiral}). However, as noted in \cite{munch2025invitation}, due to their complete injectivity, PHT and ECT require shape alignments prior to being used in learning pipelines. There have been existing approaches to address this \citep{CurryMukherjeeTurner2022, marsh2024detecting, paik2023invariantrepresentationsembeddedsimplicial}. However, the constructions considered there either do not detect reflections or do not establish completeness modulo proper rigid motions. In contrast, our goal is to provide a general framework for constructing $\operatorname{SE}(n)$-complete representations from admissible injective directional transforms on broad classes of shapes beyond point clouds, without requiring message passing on fully connected graphs. We provide a more detailed comparison with prior work in Appendix~\ref{app:related}.

\begin{figure}[t]
    \centering
    \input{table}
    \vspace{-13pt}
    \caption{Overview of the theoretical results, each linked to its section.}
    \label{fig:overview}
    \vspace{-20pt}
\end{figure}

\vspace{-10pt}
\paragraph{Contributions.}
We introduce \emph{circular topological transforms} that are
$\operatorname{SE}(n)$-invariant, complete, and chirality-aware. Translation invariance can be achieved by centering the shape
(see Section~\ref{sec::background} and Appendix~\ref{app:translation}).
As this is a standard reduction, our main focus is on rotations
and directional information. We summarize the theoretical results in Figure~\ref{fig:overview} and leave proofs and additional details to the Appendix. The outline of our contributions is as follows:

\begin{enumerate}[leftmargin=*,label=\textbf{(\arabic*)},nosep,itemsep=1pt]
\item \textbf{Limits of naive invariantization.}
We theoretically characterize two initial approaches that fail in Section~\ref{sec::naive}.
Rotation averaging collapses directional height functions to constants, while best-directions canonicalization of $\operatorname{O}(n)$-equivariant transforms discards handedness.

\item \textbf{Chirality-preserving.}
In response to these limitations, we construct a shape-induced directional transform (Definition~\ref{def::circle_method}) that removes dependence on proper rotations, while reflections are not thrown away. We scan the transform along labelled, oriented circles.
The ordered scans are invariant to proper rotations and, on appropriate discretizations, reverse under reflections (Theorems~\ref{thm::h_invariance} and~\ref{thm::chiral_detection}).

\item \textbf{Completeness under finite sampling.}
For admissible directional transforms (Definition~\ref{def::admissible}) and equivariant frames, we show equidistributed finite scans eventually separate any fixed pair of shapes in distinct rotational orbits (Theorem~\ref{thm::completeness}). Applying this to PHT, ECT, and the Betti curve transform (BCT) gives training-free descriptors \textsc{Circ-PHT},
\textsc{Circ-ECT}, and \textsc{Circ-BCT}.

 \item \textbf{Empirical validation.} Section \ref{sec:exp-results} discusses the experimental results.
\textsc{Circ-PHT} achieves perfect chirality-aware retrieval on 4
molecular datasets using only three directions on a single circle after frame construction. On a long-range chirality task, \textsc{Circ}-PHT achieves perfect accuracy across all tested graph distances, whereas EquiformerV2 \citep{liao2024equiformerv2} exhibits a strong dependence on graph connectivity and requires a substantially denser neighbourhood graph to achieve comparable performance in our experiments. In zero-shot stereoisomer separation, it compares favorably with several equivariant and pretrained baselines. Furthermore, \textsc{Circ-PHT} may serve as a complementary geometric descriptor for existing molecular representations.
\end{enumerate}

\section{Background and Preliminaries}\label{sec::background}

We write $\mathcal{S}$ for a class of shapes embedded in
$\mathbb{R}^n$, and $X\in\mathcal{S}$ for an individual shape.
Examples include finite point clouds and embedded simplicial complexes.
A geometric graph is obtained by equipping the vertices of a graph
$G=(V,E)$ with coordinates in $\mathbb{R}^n$ and edges between coordinates.

We use $O(n)$ to denote the orthogonal group for orthogonal matrices on $\Rbb^n$ and $SO(n) \subseteq O(n)$ for the subgroup of special orthogonal matrices. A matrix in $\operatorname{SO}(n)$ is a rotation, while a matrix in  $\operatorname{O}(n) \setminus \operatorname{SO}(n)$ is orientation-reversing and contributes to chirality. Much of our discussions will extend to a general class of shapes defined as follows.
\begin{definition}\label{def::shapes}
A class of \textbf{shapes} is a collection $\mathcal{S}$ of non-empty compact subsets of $\Rbb^n$ such that whenever $X \in \mathcal{S}$, $A \in O(n)$ and $v \in \Rbb^n$, the shape $A \cdot X + v$ is in $\mathcal{S}$.
\end{definition}

Suppose $\mathcal{S}$ is the collection of embedded finite graphs (call this $\mathcal{S}^{\operatorname{graph}}$) or embedded finite simplicial complexes (call this $\mathcal{S}^{\Delta}$). A shape $X$ here has vertices
$x_1,\ldots,x_N\in\mathbb{R}^n$, and we can center $X$ by subtracting the average vector of all vertices on $X$. When $\mathcal{S}$ is a class of shapes in general, it is less obvious if we could always do this. In Appendix~\ref{app:translation}, we show that this is always possible.

Thus, unless stated otherwise, we can center a shape $X \in \mathcal{S}$ to the origin in a pre-processing step. This will settle the translation-invariant part of the story, and we focus on building rotation-invariant (invariant to $SO(n)$) and chirality-sensitive (sensitive to $O(n) \setminus SO(n)$) architectures.

\textbf{Topological Descriptors.} The topological descriptors we use here are homology, Betti numbers, and the Euler characteristic. We briefly mention them and refer to \cite{hatcher2002algebraic} for more details.
\begin{definition}
Given any shape $Y \in \mathcal{S}^{\Delta}$ and $k \geq 0$, its \textbf{$k$-th homology} $H_k(Y)$ is a $\Zbb/2$-vector space with a basis given by, roughly, the collection of $k$-dimensional holes in $Y$. The dimension of $H_k(Y)$, denoted $\beta_k(Y)$ is called the \textbf{$k$-th Betti number} of $Y$. The \textbf{Euler characteristic} of $Y$ is the alternating sum $\chi(Y) \coloneqq \sum_{k=0}^{\dim Y} (-1)^k (\#$ $k$-simplices in $Y$).
\end{definition}

\begin{example}
When $Y$ is a graph, $\beta_0(Y)$ is the number of connected components in $Y$, $\beta_1(Y)$ is the number of independent cycles in $Y$, $\beta_k(Y) = 0$ for $k \geq 2$, and $\chi(Y) = |V(Y)| - |E(Y)|$.
\end{example}

A guiding principle from TDA is to examine a shape not at a fixed snapshot but rather how topological features evolve across time. This evolution of shape is described by a filtration.
\begin{definition}
A filtration of $X$ is a family $\{X_{t}\}_{t \in \Rbb}$ such that $X_{s} \subseteq X_{t} \subseteq X$ for all $s \leq t \in \Rbb$.
\end{definition}

\begin{example}
Let $\nu \in S^{n-1} = \{x \in \Rbb^n\ |\ ||x|| = 1\}$ be a unit vector. The \textbf{directional filtration} of $X$ in the direction $\nu$ is the filtration $X_t^{\nu} \coloneqq \{x \in X\ |\ \nu \cdot x \leq t\}$ for all $t \in  \Rbb$.
\end{example}

Given these filtrations, we can examine the evolution of topological descriptions across time. 
\begin{definition}\label{def::persistent_curves}
Given a shape $X \in \mathcal{S}^{\Delta}$ and a filtration $\{X_t\}_{t \in \Rbb}$.
\begin{enumerate}[noitemsep,topsep=0pt, leftmargin=*]
    \item The \textbf{Betti curve} with respect to $\{X_t\}_{t \in \Rbb}$ is the function $t \mapsto \{\beta_k(X_t)\}_{k = 0, ..., \dim X}$.
    \item The \textbf{Euler characteristic curve} with respect to $\{X_t\}_{t \in \Rbb}$ is the function $t \mapsto \chi(X_t)$.
    \item The \textbf{persistent homology} (PH) with respect to $\{X_t\}_{t \in \Rbb}$ is, roughly, a multi-set $\operatorname{PH}_k(\{X_t\}_{t \in \Rbb})$ for $k = 0, ..., \dim X$ that records the appearance (called birth) and disappearance (called death) of $k$-dimensional holes as $t$ increases. An element $(b, d) \in \operatorname{Dgm}_k(\{X_t\}_{t \in \Rbb})$ corresponds to a feature that appears in $H_k(X_b)$ and disappears at $H_k(X_d)$.
\end{enumerate}
\end{definition}

We refer to \cite{Dey_Wang_2022} and the appendix of \cite{ballester2024expressivitypersistenthomologygraph} for more details on PH. For graphs, PH tracks the appearance of permanent cycles and how components merge.

\textbf{Directional Transforms.} We would like to apply Definition~\ref{def::persistent_curves} to directional filtrations arising from all vectors $\nu \in S^{n-1}$, which lead to \textbf{directional transforms}. 

\vspace{-5pt}

\begin{definition}[Directional transform]
A \textbf{directional transform} $\Phi$ is a function that assigns each
shape $X \in \mathcal{S}$ a collection of data $\Phi(X)(\nu)$ for each
$\nu \in S^{n-1}$. It is of the form
\[
\Phi: \mathcal{S} \to \{\text{Functions on }S^{n-1}\}.
\]
\end{definition}

\begin{figure}
    \centering
    \includegraphics[width=\linewidth]{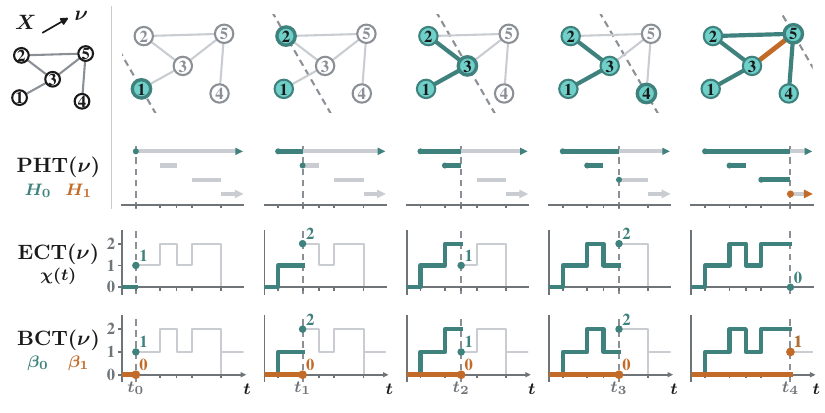}
    \caption{\textbf{Directional transforms.}
For a fixed direction $\nu\in S^{n-1}$, the function
$x\mapsto\nu\cdot x$ sweeps the embedded shape $X$ and induces the
sublevel-set filtration
$\{x\in X\mid \nu\cdot x\leq t\}_{t\in\mathbb{R}}$. The figure displays the output of the directional transforms PHT, ECT, and BCT on $X$ in the direction $\nu$.}
    \label{fig:pht-walkthrough}
\vspace{-5pt}
\end{figure}

\begin{example}\label{exp::transforms}
Let $\mathcal{S} = \mathcal{S}^{\Delta}$ or $\mathcal{S}^{\operatorname{graph}}$ and $X \in \mathcal{S}$. The following are directional transforms.
\begin{enumerate}[noitemsep,topsep=0pt, leftmargin=*]
    \item The \textbf{persistent homology transform} (PHT) is the function $\operatorname{PHT}(X)(\nu)
\coloneqq $ $\operatorname{PH}(\{X_t^{\nu}\}_{t \in \Rbb})$.
    \item The \textbf{Euler characteristics transform} (ECT) is the function $\operatorname{ECT}(X)(\nu) \coloneqq$ $\{\chi(X^{\nu}_{t})\}_{t \in \Rbb}$.
\item The \textbf{Betti curve transform} (BCT) is the function $\operatorname{BCT}(X)(\nu)
\coloneqq$ $\text{Betti curve of $\{X^{\nu}_t\}_{t \in \Rbb}$}$.
\end{enumerate}
See Figure~\ref{fig:pht-walkthrough} for an example of these transforms.
\end{example}

\begin{definition}
Let $H$ be a subgroup of $O(n)$. We say a directional transform $\Phi$ is $H$-equivariant if
for all $h\in H$ and $\nu \in S^{n-1}$, $\Phi(h\cdot X)(\nu)
=
\Phi(X)(h^{-1}\cdot\nu).$
\end{definition}

\begin{example}
Any directional transform $\Phi$ whose value on $(X, \nu)$ depends only on the filtration $\{X^{\nu}_t\}_{t \in \Rbb}$ will be $O(n)$-equivariant. This includes the PHT, ECT, and BCT.
\end{example}

Our goal is to convert such an equivariant directional transform into a design that is invariant to a prescribed subgroup $H$ and, ideally, sensitive to elements outside of $H$.

\begin{definition}[$H$-invariantization]
Let $H$ be a subgroup of $O(n)$ and  $\Phi$ be a directional
transform. An \textbf{$H$-invariantization} of $\Phi$ is a map
$\mathcal{I}_H[\Phi]:\mathcal{S}\to\mathcal{Y}$ for some output space $\mathcal{Y}$, such that
\[
\mathcal{I}_H[\Phi](h\cdot X)
=
\mathcal{I}_H[\Phi](X)
\qquad
\text{for all } X\in\mathcal{S},\ h\in H.
\]
\end{definition}

We mainly focus on the case for $\operatorname{SO}(n)$, but much of the discussions will be applicable to $H$. Combining $SO(n)$-invariance with the centering discussed earlier, this will achieve $\operatorname{SE}(n)$-invariance.

\section{Naive Invariantization Kills Chirality}\label{sec::naive}

We first consider two natural ways of obtaining invariantization of equivariant directional transforms. The first is to average over $\operatorname{SO}(n)$, a special case of the more general ideas in \cite{e7508c834a0d4113916640cf8b3f4ea9, ma2024canonicalization} and more); the second is to select canonical directions (following \cite{kaba2023equivariance}). Both constructions produce $\operatorname{SO}(n)$-invariance, but can remove information needed to distinguish reflections.

\subsection{Group Averaging}
\label{sec:averaging}

Observe that PHT, ECT, and BCT are all topological descriptors valued on the sublevel set induced by the filtration function $f_\nu(x) \coloneqq \nu \cdot x, \nu \in S^{n-1}$. We may attempt to turn $f_{\nu}$ into a $\operatorname{SO}(n)$-invariant function, and the descriptors along this new function would be $\operatorname{SO}(n)$. One way to do this is via group-averaging by averaging $f_\nu$ over $\operatorname{SO}(n)$ before
building the directional transform.

\begin{definition}[Averaging Method]
For $\nu \in S^{n-1}$, we define the averaging of $f_\nu$ as the
function $\operatorname{avg}(f_\nu)(x) \coloneqq
\int_{A \in \operatorname{SO}(n)} f_\nu(Ax)\,dA.$
Accordingly, we write $\mathcal{I}^{\mathrm{avg}}_{SO(n)}[\Phi]$ for $\Phi \in \{\operatorname{BCT}, \operatorname{ECT}, \operatorname{PHT}\}$ (or, more generally, any $\Phi$ that is induced by $f_\nu$ on each $\nu$) for the invariantization obtained by replacing each $f_\nu$ by
$\operatorname{avg}(f_\nu)$ before applying the descriptor to the filtration.
\end{definition}

The average has the desired $\operatorname{SO}(n)$-invariance. However, it also has a major drawback.

\begin{proposition}\label{prop::avg_zero}
For $n \geq 2$, $\operatorname{avg}(f_\nu)$ is
$\operatorname{SO}(n)$-invariant, but $\operatorname{avg}(f_\nu)(x)=0$ for any $x \in \mathbb{R}^n$.
\end{proposition}

For the PHT, ECT, and BCT, this means that averaging removes not only dependence on rotation, but also the
directional signal needed to retain chirality.

\subsection{Best-Directions Canonicalization}
\label{sec:canonicalization}

Another possible invariantization is to use the directional transform
itself to choose a small collection of canonical directions. For each
direction $\nu\in S^{n-1}$, we first compute the transform output
$\Phi(X)(\nu)$. A scoring function $s$ assigns a scalar score to this
output, and the directions are then ranked according to these scores.
We retain the $k$ directions with the smallest scores. 

\begin{definition}[Best-Directions Canonicalization]
Let $\Phi$ be a directional transform, $X \in \mathcal{S}$, and $s$ be a scoring function on
the outputs $\{\Phi(X)(\nu)\}_{\nu \in S^{n-1}}$ such that the smallest $k$ vectors $w_1,\ldots,w_k$ under $s$ is
well-defined. Then we define $\operatorname{Best}_k^{\Phi,s}(X)
\coloneqq \{w_1,\ldots,w_k\}$.
\end{definition}

Note that $\operatorname{Best}_k^{\Phi,s}(X)$ does not use a fixed set of
laboratory-frame directions. The selected directions depend on $X$
through the values of its directional transform. However, the following shows that best-directions canonicalization cannot turn ECT, PHT, or BCT into chirality-sensitive transforms.

\begin{proposition}\label{prop::canon_fail}
Let $H$ be a subgroup of $\operatorname{O}(n)$. Suppose $\Phi$ is
$H$-equivariant, then
$\operatorname{Best}_k^{\Phi,s}(-)$ is $H$-equivariant. However, the $X \mapsto \Phi(X)(\operatorname{Best}_k^{\Phi,s}(X))$ is $H$-invariant with respect to $X$.
\end{proposition}

In particular, for any $O(n)$-equivariant directional transforms (e.g., PHT, ECT, and BCT), the $SO(n)$-invariantization $\mathcal{I}^{\mathrm{can}}_{k,s, \operatorname{SO}(n)}[\Phi](X) \coloneqq \Phi(X)(\operatorname{Best}_k^{\Phi,s}(X))$ would also be $O(n)$-invariant.

\section{Circular Topological Transforms (the Circle Method)}
\label{sec:circular-transforms}

Section~\ref{sec::naive} shows that naive methods to invariantize will make directional transformations insensitive to reflections. Thus, we need to delicately work with our geometric setting to design $H$-invariantizations that are chiral sensitive. The best-directions canonicalizations inspired us to canonicalize on a frame. From here, we introduce the \textbf{circular topological transform} (or the \textbf{circle method}) to resolve this.

\begin{wrapfigure}{r}{0.33\linewidth}
  \vspace{-15pt}
  \centering
   \includegraphics[width=\linewidth]{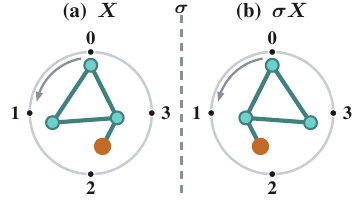}
  \caption{ A shape $X$ (a) and its mirror $\sigma X$ (b) in the frame described.}
  \label{fig:circ2d}
  \vspace{-20pt}
  \end{wrapfigure}
  \textbf{Motivating Example.} To motivate the circle method in higher dimensions, we first give some intuition in 2D. Consider the displayed Figure~\ref{fig:circ2d} of a shape $X$ and its mirror reflection $\sigma X$, and $4$ points placed evenly across the circle. Consider the ordered directional scan from $0 \to 1 \to 2 \to 3$. As we rotate $X$, the frame rotates with the shape and the same ordered scan is recovered in frame coordinates. Under reflection, the orientation of the shape relative to the proper frame is reversed. Thus, this design is invariant under rotation but can detect reflections. This is a special instance of Theorem~\ref{thm::h_invariance} and  Theorem~\ref{thm::chiral_detection} later.
 
\setlength{\intextsep}{4pt}
\begin{wrapfigure}[20]{r}{230pt}
\vspace{-1.0\baselineskip}
\centering
\includegraphics[width=230pt]{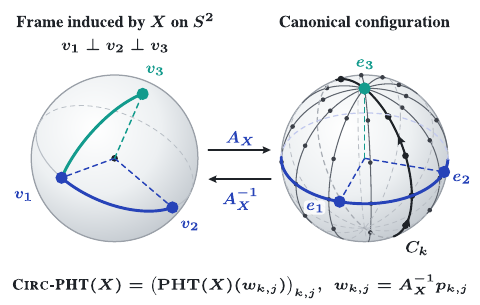}
\caption{\textbf{The circle method in $\mathbb{R}^3$.} A shape $X$ gives a frame $\operatorname{Fr}(X)=(v_1,v_2)$ on $S^2$, completed by
$v_3$. We find the unique $A_X\in SO(3)$ with $A_Xv_i=e_i$ and map to the canonical configuration, where the oriented
circles $C_k$ and directions $p_{k,j}$ are fixed. The ordered scan
$w_{k,j}$ are given by mapping the  $p_{k,j}$'s back along $A_{X}^{-1}$.}
\label{fig:circ-method}
\end{wrapfigure}

Let us now see how to generalize this to $\Rbb^n$ for $n \geq 2$. Throughout this section, $H$ is a subgroup of $SO(n)$. We first describe some preliminary concepts. For two shapes that differ from an action of $H$, we would like a way to choose an $H$-equivariant frame to align them together, in the form of a selector $\operatorname{Fr}$. Instead of a single circle, we now have also multiple circles to pick from, which comes in the form of a discretization parameter $\mathbb{d}$. 

\begin{definition}
We assemble them formally into the following data.
\begin{enumerate}[noitemsep,topsep=0pt, leftmargin=*]
    \item A \textbf{frame function} is a function $\operatorname{Fr}$ that takes in a shape $X \in \mathcal{S}$ and produces a list $(v_1, ..., v_{n-1})$ of \textbf{orthonormal vectors}. It is $H$-equivariant if $\operatorname{Fr}(h \cdot X) = h \cdot \operatorname{Fr}(X)$ for all $h \in H$.
\end{enumerate}
\end{definition}

\begin{enumerate}[noitemsep,topsep=0pt,leftmargin=*,start=2]
    \item A \textbf{discretization parameter} is a list of ordered lists $\mathbb{d} \coloneqq
\left\{
\left(
(p_{k,j})_{j=1}^{m_k},
C_k
\right)_{k=1}^{K}
\right\}$, where $K$ and $m_k$ are positive integers, $C_k$ is an \textbf{oriented circle}
embedded in $S^{n-1}$, and the $p_{k,j}$'s are points on $C_k$ in the
order specified by the orientation of the circle.
\end{enumerate}

\begin{resbox}
\begin{definition}[The Circle Method]\label{def::circle_method}
Let $X \in \mathcal{S}$ be a shape, $\Phi$ a directional transform on $\mathcal{S}$, $\operatorname{Fr}$ be a frame function, and $\mathbb{d}$ be a discretization parameter. The \textbf{circle method} is a transform $\mathfrak{C}$ that takes in $(X, \Phi, \operatorname{Fr}, \mathbb{d})$ and produces:
\[
\mathfrak{C}(X, \Phi, \operatorname{Fr}, \mathbb{d})
\coloneqq
\left(
\left(
\Phi(X)(w_{k,j})
\right)_{j=1}^{m_k}
\right)_{k=1}^{K}.
\]

Here, for each fixed $k$, we construct the vectors $w_{k,j}$ as:
\begin{enumerate}[noitemsep,topsep=0pt, leftmargin=*]
    \item Write $\operatorname{Fr}(X)=(v_1,\ldots,v_{n-1})$ as the list of orthonormal vectors. There are exactly two unit vectors that are orthogonal to $v_1, ..., v_{n-1}$, and the two vectors are antipodal. We choose $v_n$ as the unique vector so that $A_X \coloneqq [v_1, ..., v_n]^{-1}$ has determinant $1$.
    \item From the discretization parameter $\mathbb d$, we pick
$p_{k,1},p_{k,2},\ldots,p_{k,m_k}$ following a consistent cyclical
ordering around the circle $C_k$. We obtain the vectors
$w_{k,1},\ldots,w_{k,m_k}$ as
\[
[w_{k,1},w_{k,2},\ldots,w_{k,m_k}]
=
A^{-1}_X
[p_{k,1},p_{k,2},\ldots,p_{k,m_k}].
\]
\end{enumerate}
\end{definition}
\end{resbox}

\autoref{fig:circ-method} displays the circle method in 3D. For a directional transform $\Phi$, we call the method obtained by the circle method its corresponding \textbf{circular topological transforms} (CIRCUiT).

\begin{definition}
When $\Phi = \operatorname{PHT}, \operatorname{ECT}, \operatorname{BCT}$, we call the resulting circular topological transform
\textsc{Circ-PHT}, \textsc{Circ-ECT} and \textsc{Circ-BCT} respectively.
\end{definition}

\vspace{-10pt}

\subsection{Rotational Invariance and Reflection Detection}
\label{sec:reflection-detection}

The first property we wish to show is that the circle method is $H$-invariant with respect to suitable conditions on the input.

\begin{resbox}
\begin{theorem}\label{thm::h_invariance}
Let $H$ be a subgroup of $\operatorname{SO}(n)$. Suppose $\Phi$ is \textbf{$H$-equivariant} and $\operatorname{Fr}$ is \textbf{$H$-equivariant}. The circular topological transform is then \textbf{$H$-invariant}, that is
\[
\mathfrak{C}(X, \Phi, \operatorname{Fr}, \mathbb{d})
=
\mathfrak{C}(h \cdot X, \Phi, \operatorname{Fr}, \mathbb{d}),\quad \text{for all }h\in H.\]
\end{theorem}
\end{resbox}

The next result we wish to discuss is to what extent is the circle method reflection-sensitive.

\begin{definition}
Let $\mathbb{H}$ be a hyperplane crossing the origin in $\Rbb^n$. We write $\operatorname{flip}_{\mathbb{H}}$ to denote the reflection across the hyperplane $\mathbb{H}$.
\end{definition}

\begin{resbox}
\begin{theorem}\label{thm::chiral_detection}
Let $\operatorname{Fr}$ be $O(n)$-equivariant, $\Phi$ be $O(n)$-equivariant, $C$ be an oriented circle in $\mathbb{d}$, $\mathbb{H}$ be a hyperplane crossing the origin. Suppose $w_1, ..., w_k$ is the list of vectors chosen for $X$ in the corresponding circle to $C$. $$\mathfrak{C}(X, \Phi, \operatorname{Fr}, \mathbb{d})(C) = \left(\Phi(X)(w_1), ..., \Phi(X)(w_k))\right), \text{ and }$$
$$ \mathfrak{C}(\operatorname{flip}_{\mathbb{H}} X, \Phi, \operatorname{Fr}, \mathbb{d})(C) = \left(\Phi(X)(\operatorname{flip}_{\operatorname{span}(\operatorname{Fr}(X))}(w_1)), ..., \Phi(X)(\operatorname{flip}_{\operatorname{span}(\operatorname{Fr}(X))}(w_k))\right). $$
\end{theorem}
\end{resbox}
Note that $H \subseteq SO(n)$ in Theorem~\ref{thm::h_invariance}, so Theorem~\ref{thm::chiral_detection} does not contradict Theorem~\ref{thm::h_invariance}.

\begin{remark}
Theorem~\ref{thm::chiral_detection} only tells us that the output lists can be potentially different, but the actual chiral-sensitivity depends on the transform $\Phi$. If $\Phi(X)$ is defined to be the zero function, clearly it cannot tell apart a shape and its reflection.
\end{remark}

In practice, we will take $\Phi = \operatorname{PHT}, \operatorname{ECT}, \operatorname{BCT}$, and the upshot of this section is that we can turn them into $\operatorname{SO}(n)$-invariant and reflection-sensitive transforms with an $O(n)$-equivariant frame.

\subsection{Completeness}
\label{sec:circ-completeness}
In this section, we would like to show that for suitable directional transforms (e.g., PHT, ECT, BCT), it is possible to establish our aforementioned completeness result on broad classes of shapes.

\begin{definition}\label{def::admissible}
    A directional transform $\Phi$ is \textbf{admissible} if it is $O(n)$-equivariant and satisfies:
    \begin{enumerate}[noitemsep,topsep=0pt, leftmargin=*]
        \item (Continuity) For each $Z \in \mathcal{S}$, $\Phi(Z): S^{n-1} \to T$ is a continuous function and $T$ is Hausdorff.
        \item (Injectivity) $\Phi(Z_1) \neq \Phi(Z_2)$ for distinct $Z_1, Z_2 \in \mathcal{S}$.
    \end{enumerate}
\end{definition}

\begin{example}
  When $\mathcal{S} \subseteq \mathcal{S}^{\Delta}$, the PHT, BCT, and ECT are admissible. Continuity is from Lemma 4.8, Corollary 4.12 of \cite{CurryMukherjeeTurner2022}. Injectivity is from Theorem 5 of \cite{Ghrist2018} or Theorem 3.5 of \cite{CurryMukherjeeTurner2022}, with the case $n = 2, 3$ earlier in \cite{turner2014fmht}.
\end{example}

\begin{definition}
Let $\{\mathbb{d}_n\}_{n = 1, 2, ...}$ be a sequence of discretization parameters. We say the sequence is \textbf{equidistributed} if the $\mathbb{d}_n$'s forms an equidistributed sequence in the sense of measure theory (see Appendix~\ref{app::measure_theory} for more details). Examples include when the $\mathbb{d}_n$'s are uniformly distributed.
\end{definition}

\begin{resbox}
\begin{theorem}\label{thm::completeness}
Suppose $\Phi$ is admissible, and $\{\mathbb{d}_n\}_{n \geq 1}$ is an equidistributed sequence of discretization parameters. Let $X, Y \in \mathcal{S}$ be two shapes that are not rotations of each other. Suppose $\operatorname{Fr}$ is $\operatorname{SO}(n)$-equivariant on the subcollection $\{g \cdot X\ |\ g \in \operatorname{SO}(n)\} \cup \{g \cdot Y\ |\ g \in \operatorname{SO}(n)\} \subseteq \mathcal{S}$. There exists some $N > 0$ such that for all $m \geq N$, 
\[\mathfrak{C}(X, \Phi, \operatorname{Fr}, \mathbb{d}_m) \neq \mathfrak{C}(Y, \Phi, \operatorname{Fr}, \mathbb{d}_m).\]
\end{theorem}    
\end{resbox}

Combining Theorem~\ref{thm::completeness} with the pre-processing step of \textbf{translation invariance} in Section~\ref{sec::background}, we see that the circular topological transforms of admissible $\Phi$ can be made to be $\operatorname{SE}(n)$-complete.

Our motivation for the usage of circles was inspired by Figure~\ref{fig:circ2d}. To justify this intuition, we also compare the circle method to a close variant that retains only the underlying set of directions.
\begin{definition}[The Unordered Method]\label{def::unordered}
Given the parameters in Definition~\ref{def::circle_method}, we define $\mathfrak{C}^{\operatorname{set}}(X, \Phi, \operatorname{Fr}, \mathbb{d})$ as the multi-set of the values of $\Phi(X)$ on the set of directions in Definition~\ref{def::circle_method}. Note that $\mathfrak{C}^{\operatorname{set}}(X, \Phi, \operatorname{Fr}, \mathbb{d})$ is obtained from $\mathfrak{C}(X, \Phi, \operatorname{Fr}, \mathbb{d})$ by flattening the list and forgetting order.
\end{definition}
\begin{proposition}\label{prop::expressivity}
The circle method is strictly more expressive than the unordered method. This means that for any $X, Y \in \mathcal{S}$, $\mathfrak{C}^{\operatorname{set}}(X, \Phi, \operatorname{Fr}, \mathbb{d}) \neq \mathfrak{C}^{\operatorname{set}}(Y, \Phi, \operatorname{Fr}, \mathbb{d})$ implies that $\mathfrak{C}(X, \Phi, \operatorname{Fr}, \mathbb{d}) \neq \mathfrak{C}(Y, \Phi, \operatorname{Fr}, \mathbb{d})$, and there exists a pair $X$ and $Y$ such that $\mathfrak{C}^{\operatorname{set}}(X, \Phi, \operatorname{Fr}, \mathbb{d}) = \mathfrak{C}^{\operatorname{set}}(Y, \Phi, \operatorname{Fr}, \mathbb{d})$ but $\mathfrak{C}(X, \Phi, \operatorname{Fr}, \mathbb{d}) \neq \mathfrak{C}(Y, \Phi, \operatorname{Fr}, \mathbb{d})$.
\end{proposition}

\subsection{Properties of Frame Functions}
The circle method requires the construction of a frame function $\operatorname{Fr}$, and the completeness result in Theorem~\ref{thm::completeness} requires $\operatorname{Fr}$ to be $\operatorname{SO}(n)$-equivariant on the rotational orbits of $X$ and $Y$. We first note that the existence of such $\operatorname{Fr}$ is a condition that is generically established in $\mathcal{S}^{\max}$, the collection of all non-empty compact subsets of $\Rbb^n$.

We view $\mathcal{S}^{\max}$ as a metric space with the \textbf{Hausdorff distance} on non-empty compact subsets by $d_{H}(X, Y) \coloneqq \max \{\sup_{x \in X} d(x, Y), \sup_{y \in Y} d(y, X)\}$ for $X, Y \in \mathcal{S}^{\max}$.

\begin{proposition}\label{prop::measure_zero_case}
Generically, every pair of $(X, Y) \in (\mathcal{S}^{\max})^2$ admits an $\operatorname{SO}(n)$-equivariant frame $\operatorname{Fr}_{X, Y}$. See Definition~\ref{def::generic} for a precise formulation of what genericity means.
\end{proposition}

In Appendix~\ref{subsec::frame}, we explain how we construct frame functions $\operatorname{Fr}$ in our experiments. We mainly use a implementation variant of a frame that we call a \textbf{transform-guided frame} (Definition~\ref{def::trg_frame}) that selects orthonormal vectors as maximizers of a score their transforms satisfy. We occasionally also consider a \textbf{simple right-handed PCA frame}. For the transform-guided frame, $O(3)$-equivariance holds in exact arithmetic when
both selection stages are defined and determine unique
output directions. The resulting transforms exhibit strong empirical performance in distinguishing chiral shapes, even with a small number of sampled directions (see Section~\ref{sec:experiment}).

\begin{theorem}[Local Stability of the Transform-Guided Frame]\label{thm::local_stability}
Suppose the transform-guided frame can be uniquely constructed (see Definition~\ref{def::unique_constructed} for precise meaning) for a geometric graph $G \subseteq \Rbb^3$. For all sufficiently close embeddings $G' \subseteq \Rbb^3$ of the same underlying graph to $\Rbb^3$, the transform-guided frame can be uniquely constructed on $G'$ and varies continuously.
\end{theorem}
In Appendix~\ref{sec::local_stability}, we explain the local stability condition of the transform-guided frame more precisely and give a proof of the more formal version of Theorem~\ref{thm::local_stability}. Note that the transform-guided frame is not globally stable, as crossing score-ties may cause a different axis to be chosen. However, such global stability issues are a well-documented concern in geometric and equivariant deep learning (see for example \cite{pmlr-v235-dym24a}, Proposition 3.2 of \cite{pmlr-v235-baker24a}). In Remark~\ref{rmk::explanation}, we explain informally why an equivariant frame that is globally stable cannot exist.\\\\ Nevertheless, our transform-guided frame is locally stable under the assumptions of Theorem~\ref{thm::local_stability}. This appears to be quite reasonable in practice, as tiny fluctuations in measurements make score ties unlikely to occur. Furthermore, our experiments demonstrate that the frame provides an effective practical choice for the tasks considered.

\vspace{-5pt}

\section{Experiments}
\label{sec:experiment}
We evaluate \textsc{Circ-PHT} and its variants on molecular retrieval,
long-range chirality, and stereoisomer separation.
The experiments address four questions.
\textbf{RQ1.} Do circular transforms distinguish mirror images while remaining
invariant to proper rotations?
\textbf{RQ2.} What is the minimum number of directions needed for an
order-sensitive circular topological transform?
\textbf{RQ3.} Can circular transforms capture chirality determined by
geometrically distant substructures?
\textbf{RQ4.} How well do circular transforms distinguish
stereoisomers across molecular conformations?
Full experimental details and additional results appear in
Appendix~\ref{app:experimental-setup}.

\subsection{Experimental setup}
\label{sec:exp-setup}

\begin{wrapfigure}{r}{0.45\linewidth}
\vspace{-30pt}
\centering
\includegraphics[width=\linewidth]{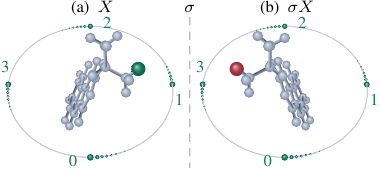}
\captionsetup{skip=3pt,justification=raggedright,singlelinecheck=false}
\caption{A chiral BZR ligand and its mirror image. The green dots are the directions.}
\label{fig:shapespair}
\end{wrapfigure}

\paragraph{Datasets.}
For RQ1 and RQ2, we use QM9-OR \citep{zhou2025qm9or} and the BZR, COX2,
and DHFR datasets from TUDataset
\citep{morris2020tudatasetcollectionbenchmarkdatasets}.
For each molecule $X$, we construct its reflection $QX$ and eight rotated
poses of each hand. All methods receive the unlabelled graph and 3D
coordinates. \autoref{fig:shapespair} shows a molecule from the BZR dataset in this setting.
For RQ3, we use the noise-free Chi-Geometry benchmark
\citep{weaver2025chigeometrylibrarybenchmarkingchirality}, with the substructures determining the R/S
label placed at graph distances $d=1,\ldots,9$ from the labelled centre.
For RQ4, we use the 3DCS stereoisomer benchmark
\citep{wang2026dcs}.

\paragraph{Baselines.}
Avg-PHT and Canon-PHT are the two invariantization schemes from
Section~\ref{sec::naive}: Avg-PHT averages the directional height function
over $SO(3)$, while Canon-PHT evaluates PHT at $O(3)$-equivariant canonical
directions. The geometric baselines are EGNN \citep{satorras2021egnn},
GotenNet \citep{aykent2025gotennet}, EquiformerV2
\citep{liao2024equiformerv2}, and ChiENN \citep{gainski2023chienn}.
Topological baselines include Vietoris--Rips PH
\citep{zomorodian2005computing}, laboratory-frame PHT/ECT/BCT
\citep{turner2014fmht}, PersLay
\citep{carriere2020perslay}, DECT \citep{roell2024differentiable}, and
Neural $k$-Forms \citep{maggs2024simplicial}.
For RQ4, we additionally compare with MACE \citep{batatia2022mace},
E3FP \citep{axen2017e3fp}, Mol-AE \citep{pmlr-v235-yang24al} and UniMol \citep{zhou2023unimol}.
Our unlearned methods are \textsc{Circ-PHT}, \textsc{Circ-ECT}, and
\textsc{Circ-BCT}. Additional baselines are reported in
Appendix~\ref{app:experimental-setup}.

\vspace{-5pt}

\paragraph{Evaluation protocol.}
For retrieval, each pose is queried against all remaining test poses, with
the seven other rotations of the same hand treated as relevant. We report
mean average precision (mAP) on test fold~0. For a rotation-invariant, reflection-blind descriptor
that perfectly identifies the base molecule, uniform
tie-breaking gives an expected mAP of $0.555$ (Appendix~\ref{app:retrieval-metrics}).
For long-range chirality, we report balanced handedness accuracy
(chance $0.5$) using frozen circular descriptors with a logistic-regression
readout. For 3DCS, we report zero-shot ES-AUC, the ROC AUC of pairwise
embedding distances for conformers from different versus the same
stereoisomer.

\subsection{Results}
\label{sec:exp-results}

\newsavebox{\tabboxA}
\sbox{\tabboxA}{%
\scriptsize
\setlength{\tabcolsep}{3.0pt}
\renewcommand{\arraystretch}{0.86}
\begin{tabular}{@{}lcccc@{}}
\toprule
\textbf{Method} & \textbf{QM9-OR} & \textbf{BZR} & \textbf{COX2} & \textbf{DHFR} \\
\midrule
\multicolumn{5}{@{}l}{\textit{Learned}} \\
\cmidrule(lr){1-5}
EGNN         & 0.557 & 0.548 & 0.545 & 0.552 \\
GotenNet     & 0.557 & 0.546 & 0.558 & 0.558 \\
EquiformerV2 & \textbf{1.000} & 0.998 & \textbf{1.000} & 0.999 \\
ChiENN       & 0.952 & 0.578 & 0.467 & 0.538 \\
PersLay      & 0.555 & 0.560 & 0.559 & 0.555 \\
DECT         & 0.547 & 0.503 & 0.486 & 0.541 \\
\midrule
\multicolumn{5}{@{}l}{\textit{Unlearned}} \\
\cmidrule(lr){1-5}
VR-PH        & 0.554 & 0.554 & 0.558 & 0.553 \\
Lab-PHT      & 0.056 & 0.046 & 0.019 & 0.033 \\
Avg-PHT      & 0.004 & 0.012 & 0.009 & 0.006 \\
Canon-PHT    & 0.551 & 0.552 & 0.552 & 0.556 \\
\textsc{Circ-PHT} & \textbf{1.000} & \textbf{1.000} & \textbf{1.000} & \textbf{1.000} \\
\textsc{Circ-ECT} & \textbf{1.000} & \textbf{1.000} & \textbf{1.000} & \textbf{1.000} \\
\textsc{Circ-BCT} & \textbf{1.000} & \textbf{1.000} & \textbf{1.000} & \textbf{1.000} \\
\bottomrule
\end{tabular}%
}

\begin{wraptable}[14]{r}{\wd\tabboxA}
\vspace{-25pt}
\captionsetup{
    width=\wd\tabboxA,
    skip=3pt,
    justification=raggedright,
    singlelinecheck=false
}
\caption{\textbf{Handedness retrieval} (mAP; $88$ directions). Best performer \textbf{bolded}. All rows are in Table~\ref{tab:retrieval-full}.}
\label{tab:retrieval}
\usebox{\tabboxA}
\end{wraptable}

\paragraph{Invariance and chirality (RQ1).}
VR-PH, EGNN, GotenNet, PersLay, DECT, and Canon-PHT remain near the
reflection-blind value of $0.555$ ($0.486$--$0.560$ in
Table~\ref{tab:retrieval}). The first five are reflection-invariant, while
Canon-PHT loses handedness by Proposition~\ref{prop::canon_fail}.
Avg-PHT falls to $0.004$--$0.012$, consistent with the collapse of the
averaged height function in Proposition~\ref{prop::avg_zero}.
Lab-PHT is also poor ($0.019$--$0.056$), since its fixed directions retain
pose dependence. Among the learned baselines, EquiformerV2 separates the
two hands consistently across all 4 datasets. ChiENN is strong on
QM9-OR but not on the other three datasets, where the unlabelled bond graph
less often distinguishes the neighbour ordering needed by its chiral
mechanism (Appendix~\ref{app:retrieval-metrics}).
\textsc{Circ-PHT}, \textsc{Circ-ECT}, and \textsc{Circ-BCT} obtain mAP
$1.000$ on all four datasets without training.

\newsavebox{\tabboxB}

\sbox{\tabboxB}{%
\scriptsize
\setlength{\tabcolsep}{3.6pt}
\renewcommand{\arraystretch}{0.86}
\begin{tabular}{@{}llcccc@{}}
\toprule
& & \multicolumn{4}{c}{\textbf{Scan directions $D$}} \\
\cmidrule(l){3-6}
\textbf{Data} & \textbf{Read-out} & $2$ & $3$ & $4$ & $8$ \\
\midrule
\multirow{2}{*}{QM9-OR}
& \textsc{Circ-PHT} & 0.552 & \textbf{1.000} & \textbf{1.000} & \textbf{1.000} \\ 
& \textsc{Circ-ECT} & 0.555 & \textbf{1.000} & 0.994 & \textbf{1.000} \\
\cmidrule(lr){1-6}
\multirow{2}{*}{BZR}
& \textsc{Circ-PHT} & 0.557 & \textbf{1.000} & \textbf{1.000} & \textbf{1.000} \\
& \textsc{Circ-ECT} & 0.555 & 0.994 & 0.975 & \textbf{1.000} \\
\cmidrule(lr){1-6}
\multirow{2}{*}{COX2}
& \textsc{Circ-PHT} & 0.552 & \textbf{1.000} & \textbf{1.000} & \textbf{1.000} \\
& \textsc{Circ-ECT} & 0.539 & \textbf{1.000} & \textbf{1.000} & \textbf{1.000} \\
\cmidrule(lr){1-6}
\multirow{2}{*}{DHFR}
& \textsc{Circ-PHT} & 0.551 & \textbf{1.000} & \textbf{1.000} & \textbf{1.000} \\
& \textsc{Circ-ECT} & 0.555 & 0.994 & 0.991 & 0.994 \\
\bottomrule
\end{tabular}%
}

\begin{wraptable}{r}{\wd\tabboxB}
\vspace{-6pt}

\captionsetup{
    width=\wd\tabboxB,
    skip=3pt,
    justification=raggedright,
    singlelinecheck=false
}
\caption{\textbf{Directions needed} (mAP; one circle, $D$ directions). Best performer is \textbf{bolded}.
\textsc{Circ-BCT} is within $0.002$ of \textsc{Circ-ECT}. Full table in Table~\ref{tab:dirsweep}.}
\label{tab:dirsubset}
\usebox{\tabboxB}
\end{wraptable}

\paragraph{Minimum scan directions (RQ2).}
Table~\ref{tab:dirsubset} varies the number of directions on a single
circle. At $D=2$, reversal leaves the scan unchanged and the circular
descriptors remain reflection-blind. At $D=3$, \textsc{Circ-PHT} reaches
mAP $1.000$ on all four datasets.
\textsc{Circ-ECT} and \textsc{Circ-BCT} require more directions on BZR and
DHFR: BZR first reaches $1.000$ at $D=8$ and is exact at every tested
resolution from $D=16$ on ($0.994$ at $D=12$), and DHFR first reaches
$1.000$ at $D=32$ (Table~\ref{tab:dirsweep}). The three methods use the same frame and scan. Euler and Betti
curves retain feature counts at each filtration value, while persistence
also records birth--death pairs. At 4 directions and the same
output, persistence landscapes \citep{JMLR:v16:bubenik15a} obtain $1.000$ on BZR and
DHFR, compared with $0.975$ and $0.991$ for Betti curves
(Table~\ref{tab:readout}). Here, Betti and Euler curves differ by at most $0.002$.

\begin{table*}[t]
\centering
\caption{\textbf{Long-range chirality.} Balanced handedness accuracy at
bond distance $d$ (chance $0.5$). \textsc{Circ} descriptors frozen;
\textsc{Circ-ECT} and \textsc{Circ-BCT} give identical accuracies.
EquiformerV2 has $L=4$; $R$ is the cutoff of a rebuilt graph. Best value per
column \textbf{bolded}. All rows: Table~\ref{tab:chigeom-full}.}
\label{tab:chigeom}

\setlength{\tabcolsep}{2.7pt}
\renewcommand{\arraystretch}{0.92}
\scriptsize

\begin{tabular*}{\textwidth}
{@{\extracolsep{\fill}} l ccccccccc @{}}
\toprule
\textbf{Distance $d$ (bonds)}
& $1$ & $2$ & $3$ & $4$ & $5$ & $6$ & $7$ & $8$ & $9$ \\
\midrule
\textsc{Circ-PHT}
& \textbf{1.000} & \textbf{1.000} & \textbf{1.000} & \textbf{1.000} & \textbf{1.000} & \textbf{1.000} & \textbf{1.000} & \textbf{1.000} & \textbf{1.000} \\
\textsc{Circ-ECT}, \textsc{Circ-BCT}
& 0.861 & 0.793 & \textbf{1.000} & 0.682 & 0.863 & 0.822 & \textbf{1.000} & 0.904 & 0.845 \\
\textsc{Circ-PHT}, direction order pooled
& 0.509 & 0.494 & 0.496 & 0.501 & 0.504 & 0.486 & 0.504 & 0.509 & 0.492 \\
\midrule
EquiformerV2, bond graph
& \textbf{1.000} & \textbf{1.000} & \textbf{1.000} & 0.498 & 0.495 & 0.500 & 0.511 & 0.499 & 0.498 \\
EquiformerV2, $R=1.2\,\AA$
& \textbf{1.000} & \textbf{1.000} & \textbf{1.000} & 0.498 & 0.489 & 0.498 & 0.500 & 0.496 & 0.496 \\
EquiformerV2, $R=2.5\,\AA$
& \textbf{1.000} & \textbf{1.000} & \textbf{1.000} & \textbf{1.000} & \textbf{1.000} & \textbf{1.000} & 0.496 & 0.507 & 0.487 \\
ChiENN
& 0.507 & 0.502 & 0.482 & 0.509 & 0.484 & 0.509 & 0.489 & 0.522 & 0.496 \\
\bottomrule
\end{tabular*}
\vspace{-10pt}
\end{table*}

\newsavebox{\tabboxC}

\sbox{\tabboxC}{%
\scriptsize
\setlength{\tabcolsep}{2.5pt}
\renewcommand{\arraystretch}{0.86}
\begin{tabular}{@{}lc@{}}
\toprule
\textbf{Method} & \textbf{ES-AUC} \\
\midrule

\multicolumn{2}{@{}l}{\textit{\textsc{Circ} descriptors}} \\
\cmidrule(lr){1-2}
\textsc{Circ-PHT}, $88$ dirs. & 0.707 \\
\textsc{Circ-PHT}, $4$ dirs. & 0.706 \\
\textsc{Circ-PHT}, $88$ dirs., mean pooled & 0.820 \\
\textsc{Circ-PHT}, PCA, $4$ dirs. & 0.902 \\
\textsc{Circ-PHT}, PCA, $4$ dirs., reversal avg. & 0.911 \\
\textsc{Circ-PHT}, PCA, $4$ dirs., mean pooled & \textbf{0.947} \\
\textsc{Circ-BCT} & 0.700 \\
\textsc{Circ-ECT} & 0.698 \\

\midrule
\multicolumn{2}{@{}l}{\textit{Molecular representations}} \\
\cmidrule(lr){1-2}
MACE   & 0.467 \\
E3FP   & 0.580 \\
UniMol & 0.622 \\
Mol-AE & 0.782 \\
\bottomrule
\end{tabular}%
}

\vspace{-5pt}

\paragraph{Long-range chirality (RQ3).}
Table~\ref{tab:chigeom} varies the bond distance $d$; atomic species are
included through the fixed radial lift described in
Appendix~\ref{app:longrange}. \textsc{Circ-PHT} reaches accuracy $1.000$
at every distance, while \textsc{Circ-ECT} and \textsc{Circ-BCT} range
from $0.682$ to $1.000$ with $88$ directions and from $0.923$ to $1.000$
with $704$ (Table~\ref{tab:chigeom-full}); the accuracy of Euler and Betti curves improves overall as the number of directions increases (Appendix~\ref{app:longrange}). ``Direction order pooled" in \textsc{Circ-PHT}
is an averaging operation that removes the order of the scans, which reduces performance. \looseness=-1

EquiformerV2 on the bond graph is $1.0$ through $d=3$ and near chance from
$d=4$ onward for every tested depth $L\in{3,4,5,7}$
(Table~\ref{tab:chigeom-full}). Rebuilding the graph with radius
$R=1.2\,\AA$ reproduces the bond-graph behaviour (exact through $d=3$),
while $R=2.5\,\AA$ is exact until $d=6$, at the cost of $8$--$9\times$
more edges than the bond graph; $R=5\,\AA$ is exact at every tested
distance with $9.5$--$14\times$ more edges (Table~\ref{tab:chigeom-full}). This dependence on graph connectivity is
consistent with a finite receptive field. The directional filtration used
by the circular descriptors is global and does not require a radius
parameter. ChiENN remains with a low performance because the relevant neighbour
cycles contain 2 elements, whose circular order is unchanged by
reversal.

\begin{wraptable}{R}{\wd\tabboxC}
\vspace{-15pt}
\centering
\captionsetup{
    width=\wd\tabboxC,
    skip=3pt,
    justification=raggedright,
    singlelinecheck=false
}
\caption{\textbf{3DCS.} ES-AUC. Transform-guided
frame unless PCA is specified.}
\label{tab:3dcs}
\usebox{\tabboxC}
\end{wraptable}

\paragraph{Stereoisomer separation (RQ4).}
On 3DCS, \textsc{Circ-PHT} obtains zero-shot ES-AUC $0.707$
with $88$ directions and $0.706$ with four directions.
Using the PCA frame with four directions increases ES-AUC
to $0.902$, outperforming the molecular representations
in Table~\ref{tab:3dcs}.
Averaging the directional measurements further increases
ES-AUC to $0.947$. Unlike the exact mirror images considered in RQ1,
the sampled conformers of two enantiomers in 3DCS
need not be congruent even under rigid motions
allowing reflections. Consequently, reflection-invariant
descriptors may also distinguish these conformers
through differences in their geometry.
On exact mirror images of 3DCS conformers, the ordered
four-direction PCA descriptor obtains mAP $1.000$,
compared with $0.572$ after mean pooling
(Table~\ref{tab:3dcs-split}).
Further experimental details are given in
Appendices~\ref{app:3dcs} and~\ref{app:3dcs-controls}.

\vspace{-5pt}

\section{Conclusion}
\label{sec:conclusion}
\vspace{-7pt}
We introduced circular topological transforms for constructing $\operatorname{SE}(n)$-invariant, chirality-sensitive representations from directional topological transforms. We showed the method removes proper rotations, while reflection reverses the ordered circular scan. For continuous injective directional transforms, equidistributed refinements separate distinct rotational orbits (complete descriptor) on many shape classes. We also considered practical choices of frame functions and studied local stability of the method. In the molecular experiments, \textsc{Circ-PHT} achieves perfect handedness retrieval with three directions and retains the chirality signal across long graph distances without changing a neighbourhood radius. Our experiments use fixed circles and fixed scan directions, so it would be interesting to see whether learning the number, placement, or resolution of the circles could improve accuracy or reduce the number of directional evaluations. 

\subsection*{Ethics Statement}

This paper presents work whose goal is to make directional transforms arising from topological data analysis into invariant/equivariant architectures. Our main methodology is directly applicable to biology and chemistry, but they also applies to many higher dimensional data arising in settings outside of these areas. There may be potential societal consequences of our work, none of which we feel particularly necessary to mention here.

\subsection*{Reproducibility Statement}

The datasets used in this work are publicly available.
Experimental protocols are described in
Appendix~\ref{app:experimental-setup}.
Our implementation and scripts for reproducing the
handedness retrieval and robustness experiments are
available at \url{https://github.com/Aalto-QuML/Circuit}.
Appendix~\ref{app::proof} contains the proofs of the
propositions and theorems stated in the main paper.

\subsection*{AI Use Statement}

Before the rebuttal, we used AI/LLM tools mainly to assist with text writing/editing, coding for experiments and plots, and literature searches to identify related work and assess the novelty and positioning of our contributions. The paper’s main methodology (the circle method) was developed by the authors without AI assistance. Most proofs about its properties were initially proven and written by the authors, and LLMs provided limited assistance with proofs of some lemmas and propositions and were also used to help check proofs and improve their exposition. All proofs, including those developed with LLM assistance, were checked and verified by the authors.

During the rebuttal, the authors also used AI/LLM tools to assist with writing, coding, and theory. During the preparation for the camera ready version, we also used LLMs to proofread the paper and revised accordingly. The authors take full responsibility for the content and correctness of the final manuscript.

\subsection*{Acknowledgements}
This research was conducted while JLF and MJ were participating during the 2026 Aalto Science Institute international summer research programme at Aalto University. We acknowledge computational support from Aalto-IT Science project, CSC, and ELLIS Institute Finland. MJ is partially supported by the National Science Foundation Graduate Research Fellowship (DGE-2236662). IR and VG acknowledge support from Saab-WASP (grant 411025) and FCAI.  We thank Xi Wang for clarifying the 3DCS evaluation
protocol \citep{wang2026dcs} and explaining how to reproduce the corrected
ES-AUC baseline results reported in Table~\ref{tab:3dcs}.

\bibliography{iclr2027_conference}
\bibliographystyle{iclr2027_conference}

\newpage
\appendix

\begin{center}
{\Large\bfseries\ztitle} \\
{\Large\bfseries(Appendix)}
\end{center}

\section{Related Work}\label{app:related}

\subsection{Directional topological transforms and Invariance}

We continue the discussion from the introduction to compare our method with existing literature.
\begin{enumerate}
    \item The work by \cite{CurryMukherjeeTurner2022} gave a construction based on the ECT that determines generic embedded simplicial complexes up to the action of $O(d)$, but it does not accomplish what we want here as it cannot detect reflections.
    \item The work by \cite{marsh2024detecting} introduces DETECT, which builds on \cite{CurryMukherjeeTurner2022} that integrates out the dependence on directions for rotationally invariant descriptors. However, from the construction, their DETECT is also reflection invariant, and they do not establish any completeness/finiteness guarantees of the DETECT method.
    \item The work by \cite{yang2026topologicalshapetransformthymus} introduced SampEuler to approximate the construction in \cite{CurryMukherjeeTurner2022}, so their construction is also $O(d)$-invariant and do not address reflection detection.

    \item The work by \cite{franco2026eulercharacteristictransformconvex} produces variants of the ECT and PHT with the concept of Steiner points in convex geometry, their resulting descriptors are isometry invariants (and hence cannot detection reflections).
    
    \item \citet{paik2023invariantrepresentationsembeddedsimplicial}
combines directional topological transforms with spherical neural
processing and proposes a reflection-sensitive pooling operator
in Section~3.5. Appendix~\ref{app:paik} compares the released
architecture and two implementations of the proposed pooling
with our method on the handedness retrieval benchmark.

    \item The work by \cite{pmlr-v267-von-rohrscheidt25a} defines an ECT-based distance on shapes and prove that it is a metric on the rotational orbits. Precisely, it is defined as
    \[d_{\operatorname{ECT}}(X, Y) \coloneqq \inf_{\rho \in SO(n)} ||\operatorname{ECT}(X) - \operatorname{ECT}(\rho Y) ||_{\infty}.\]
    However it appears that to compute this metric, one needs to rotate $Y$ across many different samples on $\rho \in SO(n)$.  This requires an optimisation over rotations per comparison and yields a distance, instead of a descriptor. In contrast, our canonical frame assigns each shape a single invariant representation, with completeness proven for sufficiently fine finite scans. \cite{pmlr-v267-von-rohrscheidt25a} did not investigate finiteness claims for their methods further.
\end{enumerate}

Our contribution is a general completeness-preserving methodology.
CIRCUiT converts any admissible directional transforms
into $\operatorname{SE}(n)$-complete representations through our
circular construction. On shape classes admitting equivariant frames, the family of circular transforms is complete modulo proper rigid motions. For each pair in distinct orbits, equidistributed finite scans separate the pair at every sufficiently fine stage.

It is also important to note that \cite{paik2023invariantrepresentationsembeddedsimplicial, pmlr-v267-von-rohrscheidt25a} appears to mainly work in the setting of embedded simplicial complexes or semi-algebraic sets, whereas our main theorems work in the setting of arbitrary shapes as in Definition~\ref{def::shapes} (a collection of non-empty compact subsets of $\Rbb^n$ closed under Euclidean isometries).

We further establish finiteness guarantees under explicit hypotheses. Our methodology is also discrete and combinatorial in nature.

\begin{remark}
After the acceptance of this paper at ICLR 2027, we were made aware of the work of \citet{li2025completenessinvariantgeometricdeep} while using an LLM to proofread our draft for the camera-ready version.

In particular, \citet{li2025completenessinvariantgeometricdeep} establish $\mathrm{E}(3)$-completeness for GeoNGNN and $\mathrm{SE}(3)$-completeness for its chirality-sensitive variant GeoNGNN-C (see Theorems~5.1 and~H.2 therein). The completeness results were established for point clouds under suitable assumptions, including having fully connected distance graphs and injective intermediate functions. Their construction requires $O(N^3)$ message-passing operations for $N$ points, excluding the cost of realizing injective intermediate functions (see Appendix~D.1 therein).

Our work approaches completeness through directional topological transforms and equivariant frames, allowing us to consider more general classes of shapes in arbitrary ambient dimensions. While our general finiteness result is pair-dependent (Theorem~\ref{thm::completeness}), for point clouds of bounded cardinality admitting equivariant frames, one can also obtain a uniform bound on the number of sampled directions for our circular PHT, ECT, and BCT by adapting the reconstruction argument of Lemma 7.1 in \cite{CurryMukherjeeTurner2022} (see also Proposition 7.11 therein).
\end{remark}

\subsection{Other Directional Transforms in TDA} Although we have focused on the persistent homology transform, the Euler characteristic transform, and the Betti curve transform as our main sources of examples in the main text (Example~\ref{exp::transforms}), there are plenty of other topological descriptors and their corresponding transforms that have been studied in the TDA literature. To name a few,
\begin{enumerate}[leftmargin=*]
    \item  On the algebraic side, the extended persistent homology transform \citep{Turner2024, 10363144} studies the extended persistence arising from directional filtrations.
    \item On more geometric sides, directional transforms producing (labeled) merge trees have been studied in \cite{Batakci_2023} and \cite{chambers2024distancegeometricgraphslabeled}, and direction transforms producing Reeb graphs have been studied in \cite{reeb_paper}.
    \item On the more analytic side, \cite{Crawford02072020} proposed the smooth Euler characteristic transform which augments the ECT with more regularity to study clinical outcomes in glioblastoma.
\end{enumerate}
Recently, \cite{Fasy_2025} had proposed a verbose version of arbitrary directional transforms and the faithful discretizations for the verbose PHT/ECT/BCT. \cite{ji2026eulercharacteristicshomotopytypes} also studied theoretical properties of the ECT and showed that it is right continuous with respect to a fixed direction $\nu \in S^{n-1}$.

\begin{wrapfigure}{r}{0.43\textwidth}
    \centering
    \vspace{-8pt}
    \includegraphics[width=0.95\linewidth]{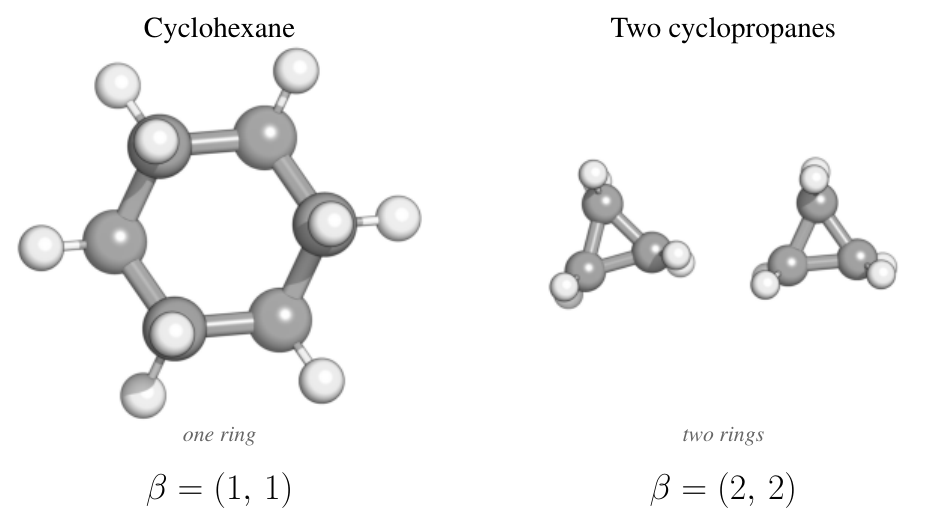}
    \caption{Cyclohexane and two disconnected cyclopropanes are both $2$-regular graphs on six vertices and are therefore indistinguishable by $1$-WL with constant initial node labels. Consequently, standard message-passing GNNs with identical initial node features assign them the same graph embedding, whereas their Betti numbers $\beta=(\beta_0,\beta_1)$ are $(1,1)$ and $(2,2)$, respectively.}
    \label{fig:motrings}
    \vspace{-10pt}
\end{wrapfigure}

There are also interests in practically reconstructing the original shape based on the given directional transform. \cite{CurryMukherjeeTurner2022} gave an explicit bound on the (finite) number of directions ECT needs to distinguish two embedded simplicial complexes when the class of shapes $\mathcal{S}$ has uniform constraints on vertex observability and local critical-value complexity. Practical reconstructions of graphs from the PHT are studied in \cite{belton2018learningsimplicialcomplexespersistence, DBLP:conf/cccg/SchenfischFMMW22}, while reconstructions from the ECT are considered in \cite{fasy2018challengesreconstructingshapeseuler}.

\subsection{TDA in Graph ML} In \autoref{fig:motrings} we show a pair of graphs that 1-WL GNNs \cite{xu2019gin} cannot distinguish. This is one of the main motivations to incorporate TDA into ML pipelines, even more because the literature in GNNs show that these topological blindspots of these models are a intrisic part of how they work \citep{chen2020cangnncount, garg2020generalization}. Topological deep learning comes from this gap and numerous recent works develop better ways to incorporate TDA and thus PH-based descriptors into neural networks \citep{carriere2020perslay,horn2022topological, immonen2023rephine}. A nice extension of our work would be to do our pipeline learnable end-to-end, that is, the number of sampled directions and circles could be learned based on the downstream task. Recent works have also tried to incorporating equivariance and TDA together in ML pipelines \citep{verma2024topnets}).

\clearpage

\newpage
\section{Proofs}\label{app::proof}

\subsection{Proofs in Section~\ref{sec:averaging}}

The proof of Proposition~\ref{prop::avg_zero} requires the following lemma.

\begin{lemma}[Equation (4.1) in Chapter II of \cite{BrockerTomDieck1985}]\label{lem::proj}
    Let $\rho: G \to \operatorname{GL}(V)$ be a matrix representation and $dg$ be the normalized Haar measure then the matrix
    \[\int_{G} \rho(g) dg\]
    is the projection matrix onto the subspace $V^{G} = \{v \in V: \rho(g)v = v, \text{ for all } g \in G\}$.
\end{lemma}

\begin{proof}[Proof of Proposition~\ref{prop::avg_zero}]
To show $\operatorname{SO}(n)$-invariance, let $B \in \operatorname{SO}(n)$, then observe that we can write
\[\operatorname{avg}(f_v)(B \cdot x) = \int_{A \in \operatorname{SO}(n)} f_v(AB x) dA = \int_{C = AB \in \operatorname{SO}(n)} f_v(C x) dC = \operatorname{avg}(f_v)(x).\]
To show $\operatorname{avg}(f_v)(x) = 0$, we can write
\[\int_{g \in \operatorname{SO}(n)} \nu \cdot (gx) dg = \nu \cdot ((\int_{g \in \operatorname{SO}(n)} \operatorname{g} dg) x) = \nu \cdot (0 x) = 0.\]
Here, $\int_{g \in \operatorname{SO}(n)} \operatorname{g} dg$ is the zero matrix. This follows from Lemma~\ref{lem::proj} by choosing $\rho: \operatorname{SO}(n) \hookrightarrow \operatorname{GL}_n(\Rbb)$ as the natural inclusion map, in which the subspace of fixed points is trivial.
\end{proof}

\subsection{Proofs in Section~\ref{sec:canonicalization}}

\begin{proof}[Proof of Proposition~\ref{prop::canon_fail}]
Let $h \in H$ and consider the shapes $X$ and $h \cdot X$. Since $\Phi$ is $H$-equivariant, we see there is an equality of sets
$$\{\Phi(h \cdot X)(\nu)\}_{\nu \in S^{n-1}} = \{\Phi(X)(h^{-1} \cdot \nu)\}_{\nu \in S^{n-1}} = \{\Phi(X)(w)\}_{w = h^{-1} \cdot \nu \in S^{n-1}}.$$
It follows that if $\operatorname{Best}_k^{\Phi, s}(X) = \{w_1, ..., w_k\}$, then $\operatorname{Best}_k^{\Phi, s}(h \cdot X)$ is a list of vectors $w_1', ..., w_k'$ such that $h^{-1} \cdot w_i' = w_i$ and hence $w_i' = h \cdot w_i$. Thus, the output $\operatorname{Best}^{\Phi, s}_{k}(-)$ is $H$-equivariant. Since $\Phi$ is $H$-equivariant, it follows that $\Phi(-)(\operatorname{Best}_k^{\Phi, s}(-))$ is $H$-invariant.
\end{proof}

\subsection{Proofs in Section~\ref{sec:reflection-detection}}

The goal of this part is to prove Theorem~\ref{thm::h_invariance} and Theorem~\ref{thm::chiral_detection}. We will first prove Theorem~\ref{thm::h_invariance}.

\begin{proof}[Proof of Theorem~\ref{thm::h_invariance}]
For simplicity we drop the subscript for $A_X$. Write $(v_1, ..., v_{n-1})$ as $\operatorname{Fr}(X)$. Let $v_n \in S^{n-1}$ be the unique vector such that $[v_1, ..., v_{n-1}, v_n]$ is a special orthogonal matrix. The left hand side creates the matrix $A$
\[A = [v_1, ..., v_n]^{-1}.\]
Since $h \in H \subseteq \operatorname{SO}(n)$ and $\operatorname{Fr}$ is $H$-equivariant, the right hand side creates the matrix
\[A' = [hv_1, ..., hv_n]^{-1} = (h \cdot [v_1, ..., v_n])^{-1} = [v_1, ..., v_n]^{-1} h^{-1}.\]
The composition $(A')^{-1} \circ A$ is then
\[h \cdot [v_1, ..., v_n] \circ [v_1, ..., v_n]^{-1} = h.\]
This shows that any vector $v$ used in the discretization scheme of the circle method on the left corresponds to the vector $h \cdot v$ in the discretization scheme of the circle method on the right. The bijection also preserves the order of the list, and hence $\mathfrak{C}(X, \Phi, \operatorname{Fr}, \mathbb{d}) = \mathfrak{C}(h \cdot X, \Phi, \operatorname{Fr}, \mathbb{d})$ as $\Phi$ is $H$-equivariant.
\end{proof}

In the remainder of this part, we will work to prove Theorem~\ref{thm::chiral_detection}. Let us first set-up some constructions.

Let $\mathbb{H}$ be a hyperplane crossing the origin. Recall that we use $\operatorname{flip}_{\Hbb}$ to denote reflection across $\Hbb$. Note, as a matrix, $\operatorname{flip}_{\Hbb}$ may be written as
\[\operatorname{flip}_{\Hbb} = R F R^{-1}, \text{ where } R \in \operatorname{SO}(n), F = \begin{pmatrix}
    1 & 0 & ... & 0\\
    0 & 1 & ... & 0\\
    \vdots & \vdots & \ddots & \vdots\\
    0 & 0 & ... & -1
\end{pmatrix}.\]

It follows directly from the definition of $O(n)$-equivariance for directional transforms that we have the following.
\begin{lemma}
   Let $\Phi$ be $O(n)$-equivariant, then $\Phi(X)(A_{X}^{-1} \omega) = \Phi(A_X X)(\omega)$.
\end{lemma}

We now establish the following lemma.

\begin{lemma}\label{lem::two_flips}
    Let $X \in \mathcal{S}$, $\operatorname{Fr}$ be $O(n)$-equivariant, and $\mathbb{H}$ be a hyperplane crossing the origin. Write $Y = \operatorname{flip}_{\Hbb} X$, then
    \[A_Y^{-1} \circ A_{X} \text{ is reflect over $\operatorname{span}(v_{1}, ..., v_{n-1})$ and then reflect over $\Hbb$}.\]
\end{lemma}

\begin{proof}
    Consider the shape $X$ and $Y \coloneqq \operatorname{flip}_{\Hbb} X = R F R^{-1} X$. Since $\operatorname{Fr}$ is $O(n)$-equivariant, we know that
    \[\operatorname{Fr}(Y) = R F R^{-1} \operatorname{Fr}(X).\]
    Let $A_{X}$ and $A_{Y}$ be the matrices associated to $X$ and $Y$ respectively from the circle method.

    Write $$A_X = [v_1, ..., v_{n-1}, v_n]^{-1}.$$ Then it follows that $$A_{Y} = [RFR^{-1} v_1, ..., RFR^{-1} v_{n-1}, - RFR^{-1} v_n]^{-1}.$$
    The composition $A_{Y}^{-1} \circ A_{X}$ is then
    \[RFR^{-1} \circ [v_1, ..., v_{n-1}, -v_n] \circ [v_1, ..., v_{n-1}, v_n]^{-1}.\]
    The matrix $RFR^{-1}$ is reflection across $\Hbb$ and the matrix $v_1, ..., v_{n-1}, -v_n] \circ [v_1, ..., v_{n-1}, v_n]^{-1}$ is reflection across $\operatorname{span}(v_1, ..., v_{n-1})$.
\end{proof}

\begin{remark}
    However this expression $A_{Y}^{-1} \circ A_X$ can never be equal to $RFR^{-1}$. Indeed suppose for contradiction it is, then since $RFR^{-1}$ is invertible, this would imply that $[v_1, ..., v_{n-1}, -v_n] \circ [v_1, ..., v_{n-1}, v_n]^{-1} = I$, so 
    \[[v_1, ..., v_{n-1}, -v_n] = ([v_{1}, ..., v_{n-1}, v_n])^{-1})^{-1} = [v_1, ..., v_{n-1}, v_n] \implies v_n = 0,\]
    which contradicts to the fact that $[v_1, ..., v_n]$ is invertible.
\end{remark}

We may now prove Theorem~\ref{thm::chiral_detection} as follows.
\begin{proof}[Proof of Theorem~\ref{thm::chiral_detection}]
    Write $\operatorname{Fr}(X) = (v_1, ..., v_{n-1})$. For each vector $v$ looking at $X$, we are looking at $\operatorname{flip}_{\Hbb} \circ \operatorname{flip}_{\operatorname{span}(v_1, ..., v_{n-1})}(v)$ by Lemma~\ref{lem::two_flips} on $\operatorname{flip}_{\Hbb} X$. The latter is equivalent to looking at $\operatorname{flip}_{\operatorname{span}(v_1, ..., v_{n-1})}(v)$ at $X$, by canceling out $\operatorname{flip}_{\Hbb}$ on both sides.
\end{proof}

\subsection{Proofs in Section~\ref{sec:circ-completeness}}

In this part, we will prove Theorem~\ref{thm::completeness}. This will involve some concepts from measure theory (specifically the notion of an equidistributed sequence and Corollary~\ref{cor::equi_sampling_intersect}), which we discuss in Appendix~\ref{app::measure_theory}. For our purposes, we explain equidistribution again below more formally.

\begin{definition}
Let $\mathbb{d}$ be a discretization parameter. We use $\texttt{set}(\mathbb{d})$ to denote the underlying set of points given by all the lists in $\mathbb{d}$. More formally, $\texttt{set}(\mathbb{d}) \coloneqq \bigcup_{k, j} \{p_{k, j}\}$.
\end{definition}

\begin{definition}
Let $\mathbb{d}_n, n = 1, 2, ...$ be a sequence of discretization parameters. We say $\{\mathbb{d}_n\}_{n \geq 1}$ is \textbf{equidistributed} if the sampling $\texttt{set}(\mathbb{d}_n)$ is equidistributed, in the sense of Definition~\ref{def::equidistributed}, with respect to the normalized spherical measure on $S^{n-1}$.
\end{definition}

We also record a well-known fact in point-set topology. For completeness, we write down a proof.
\begin{lemma}\label{lem::neighbor_diff}
Let $f, g: X \to Y$ be continuous functions between topological spaces such that $Y$ is Hausdorff. If there is a point $x \in X$ such that $f(x) \neq g(x)$, then there is an open neighborhood $U \subseteq X$ containing $x$ such that $f(x') \neq g(x')$ for all $x' \in U$.
\end{lemma}

\begin{proof}
Let $f(x), g(x) \in Y$ be distinct points. Since $Y$ is Hausdorff, there exists open subsets $V_1, V_2 \subseteq Y$ containing $f(x), g(x)$ respectively such that $V_1 \cap V_2 = \emptyset$. Now consider the open set $U \coloneqq f^{-1}(V_1) \cap g^{-1}(V_2)$ in $X$, which contains the point $x$. For any $x' \in U$, we see that $f(x') \in V_1$ and $g(x') \in V_2$, and hence $f(x') \neq g(x')$.
\end{proof}

We will now prove Theorem~\ref{thm::completeness} as follows. Morally, Theorem~\ref{thm::completeness} is saying that admissible $\Phi$ is a complete invariant on the rotational orbits of shapes in $\mathcal{S}$.

\begin{proof}[Proof of Theorem~\ref{thm::completeness}]
Let $A_{X}, A_{Y} \in \operatorname{SO}(n)$ be the rotational matrices associated to $X$ and $Y$. By Theorem~\ref{thm::h_invariance}, we have that
\[\mathfrak{C}(X, \Phi, \operatorname{Fr}, \mathbb{d}_m) = \mathfrak{C}(A_X \cdot X, \Phi, \operatorname{Fr}, \mathbb{d}_m) \text{ and } \mathfrak{C}(Y, \Phi, \operatorname{Fr}, \mathbb{d}_m) = \mathfrak{C}(A_Y \cdot Y, \Phi, \operatorname{Fr}, \mathbb{d}_m).\]
It then suffices to prove that
\[\mathfrak{C}(A_X \cdot X, \Phi, \operatorname{Fr}, \mathbb{d}_m) \neq \mathfrak{C}(A_Y \cdot Y, \Phi, \operatorname{Fr}, \mathbb{d}_m)\]
for $m$ sufficiently large. We first note that $\operatorname{Fr}(A_X \cdot X) = \operatorname{Fr}(A_Y \cdot Y)$ is equal to $(e_1, ..., e_{n-1})$ of $\mathbb{R}^n$, hence the directions sampled in the circle method for both $A_X \cdot X$ and $A_Y \cdot Y$ are the same. Since $X$ and $Y$ are in two different rotational orbits, we know that $A_X \cdot X \neq A_Y \cdot Y$. Since $\Phi$ is admissible, there is at least one vector $v \in S^{n-1}$ such that $\Phi(A_X \cdot X)(\nu) \neq \Phi(A_Y \cdot Y)(\nu)$. The admissibility of $\Phi$ and Lemma~\ref{lem::neighbor_diff} then implies that there is an open neighborhood $U \subseteq S^{n-1}$ containing $\nu$ such that,
\[\Phi(A_X \cdot X)(\omega) \neq \Phi(A_Y \cdot Y)(\omega), \text{ for all } \omega \in U.\]
Since $U$ is non-empty and open, its value under the normalized spherical measure is positive. The theorem now follows from Corollary~\ref{cor::equi_sampling_intersect}, as the sequence $\{\mathbb{d}_n\}_{n \geq 1}$ is equidistributed. 
\end{proof}

\begin{remark}\label{rmk::challenge}
The $N$ chosen in Theorem~\ref{thm::completeness} depends on the input $X$ and $Y$. In general, when $\Phi = \operatorname{PHT}$, this $N$ need not be uniformly bounded. The reasoning is similar to why the usual PHT also need not have a uniform bound on the number of directions needed to distinguish all shapes, as explained in \cite{CurryMukherjeeTurner2022}. However, if one impose certain constraints onto $\mathcal{S}$, then the number of directions required for reconstruction (in the un-equivariant case) can admit a uniform bound independent of the input shapes. The approach taken in \cite{CurryMukherjeeTurner2022} is, roughly, to take $\mathcal{S}$ as geometrically embedded simplicial complexes such that (i) each embedded complex $K$ is not ``too flat" near any vertices and (ii) for any $\delta$-ball of directions, no embedded complex $K$ has ``too many critical values". By imposing these certain uniform constraints on $\mathcal{S}$, they were able to obtain a uniform estimate. However, the directions they sampled on depended on the input shapes. Finding a uniform bound from a uniform list of directions independent of the input appears to be a challenge to the entire TDA community. Note that however if $X$ and $Y$ are point clouds, \cite{CurryMukherjeeTurner2022} did show that one can distinguish them in a fixed set of directions.
\end{remark}

Before we prove Proposition~\ref{prop::measure_zero_case}, we first clarify what we mean by genericity.

\begin{definition}\label{def::generic}
Let $Z$ be a topological space. A subset $S \subseteq Z$ is \textbf{meagre} if it is a countable union of subsets $S_i$ where the closure of each $S_i$ has empty interior. The complement of a meagre set is called a \textbf{comeagre set}. A property $P$ is \textbf{generic} on $Z$ if it holds outside of a meagre subset of $Z$.
\end{definition}

\begin{proof}[Proof of Proposition~\ref{prop::measure_zero_case}]
Note that any compact non-empty subset $S \subseteq \Rbb^n$ attains a maximum $M$ under the function $||-||^2: S \to \Rbb_{\geq 0}$ that sends $s \in S$ to its distance to the origin. Now observe that an $\operatorname{SO}(n)$-equivariant frame function $\operatorname{Fr}_{X, Y}$ exists for $X$ and $Y$ if the following condition occurs:
\begin{itemize}
    \item For any $A \in \operatorname{SO}(n)$ that is not the identity matrix, $A \cdot X \neq X$ (resp. $A \cdot Y \neq Y$). Indeed, in this case, for any such shape $S$, a frame function can be chosen by specifying $\operatorname{Fr}(A \cdot X) = A$ (which is well-defined as for any $A \neq B$, $A \cdot X \neq B \cdot X$.). The matrix $A$ gives back a list of $(n-1)$ orthonormal vectors that varies equivariantly.
\end{itemize}
Let us now write $\mathcal{S}^{\max}_0 \subset \mathcal{S}^{\max}$ as the sub-collection of all $S$ that is not fixed by $A$ for any non-identity $A \in \operatorname{SO}(n)$. It suffices to show that the complement of $S^{\max}_0  \times S^{\max}_0$ is meagre in $\mathcal{S}^{\max} \times \mathcal{S}^{\max}$, since a subset of a meagre set is meagre. Since the product of two comeagre sets is comeagre, it suffices to check that $\mathcal{S}^{\max}_0$ is comeagre in $\mathcal{S}^{\max}$.\\\\
We will in fact show that $\mathcal{S}^{\max}_0$ forms an open dense subset of $\mathcal{S}^{\max}$, and this will directly imply it is comeagre (the complement of $\mathcal{S}^{\max}_0$ will be closed and nowhere dense). We check this on $\mathcal{S}^{\max}_0$ into two steps.
\begin{enumerate}
    \item \textbf{Open:} We show that the complement is closed. Indeed, suppose we have a sequence of $S_j \in (\mathcal{S}^{\max}_0)^c$ that converges to $\lim_j S_j = S \in \mathcal{S}^{\max}$, we wish to show that $S \in (\mathcal{S}^{\max}_0)^c$. Indeed, by definition each $S_j$ has some non-identity $A_j \in \operatorname{SO}(n)$ such that $A_j \cdot S_j = S_j$. Observe that the powers $A_j^k$ also fix $S_j$ and forms a subgroup of $\operatorname{SO}(n)$.\\\\
    Note that $\operatorname{SO}(n)$ has no small subgroups, which means that there is a open neighborhood $U$ around the identity $e$ such that any subgroup of $\operatorname{SO}(n)$ contained in $U$ must be the trivial subgroup. This follows from Lemma 4.3.1 of \citep{milicic_representation_theory}, which proves this form $\operatorname{GL}_n(\Cbb)$ and hence $\operatorname{SO}(n) \subset \operatorname{GL}_n(\Rbb) \subset \operatorname{GL}_n(\Cbb)$ by considering the subspace topology. The subgroup generated by $A_j$ is a subgroup of $\operatorname{SO}(n)$, so by the no-small-subgroup property, there is some $B_j \coloneqq A_j^k$ such that $B_j \not \in U$.\\\\
    Now since $\operatorname{SO}(n)$ is compact and it is a metric space, it is also sequentially compact, so there is a subsequence $B_{a_k}$ such that $\lim_k B_{a_k} \to B \in \operatorname{SO}(n)$. Since $U$ is open, its complement is closed. It follows that since $B \notin U$, $B$ is not the identity. Thus, we have that
    \[B \cdot S =(\lim_k B_{a_k}) \cdot S = \lim_k B_{a_k} \cdot S_{a_k} = \lim_k S_{a_k} = S.\]
    Thus, we have that $S \in (\mathcal{S}_0^{\max})^{c}$, so the  complement is closed.
    \item \textbf{Dense:} For any non-empty compact set $S$ in $\Rbb^n$. Since $S$ is compact and non-empty, there is a (possibly non-unique) point $p \in S$ that is furtherest away from the origin (say by distance $R$). Now consider a sequence of compact non-empty subsets
    \[S_j = S \cup \ell_1 \cup ... \cup \ell_{n},\]
    where $\ell_i = \{p + t A e_i\ |\ 0 \leq t \leq \frac{i}{nj}\}$ and $e_i$ is the $i$-th standard basis vector, and $A \in \operatorname{SO}(n)$ is a matrix that transforms the basis such that the vectors lie outside of $B_R(0)$. Then observe clearly that $\lim_{j \to \infty} d_H(S_j, S) = 0$, so $S_n$ converges to $S$. Furthermore, each $S_j$ is not fixed by $A \in \operatorname{SO}(n)$ other than $A = I$.
\end{enumerate}
\end{proof}
\begin{remark}
The condition of Proposition~\ref{prop::measure_zero_case} is also reasonable in practice, as many real-world data will have tiny fluctuations in their distances from the origin.
\end{remark}
\begin{proof}[Proof of Proposition~\ref{prop::expressivity}]
Since $\mathfrak{C}^{\operatorname{set}}$ is a function of $\mathfrak{C}$, clearly any pair of shapes that $\mathfrak{C}^{\operatorname{set}}$ can tell part can also be told apart by $\mathfrak{C}$. Now for the second part of the statement, consider the two shapes $X, \sigma X$ as in Figure~\ref{fig:circ2d}, the frame function $\operatorname{Fr}$ chosen to output $(0, 1)$ on both $X$ and $Y$, and the discretization parameter $\mathbb{d}$ to be the four points listed in the figure. We also choose $\Phi$ to be say, PHT. Observe that the output of $\operatorname{PHT}$ along a direction $v$ depends only on the sublevel sets witnessed by $v$.\\\\
In this case, observe that direction $0$ in $X$ and directions $0$ in $\sigma X$ have the same sublevel sets, and likewise for direction $1$ on $X$ compared to direction $3$ on $\sigma X$, direction $2$ on $X$ compared to direction $2$ on $\sigma X$, and direction $3$ on $X$ compared to direction $1$ on $\sigma X$. Thus, the underlying set of outputs, after forgetting about order, would be the same (so $\mathfrak{C}^{\operatorname{set}}$ has the same output). However, along direction 1, the orange vertex in $\sigma X$ creates a new connected component before merging with the existing component, whereas every nonempty sublevel set of $X$ is connected. Thus, the corresponding zeroth persistence diagrams differ, and hence so do the ordered scans.
\end{proof}

\subsection{Local Stability of Transform-Guided Frames}\label{sec::local_stability}
In this section, we will prove that the transform-guided frame in Definition~\ref{def::trg_frame} satisfies a suitable local stability condition for geometric graphs. For the full statement to make sense, we first discuss a suitable topology on (moduli) space of embeddings of a graph.
\begin{definition}
Let $G$ be an abstract graph with $n$ vertices $w_1, ..., w_n$. For any embedding $\phi: G \to \Rbb^3$, we can view $G$ as an element $(\phi(w_1), ..., \phi(w_n)) \in (\Rbb^3)^n$.
\end{definition}

Given a point $\Vec{v} = (v_1, ..., v_n) \in (\Rbb^3)^n$, we may also attempt to view it as an embedding $\phi_{\Vec{v}}$ of $G$ in $\Rbb^3$, with $w_1 \mapsto v_1, ..., w_n \mapsto v_n$, with edges added as straight lines between the $v_i$'s. However, for a typical graph $G$, clearly not every $(v_1, ..., v_n)$ would give an embedding.
\begin{definition}
We write $\mathcal{M}_{G} \subseteq (\Rbb^3 - \{0\})^n$ as the collection of all points $\Vec{v} = (v_1, ... ,v_n) \in (\Rbb^3 - \{0\})^{n}$ such that $\phi_{\Vec{v}}$ is an embedding of $G$. We call this the \textbf{moduli space of embeddings of $G$}. Note for technicality, we enforce that the vertex embeddings do not send anything to the zero vector.
\end{definition}

The following is a statement that matches our usual intuition that a graph in $\Rbb^3$ should generically be embedded.
\begin{lemma}
$\mathcal{M}_{G}$ is an open dense subset of $(\Rbb^3 - \{0\})^n$ whose complement has measure zero.
\end{lemma}

The lemma should be standard to experts of piece-wise linear topology. For completeness, we provide a proof below.
\begin{proof}
Note that the proof of Lemma 3.2.2 of \cite{lazarus2020pl} explains that a graph $G$ being embedded is given by a finite set of open conditions in $\Rbb^3$. The collection of points where at least one vector is zero is a closed subset, so its complement is open. Thus, $\mathcal{M}_{G}$ is an open subset of $(\Rbb^3 - \{0\})^n$. To show the remaining statements, we observe that if $\phi_{\Vec{v}}$ is not an embedding, then it must be the case that there is some $k$ such that $k+2$ vertices lie on a hyperplane of dimension $k$. This means that the complement is contained in a closed algebraic variety not of full dimensions, and hence has measure zero. It also follows that $\mathcal{M}_{G}$ is dense in $(\Rbb^3 - \{0\})^n$.
\end{proof}

Note that $\mathcal{M}_{G}$ is naturally a metric space, so its topology allows us to talk about local perturbations of an embedding of $G$. Before we formally state the local stability statement, we also make the following observation.
\begin{definition}
For an embedded graph given by $\Vec{v} \in \mathcal{M}_{G}$, the transform-guided frame in Definition~\ref{def::trg_frame}, if well-defined, produces a pair of orthonormal vectors. Definition~\ref{def::circle_method} tells us that this list extends uniquely to a special orthogonal matrix $A_{\Vec{v}} \in \operatorname{SO}(3)$. From here, we define
\[\operatorname{Fr}^{trg}(\Vec{v}) \coloneqq A_{\Vec{v}}.\]
\end{definition}
We use $||\bullet||_{F}$ to denote the Frobenius norm on $\operatorname{SO}(3)$. Now we state the local stability property of the transform-guided frame.
\begin{definition}\label{def::unique_constructed}
Let $G$ be an abstract graph such that there is an embedding given by $\Vec{v} \in \mathcal{M}_{G}$. We say that $\operatorname{Fr}^{\operatorname{trg}}(\Vec{v})$ can be \textbf{uniquely constructed} if:
\begin{enumerate}
    \item The centered vertex vectors $x_i = v_i - \frac{1}{n} \sum_{j=1}^n v_j$ are non-zero and are pairwise linearly independent.
    \item $\operatorname{Fr}^{\operatorname{trg}}(\Vec{v})$ has the two unique maximizers, following Definition~\ref{def::trg_frame}, for fixed non-zero $W_a, W_b$.
\end{enumerate}
\end{definition}

\begin{proposition}\label{prop::frame_local_stability}
Let $G$ be an abstract graph such that there is an embedding given by $\Vec{v} \in \mathcal{M}_{G}$. Suppose that $\operatorname{Fr}^{\operatorname{trg}}(\Vec{v})$ can be uniquely constructed.\\\\
Then $\operatorname{Fr}^{\operatorname{trg}}$ is locally stable. This means that there is a neighborhood $U$ of $\Vec{v}$ in $\mathcal{M}_{G}$ such that for any $\Vec{w} \in U$, $\operatorname{Fr}^{trg}(\Vec{w})$ can be uniquely constructed and for any sequence $\Vec{w}_j, j = 0, 1, 2, ...$ in $U$, 
\[\lim_j d_{\mathcal{M}_{G}}(\Vec{w}_j, \Vec{v}) = 0 \implies \lim_{j} ||\operatorname{Fr}^{\operatorname{trg}}(\Vec{w}_j) - \operatorname{Fr}^{\operatorname{trg}}(\Vec{v})||_{F} = 0.  \]
\end{proposition}
\begin{proof}
Let us first show existence. Note that a sufficient (but not necessary) criterion for $\operatorname{Fr}^{\operatorname{trg}}$ to exist uniquely is that:
\begin{enumerate}[label=(\alph*)]
    \item The first argmax in Definition~\ref{def::trg_frame} has a unique maximizer $q_1$.
    \item The centered vertex vectors are nonzero and pairwise linearly independent.
    \item The second maximization in Definition~\ref{def::trg_frame} admits a unique maximizer $w^\ast$.
\end{enumerate}
Here we also set the second frame vector as $q_2=u_{w^\ast}$. Now we recall and observe that:
\begin{enumerate}
    \item By Lemma 4.8 of \cite{CurryMukherjeeTurner2022}, $\operatorname{PHT}(X)$ is a continuous function on $S^2$ for a geometric graph $X$.
    \item By the stability of PH \cite{Cohen-Steiner_Edelsbrunner_Harer_2006}, $\operatorname{PHT}(-)(\nu)$ for a fixed $\nu$ is continuous with respect to perturbation of the geometric graph $X$ in $\mathcal{M}_{G}$.
    \item Furthermore, persistence landscape and its vectorization depends continuously on the persistence diagrams (Theorem 13 of \cite{JMLR:v16:bubenik15a}).
    \item It follows that the assignment $(X, \nu) \mapsto \psi_{X}(\nu)$ outlined in the transform-guided frame is continuous, as for pairs $(X_1, \nu_1)$ and $(X_2, \nu_2)$, the $\ell_{\infty}$-difference of their respective filtration functions can be bounded in terms of that on $X_1$ and $X_2$, as well as $\nu_1$ and $\nu_2$.
\end{enumerate}
Thus we see that Condition (a) is an open condition for a fixed $W_a$ as $\psi_{X}(\nu)$ is continuous in both variables, and Condition (c) is likewise similarly an open condition. Furthermore (b) is clearly an open condition as well. Thus, we see that there is an open set $U$ containing $\Vec{v}$ satisfying Condition (a), (b), (c).\\\\
Note that to show local stability, it suffices to show that there is some neighborhood $U$ of $\Vec{v}$ for which $\operatorname{Fr}^{\operatorname{trg}}: U \to \operatorname{SO}(3)$ is a well-defined continuous function with respect to $d_{\mathcal{M}_G}$ on $U$ and the Frobenius metric on $\operatorname{SO}(3)$. Since $q_1$ and $q_2$ varies continuously on $U$, evidently the function $\operatorname{Fr}^{\operatorname{trg}}$ can be written in coordinates as the unique extension of $(q_1, q_2)$, which is then continuous on $U$. This respects the Frobenius metric and hence local stability is obtained.
\end{proof}
\begin{remark}\label{rmk::explanation}
One might wonder whether or not it is possible to construct a frame $\operatorname{Fr}$ that is both equivariant and globally stable (i.e., continuous on the maximum possible region where it is defined). This is however not quite possible and is a well-documented concern of the equivariant and geometric deep learning community (\cite{pmlr-v235-baker24a, pmlr-v235-dym24a}). Here, we illustrate why with the following intuition.\\\\
Suppose that such $\operatorname{Fr}$ does exist and consider a shape $X$ that is almost symmetric but not quite. One can imagine that there is some $A \in \operatorname{SO}(n)$ that is quite far from the origin, but $A \cdot X$ and $X$ appear to be very approximately similar, but their frames, since required to be equivariant, need to differ by $A$. This exhibits a phenonmenon where the two shapes are approximately close but their resulting frames seem far away, and hence global instability.\\\\
Proposition~\ref{prop::frame_local_stability} guarantees, however, that this would not be an issue for sufficiently close embeddings for the transform-guided frame.
\end{remark}

\newpage
\section{Background on Measure Theory}\label{app::measure_theory}

In this section, we give a brief introduction to measure theory, introducing only the necessary concepts needed for the proofs and equidistribution. We refer the reader to \cite{folland_real} for a comprehensive coverage of the subject, and to \cite{probability_convergence, Klenke2008} for probability measures specifically.

\begin{definition}
Let $\mathfrak{X}$ be a topological space.
\begin{enumerate}
    \item A $\sigma$-algebra $\Sigma$ (thought of as \textbf{measurable subsets} of $\mathfrak{X}$) is a collection of subsets of $\mathfrak{X}$ such that $\mathfrak{X} \in \Sigma$ and $\Sigma$ is closed under taking complements and countable unions.
    \item A \textbf{measure} $\mu$ with respect to $(X, \Sigma)$ is a function $\mu: \Sigma \to [0, +\infty]$ such that $\mu(\emptyset) = 0$, $\mu(E) \leq \mu(F)$ for $E \subseteq F \in \Sigma$, for any countable collection of pairwise disjoint subsets $\{E_k \in \Sigma\}_{k \geq 1}$, $\mu(\bigcup_{k \geq 1} E_k) = \sum_{k = 1}^{\infty} \mu(E_k)$.
    \item A measure $\mu$ is a \textbf{probability measure} if $\mu(\mathfrak{X}) = 1$.
    \item A \textbf{measure space} is the space $(\mathfrak{X}, \Sigma, \mu)$ of a topological space $\mathfrak{X}$, a choice of $\sigma$-algebra $\Sigma$, and a compatible measure $\mu$.
    \item A measure space $(\mathfrak{X}, \Sigma, \mu)$ is a \textbf{probability measure space} if $\mu$ is a probability measure.
    \item A function $f: (X, \Sigma_X) \to (Y, \Sigma_{Y})$ is \textbf{measurable} if $f^{-1}(S) \in \Sigma_{X}$ for all $S \in \Sigma_{Y}$. 
\end{enumerate}
\end{definition}

It is often reasonable to require all open sets in $\mathfrak{X}$ to be measurable, and this motivates the following definition.
\begin{definition}
    Let $\mathfrak{X}$ be a topological space. The \textbf{Borel $\sigma$-algebra} $\mathcal{B}_{\mathfrak{X}}$ is the smallest $\sigma$-algebra containing all open subsets of $\mathfrak{X}$. Continuous functions between measure spaces with Borel $\sigma$-algebras are measurable.
\end{definition}

From now on, for simplicity we take $\Sigma$ to be the Borel $\sigma$-algebra and omit the notation. A great benefit of measure theory is it allows us to formalize the theory of integrals in different settings.

The theory of integrals is built using what are called simple functions.
\begin{definition}
Let $f: \mathfrak{X} \to \mathbb{R}$ be a measurable function. We say $f$ is \textbf{simple} if it is of the form
\[f = \sum_{i = 1}^n a_i \mathbbm{1}_{A_i}, a_i \in \mathbb{R}, A_i \in \mathcal{B}_{\mathfrak{X}},\]
and $\mathbbm{1}_{A_i}$ is the indicator function on $A_i$ that sends $x \in \mathfrak{X}$ to $1$ if $x \in A_i$ and $0$ otherwise.
\end{definition}

\begin{definition}
Given a measure space $(\mathfrak{X}, \mathcal{B}_{\mathfrak{X}}, \mu)$, we define its theory of \textbf{integrals} as follows. Let $f: \mathfrak{X} \to \mathbb{R}$ be measurable.
\begin{enumerate}
    \item Let $f$ be a non-negative simple function with values $a_1, ..., a_n$. then
    \[\int_{\mathfrak{X}} f d\mu \coloneqq \sum_{i  = 1}^n a_i \mu(f^{-1}(a_i)).\]
    \item For any nonnegative measurable function $f$, we define
    \[\int_{\mathfrak{X}} f d\mu \coloneqq \sup \{\int_{\mathfrak{X}} g d\mu: g: \mathfrak{X} \to \mathbb{R}_{\geq 0} \text{ is simple and } g \leq f\}.\]
    \item For a general measurable function $f: \mathfrak{X} \to \mathbb{R}$, we write
    \[f = f^+ - f^{-}\]
    where $f^+ = \max(0, f)$ and $f^{-} = \max(0, -f)$. We then define
    \[\int_{\mathfrak{X}} f d\mu \coloneqq \int_{\mathfrak{X}} f^+ d\mu - \int_{\mathfrak{X}} f^- d\mu,\]
    provided that at least one of the two integrals on the right-hand side is finite. If both are finite, we say that $f$ is integrable.
\end{enumerate}
\end{definition}

\begin{example}
Here are some examples of measures and their respective theory of integrals.
\begin{enumerate}
    \item Let $x \in \mathfrak{X}$, the \textbf{Dirac measure} is a measure on $\mathfrak{X}$ defined by,
    \[\mu_{x}(S) \coloneqq \begin{cases}
        1, x \in S\\
        0, x \not \in S
    \end{cases}.\]
    This has the property that
    \[\int_{\mathfrak{X}} f d\mu_{x} = f(x).\]
    \item The standard \textbf{Lebesgue measure} on $\mathbb{R}^n$ (see Section 1.5 and 2.6 of \cite{folland_real}) recovers the usual theory of integrals.
    \item The unit sphere $S^{n-1} \subseteq \mathbb{R}^{n}$ is equipped with the \textbf{spherical measure} (see Section 2.7 of \cite{folland_real}) and recovers the usual spherical integrals. We can normalize the spherical measure to obtain a probability measure.
\end{enumerate}
\end{example}

For the remainder of this section, we assume that $X$ is a metric space equipped with its Borel $\sigma$-algebra.

\begin{definition}
A sequence of probability measures $\mu_n$ for $n = 1, 2, ...$ \textbf{weakly converges} (or \textbf{converges weakly}) to a probability measure $\mu$ if for all bounded continuous functions $f: \mathfrak{X} \to \mathbb{R}$,
\[\lim_{n \to \infty} \int_{\mathfrak{X}} f d\mu_n = \int_{\mathfrak{X}} f d\mu.\]
\end{definition}

\begin{theorem}[Portmanteau Theorem, see Theorem 2.1 of \cite{probability_convergence}]\label{thm::portmantaeu}
    A sequence of probability measures $\{\mu_n\}_{n \geq 1}$ weakly converges to $\mu$ if and only if for any open set $U \subseteq \mathfrak{X}$,
    \[\liminf_n \mu_n(U) \geq \mu(U).\]
\end{theorem}

\begin{definition}
A \textbf{sampling} $P$ of $(\mathfrak{X}, \mu)$ is a function \[P: \{1, 2,\ ...\} \to \{\text{Non-Empty Finite Subset of }\mathfrak{X}\}.\]
We write $P_n$ as $P(n) \subset \mathfrak{X}$.
\end{definition}

\begin{definition}\label{def::equidistributed}
A sampling $P$ of $(\mathfrak{X}, \Sigma, \mu)$ is \textbf{equidistributed} if the probability measures
\[\Bigl\{\frac{1}{|P_n|} \sum_{x \in P_n} \mu_{x}\Bigr\}_{n \geq 1}  \text{ converges weakly to } \mu. \]
\end{definition}

\begin{example}
The examples of interests to this work are as follows. Let $\mathfrak{X} = S^{m-1}$ with the normalized spherical measure. An equidistributed sampling $P$ of $\mathfrak{X}$ could be a way to sample points uniformly on $S^{m-1}$ that gets finer as $n$ increases. This is implied by the strong law of large numbers.
\end{example}

As a corollary of the Portmanteau theorem, we have the following.
\begin{corollary}\label{cor::equi_sampling_intersect}
    Let $P$ be an equidistributed sampling of $(\mathfrak{X}, \mu)$ and $U$ be an open set such that $\mu(U) > 0$, then $P_n \cap U \neq \emptyset$ for all $n$ sufficiently large.
\end{corollary}

\begin{proof}
    By Portmanteau theorem (Theorem~\ref{thm::portmantaeu}), we have that
    \[\liminf_n \frac{1}{|P_n|} \sum_{x \in P_n} \mu_x(U) = \liminf_n \frac{|U \cap P_n|}{|P_n|} \geq \mu(U) > 0. \]
    This means that the infimum of $\frac{|U \cap P_m|}{|P_m|}$ for $m \geq n$ is greater than $0$ as $n \to \infty$. This implies that the numerator $|U \cap P_k|$ can only be $0$ for finitely many $k$.
\end{proof}

\newpage
\section{Translational Invariance of General Shapes}\label{app:translation}

Let $\mathcal{S}$ be a collection of shapes (as in Definition~\ref{def::shapes}). When $\mathcal{S}$ is the collection of embedded finite graphs or finite simplicial complexes, we described in Section~\ref{sec::background} a way to center the all the shapes at the origin by taking the average of the vertices and subtract the average vector.

One might wonder if it would be possible to encode translation invariance for $\mathcal{S}$ in general. We formally encode this as follows:

\begin{definition}
Let $\mathcal{S}$ be a collection of shapes in $\Rbb^n$ (as in Definition~\ref{def::shapes}). We say \textbf{translational invariance can be achieved} on $\mathcal{S}$ if there exists a function (called the \textbf{center function})
\[\operatorname{center}: \mathcal{S} \to \Rbb^n\]
such that for all $X \in \mathcal{S}$, $A \in O(n)$, and $v \in \Rbb^n$, we have
\[\operatorname{center}(A \cdot X + v) = A \cdot \operatorname{center}(X) + v.\]
\end{definition}

Note that whenever such \textbf{center function} exists, we can always place $X$ at the center via the isometry
\[X \mapsto X - \operatorname{center}(X) \in \mathcal{S}.\]
For a shape $X$ and its translation $X + v$, we have that
\[(X + v) - \operatorname{center}(X + v) = X + v - \operatorname{center}(X) - v = X - \operatorname{center}(X),\]
so they are centered to the same shape.

\begin{example}
The centers in Section~\ref{sec::background} are valid center functions.
\begin{enumerate}[noitemsep,topsep=0pt]
    \item If $\mathcal{S}$ is the collection of embedded finite (non-empty) graphs in $\Rbb^n$, then
    \[\operatorname{center}(G) \coloneqq \frac{1}{|V(G)|} \sum_{v \in V(G)} v\]
    is a center function.
    \item If $\mathcal{S}$ is the collection of embedded finite (non-empty) simplicial complexes in $\Rbb^n$, then
    \[\operatorname{center}(K) \coloneqq \frac{1}{|V(K)|} \sum_{v \in V(K)} v\]
    is a center function.
\end{enumerate}
\end{example}

It is less obvious whether such center functions could exist for an arbitrary collection of shapes. An idea one might have is to use the integral definition of centroids, but this is not well-defined if the shape has zero volume (i.e., embedded graphs).

The purpose of this appendix section is to prove the following.
\begin{proposition}\label{prop::translation_ok}
    Translational invariance can be achieved on any collection of shapes defined as in Definition~\ref{def::shapes} (i.e., a collection of non-empty compact subsets closed under Euclidean isometries). 
\end{proposition}

We prove Proposition~\ref{prop::translation_ok} using the concept of Chebyshev centers (see \cite{Amir1986} for example). The conclusion should not be surprising to experts on inner product spaces.
\begin{definition}
    Let $X$ be a compact non-empty subset of $\mathbb{R}^n$, the \textbf{Chebyshev center} of $X$ is the center of the smallest closed ball in $\mathbb{R}^n$ that contains $X$. Formally, it is denoted:
    \[\operatorname{cc}(X) \coloneqq \argmin_{y \in \Rbb^n} \sup_{x \in X} ||x - y||^2.\]
\end{definition}

The following lemma is well-known, and we include its proof for completeness.

\begin{lemma}\label{lem::chebyshev}
Let $X$ be a compact non-empty subset of $\mathbb{R}^n$. The Chebyshev center $\operatorname{cc}(X)$ is well-defined and unique. Furthermore, for any $v \in \Rbb^n$ and $A \in O(n)$,
\[\operatorname{cc}(A \cdot X + v) = A \cdot \operatorname{cc}(X) + v.\]
\end{lemma}

\begin{proof}
The well-definedness follows from $X$ being compact in $\Rbb^n$, as $X$ is in particular closed and bounded. Now suppose $y_1$ and $y_2$ are two vectors that both minimize $\sup_{x \in X} ||x - y||^2$, with value $L$, and $y_1 \neq y_2$. Now consider the midpoint $m = \frac{y_1 + y_2}{2}$, then for any $x \in X$, we have that
\[||x - m||^2 = ||x - (y_1 + y_2)/2||^2 = \frac{1}{4} ||2x - y_1 - y_2||^2 = \frac{1}{4} ||(x - y_1) + (x - y_2)||^2\]
\[= \frac{1}{4} (||x - y_1||^2 + 2\langle x - y_1, x - y_2 \rangle + ||x - y_2||^2).\]
On the other hand, we know that
\[\frac{1}{4} ||(x - y_1) - (x - y_2)||^2 = \frac{1}{4} ||y_1 - y_2||^2 \]
and is also equal to
\[\frac{1}{4} (||x - y_1||^2 - 2\langle x - y_1, x - y_2 \rangle + ||x - y_2||^2).\]
Thus, we have that
\[||x - m||^2 + \frac{1}{4} ||y_1 - y_2||^2 = \frac{1}{2} (||x - y_1||^2 + ||x - y_2||^2).\]
Taking the supremum over $x \in X$ shows that
\[\sup_{x \in X} || x - m ||^2 \leq \frac{1}{2}(L + L) - \frac{1}{4} ||y_1 - y_2||^2 = L - \frac{1}{4} ||y_1 - y_2||^2 .\]
Since $y_1 \neq y_2$, we conclude that $m$ is a smaller minimizer than $y_1$ or $y_2$, which is a contradiction. Thus, we see that $\operatorname{cc}(X)$ is unique.\\

Finally, the last statement follows from the observation that
\[\operatorname{cc}(A \cdot X + v) = \argmin_{y \in \Rbb^n} \sup_{x \in X} ||(A \cdot x + v) - y||^2 = \argmin_{y = A \cdot w + \nu \in \Rbb^n} \sup_{x \in X} ||(A \cdot x + v) - ((A \cdot w) + v)||^2 \]
\[= \argmin_{y = A \cdot w + \nu \in \Rbb^n} \sup_{x \in X} ||A \cdot x + v - (A \cdot w) - v||^2 \]
\[= \argmin_{y = A \cdot w + \nu \in \Rbb^n} \sup_{x \in X} ||A(x - w)||^2 \]
\[= \argmin_{y = A \cdot w + \nu \in \Rbb^n} \sup_{x \in X} ||x - w||^2\]
\[= A \cdot cc(X) + v.\]
\end{proof}

Now we will prove Proposition~\ref{prop::translation_ok}.
\begin{proof}[Proof of Proposition~\ref{prop::translation_ok}]
Let $\mathcal{S}^{\max}$ be the collection of all non-empty compact subsets in $\Rbb^n$. Note that any collection of shapes $\mathcal{S}$ defined in Definition~\ref{def::shapes} must be a sub-collection of $\mathcal{S}^{\max}$. It suffices to prove a center exists for $\mathcal{S}^{\max}$, as we can restrict to $\mathcal{S}$ and $\mathcal{S}$ is closed under Euclidean isometries. Now we take $\operatorname{cc}$, the Chebyshev center, as the candidate center function on $\mathcal{S}^{\max}$. The conclusion of Proposition~\ref{prop::translation_ok} now follows from Lemma~\ref{lem::chebyshev}.
\end{proof}

\newpage

\section{Implementation Details}
\label{app:implementation}
\subsection{Pre-processing of the Input}

\paragraph{Directional transforms of a geometric graph.}
We center each shape at its centroid and (optionally) rescale it so that the root-mean-square distance of its vertices from the origin is one. For a direction $\nu$, the vertex $x_i$ enters the filtration at height $\nu\cdot x_i$, and an edge enters once both endpoints have appeared. We compute persistence by the filtration values and running a union--find pass, with cost $O(N\log N+|E|,\alpha(N))$ per direction.

\begin{remark}
Among the four retrieval datasets, only QM9-OR
\citep{zhou2025qm9or} is rescaled to unit root-mean-square
radius. BZR, COX2 and DHFR retain their original coordinate
scale, so their filtration grid covers $[-2.6,2.6]$\,\AA{}.
\end{remark}

\paragraph{Vectorization of directional transforms.}
For persistence landscapes \citep{JMLR:v16:bubenik15a},
we replace infinite death values by $3.0$ and sample the
first four landscape levels at $20$ equally spaced
filtration values in $[-2.6,2.6]$. Concatenating the
landscapes for $H_0$ and $H_1$ gives a $160$-dimensional
vector per direction. Euler and Betti curves are evaluated
on the same filtration grid, using the same cap for
infinite persistence intervals where applicable.

\subsection{Implementation of the Circle Method}
The circle method of Section~\ref{sec:circular-transforms} requires a frame function $\operatorname{Fr}$ and a discretization parameter $\mathbb{d}$. Here we describe the choices used for geometric molecular graphs in $\Rbb^3$, with vertices $x_1,\ldots,x_N$ at the atoms and edges $E$ along the bonds. The construction is the same for \textsc{Circ-PHT}, \textsc{Circ-ECT}, and \textsc{Circ-BCT} since we only discuss how to make the frames here while making the choice of directional transform $\Phi$ agnostic. The scan resolutions used in each experiment are reported there.

\subsubsection{Constructing the frame}\label{subsec::frame}

Here we describe two ways to construct a suitable frame. Unless indicated otherwise, we used the transform-guided frame in experiments.

\textbf{Transform-Guided Frame.} Here we outline the construction of a transform-guided frame.

\begin{definition}\label{def::trg_frame}
We take as candidates the directions from the centroid to the vertices,

$$
\varphi(X)\coloneqq
\left\{
\frac{x_i}{\lVert x_i\rVert}:x_i\neq0
\right\}.
$$

Since $\varphi(g\cdot X)=g\cdot\varphi(X)$ for every $g\in O(3)$, the candidate set moves equivariantly with the shape.

Let $\psi_X(v)\in\Rbb^{160}$ be the persistence-landscape
summary of $\operatorname{PHT}(X)(v)$ described above.
We draw $W_a,W_b\in\Rbb^{160}$ from a standard normal
distribution using \texttt{numpy.random.default\_rng(0)}
and keep them fixed across all shapes.
The first direction is
\[
v_1\coloneqq
\arg\max_{v\in\varphi(X)}
\langle W_a,\psi_X(v)\rangle.
\]

We use $\not \parallel$ to denote not parallel. For the second direction, each $w\in\varphi(X)$ with $w\not\parallel v_1$ is orthogonalized against $v_1$,

$$
u_w\coloneqq
\frac{w-\langle w,v_1\rangle v_1}
{\lVert w-\langle w,v_1\rangle v_1\rVert}.
$$

We then take $w_\ast\coloneqq\arg\max_{w\in\varphi(X),,w\not\parallel v_1}\langle W_b,\psi_X(u_w)\rangle$, set $v_2\coloneqq u_{w_\ast}$, and define $\operatorname{Fr}(X)\coloneqq(v_1,v_2)$.
\end{definition}

\paragraph{Implementation variant.}
In our experiments, after selecting the anchor direction
$v_1$, we consider both ordered pairs $(v_1,u_w)$ and
$(u_w,v_1)$ for every orthogonalized candidate $u_w$.
We select the ordered pair $(p,q)$ maximizing
\[
\langle W_a,\psi_X(p)\rangle+
\langle W_b,\psi_X(q)\rangle.
\]
Using similar reasoning as in Appendix~\ref{app::proof}, this construction is also $O(3)$-equivariant whenever
both maximizations have unique solutions.
Both orderings use the same directional PHT summaries.

In the implementation, candidate directions are constructed
from vertices satisfying $\lVert x_i\rVert>10^{-6}$,
and duplicate directions within tolerance $10^{-12}$
are removed. Each argmax selects the first maximizer.
Frame construction raises an error if fewer than two
candidate directions remain.

The motivation for the random linear scores is that scalar summaries such as total persistence can assign the same value to different directional diagrams. For a finite collection of distinct vectors $\psi_X(v)$, a continuously sampled weight vector gives distinct scores with probability one. The weights are sampled once and are not trained.

Computing $v_1$ uses at most one directional PHT per candidate and computing $v_2$ at most one more, for approximately $2N$ directional computations.

\textbf{PCA Frame.} Write $V(X)$ to denote the verticies on $X$. We can also construct an orthonormal frame by running a simple right-handed PCA on $V(X)$. Note that however this frame ignores the structure of the relationship of higher simplicies on $X$.

\begin{definition}\label{def::pca_frame}
Precisely, let $x_1,\ldots,x_N$ be the centered vertices and $C\coloneqq\frac1N\sum_i x_ix_i^\top$. Let $e_1,e_2$ be unit eigenvectors of $C$ for its two largest eigenvalues, each with its sign chosen so that $\sum_i(e_k\cdot x_i)^3>0$. From here we set $\operatorname{Fr}(X)\coloneqq(e_1,e_2)$.
\end{definition}

The frame in Definition~\ref{def::pca_frame} is uniquely
determined when the two largest eigenvalues are simple
and their corresponding third moments are nonzero.
In the implementation, we retain the sign returned by
the eigensolver whenever the absolute third moment is
below $10^{-12}$.

\subsubsection{Placing the circles}

In the canonical coordinates of Definition~\ref{def::circle_method}, one possible discretization consists of $K$ circles of constant first coordinate,

$$
C_k\coloneqq
\left\{
z_k e_1+\rho_k(\cos\theta\,e_2+\sin\theta\,e_3):
\theta\in[0,2\pi)
\right\},
$$

where $z_k\coloneqq-1+(2k+1)/K$ and $\rho_k\coloneqq\sqrt{1-z_k^2}$, for $k=0,\ldots,K-1$. Each circle is oriented by increasing $\theta$ and sampled at $m$ equally spaced angles $\theta_j=2\pi j/m$.

In these coordinates, the reflection in Theorem~\ref{thm::chiral_detection} is $\sigma_3=\operatorname{diag}(1,1,-1)$. On each $C_k$, it sends $\theta$ to $-\theta$, and hence $p_{k,j}$ to $p_{k,-j\bmod m}$. Thus the circle is preserved and its cyclic order is reversed.

The points $z_k$ are the midpoints of $K$ equal intervals in $[-1,1]$, giving equal-area bands on the sphere. As $K$ and $m$ increase, the sampled points form an equidistributed refinement of $S^2$, as required by Theorem~\ref{thm::completeness}. For $K=1$, this is the great circle orthogonal to $e_1$; three sampled points already give a non-trivial reversal, as discussed in Appendix~\ref{app:direction-ablation}.

\subsubsection{From the list of transforms to a vector}

The circle method returns the ordered values $\Phi(X)(w_{k,j})$. For \textsc{Circ-PHT}, we use the same persistence-landscape summary $\psi$ as above. For \textsc{Circ-ECT}, we sample the Euler characteristic curve on a fixed grid, and for \textsc{Circ-BCT}, the two Betti curves on the same grid. The resulting vectors are concatenated in scan order, with no pooling across directions.

If the scan uses $D=Km$ directions, the full construction requires about $2N+D$ directional computations. The total cost is $O((2N+D)(N\log N+|E|,\alpha(N)))$, or $O(N^2\log N+DN\log N)$ for molecular graphs with $|E|=O(N)$.

For \textsc{Circ-PHT}, \textsc{Circ-ECT}, and \textsc{Circ-BCT}, the weights $W_a,W_b$, the directional summaries, and the discretization parameters are fixed across all shapes and are not trained. \textsc{Circ-PHT}-L uses the same frame and circular scan, but replaces the fixed persistence-landscape readout with a learned DeepSets \citep{3294996.3295098} readout, which can be trained when labels from a downstream task are available.

\section{Experimental Setup}
\label{app:experimental-setup}

\subsection{Molecular retrieval}
\label{app:retrieval-metrics}

\paragraph{Datasets and filtering.}
  We use QM9-OR together with the BZR, COX2, and DHFR molecular graph
  datasets. The retrieval experiment is restricted to geometrically chiral
  base geometries. Since Table~\ref{tab:retrieval} withholds atom
  identities, a geometry $X=(G,x)$ with unlabelled bond graph $G$ counts as
  achiral whenever its mirror image can be superimposed on it by a proper
  rigid motion after relabelling the vertices by a graph automorphism (i.e., a bijective graph homomorphism from a graph to itself). We
  therefore compute
  \[
  \varepsilon(X)\coloneqq
  \min_{\pi\in\operatorname{Aut}(G)}\;\min_{R\in SO(3)}
  \frac{\operatorname{RMSD}\bigl(x,\;R\,Q\,\pi x\bigr)}{\operatorname{rms}(x)},
  \qquad Q=\operatorname{diag}(1,1,-1),
  \]
  where both point sets are centred, $\pi x$ permutes the vertex coordinates
  by $\pi$, the root-mean-square deviation is taken over the fixed vertex
  correspondence, $\operatorname{rms}(x)$ is the root-mean-square distance of
  the vertices from the centroid, and the inner minimum is the Kabsch
  alignment restricted to proper rotations ($\det R=+1$), so that a
  reflection can never perform the alignment. A base geometry is kept if
  $\varepsilon(X)>\tau$ with $\tau=10^{-3}$; the search over automorphisms
  stops as soon as one drives the residual below $\tau$. After filtering, the
  experiments retain 355 of the 405 BZR, 467 of the 467 COX2, and 750 of
  the 756 DHFR base molecules. For QM9-OR, the candidates are the molecules
  with a stereocentre and at least nine atoms, scanned in a fixed random
  order until 1,200 pass the filter; these 1,200 are used for the full
  baseline comparison in Table~\ref{tab:retrieval}.

Filtering and dataset splitting are performed at the level of the base
molecule, before reflection or rotation augmentation. We use five folds
grouped by base molecule. Consequently, no reflected copy or rotated pose
of a molecule assigned to the test fold occurs in the corresponding
training or validation folds. Table~\ref{tab:retrieval} reports fold~0.
Table~\ref{tab:retrieval-full} reports mAP for all methods on
fold~0; Table~\ref{tab:retrieval} shows a subset of these rows.

\paragraph{Reflection and rotation augmentation.}
For each retained base geometry $X$, we construct a reflected geometry
$QX$, where $Q\in O(3)$ has determinant $-1$. We then sample eight
properly rotated poses of each hand using elements of $SO(3)$. Thus each
base molecule contributes 16 poses: eight from $X$ and eight from $QX$.
The molecular adjacency graph is preserved by these transformations.

All methods in Table~\ref{tab:retrieval} receive the same
geometry-only information: the unlabelled adjacency graph and Cartesian
coordinates. Atom identities, atomic numbers, bond types or orders,
formal charges, and stereochemical annotations are withheld. For the
directional transforms, coordinates are translated to the common
centering convention before the directional filtration is evaluated.

\paragraph{Learned baselines.}
GIN-Topo and GIN-XYZ use the GIN architecture \citep{xu2019gin}. We
additionally compare against EGNN \citep{satorras2021egnn}, PaiNN
\citep{schutt2021painn}, GemNet-Q \citep{gasteiger2021gemnet}, GotenNet
\citep{aykent2025gotennet}, and EquiformerV2 \citep{liao2024equiformerv2}.
Neural $k$-Forms \citep{maggs2024simplicial}, PersLay
\citep{carriere2020perslay}, and DECT \citep{roell2024differentiable}
provide topological and geometric-topological comparisons, and ChiENN
\citep{gainski2023chienn} is a chirality-oriented geometric architecture.

\paragraph{Retrieval protocol.}
Every pose is used once as a query against all remaining test poses.
If $\mathcal{P}(q)$ denotes the seven remaining poses with the same base
identity and hand as query $q$, then a gallery item is relevant if and
only if it belongs to $\mathcal{P}(q)$. The eight poses of the opposite
hand of the same molecule and all poses of all other molecules are
non-relevant.

Hence each query has exactly seven relevant gallery items. This
definition deliberately treats the reflected hand as non-relevant: the
task asks whether a representation removes proper rotations without
identifying the two reflected geometries.

\paragraph{Metrics.}
For a query $q$, let $\mathcal{G}_q$ be the gallery with $q$
excluded, and let $\mathcal{P}(q)$ be its seven relevant poses.
We report mean average precision,
\[
\mathrm{AP}(q)=\frac{1}{7}\sum_{r=1}^{|\mathcal{G}_q|}
\mathrm{Prec}_q(r)\,
\mathbf{1}\{\text{item at rank }r\in\mathcal{P}(q)\},
\qquad
\mathrm{mAP}=\frac{1}{|\mathcal{Q}|}
\sum_{q\in\mathcal{Q}}\mathrm{AP}(q).
\]
A rotation-invariant descriptor that identifies the base molecule
but not its hand ties the seven relevant poses with the eight
opposite-hand poses. Under uniform ordering of these ties,
\[
\mathbb{E}[\mathrm{AP}]
=\frac{3}{7}+\frac{4}{105}H_{15}
\approx0.555,
\]
where $H_{15}$ is the fifteenth harmonic number. This reference
assumes that base-molecule identity is retained; losing that
information can reduce mAP further.

\paragraph{Directional baselines and circular descriptors.}
Lab-PHT, Lab-ECT, and Lab-BCT evaluate their directional transform at
fixed laboratory-frame directions. They therefore retain pose
dependence. Avg-PHT first averages the raw height function over
$SO(3)$; this average is zero, so the directional filtration collapses.
Canon-PHT instead chooses directions $O(3)$-equivariantly and evaluates
the transform only at those directions. This removes proper-rotation
dependence but also identifies reflected inputs.

The \textsc{Circ-*} descriptors use the proper-frame construction and
retain the order of the resulting directional scan.
\textsc{Circ-PHT} uses persistence diagrams followed by the fixed
persistence readout used throughout the controlled experiments.
\textsc{Circ-ECT} and \textsc{Circ-BCT} use the corresponding
directional Euler and Betti curves. \textsc{Circ-PHT}-L uses the same
proper-frame PHT construction but replaces the fixed persistence readout
with a learned directional readout. Tables~\ref{tab:retrieval} and~\ref{tab:retrieval-full}
use two great circles orthogonal to $e_1$ and $e_2$
in canonical coordinates, with $44$ equally spaced
directions per circle; the dependence on the
resolution of a single circle is examined in Table~\ref{tab:dirsweep}.

ChiENN reads handedness through the circular ordering of the neighbours around a directed bond. Under the geometry-only retrieval protocol, however, all initial node features are constant. Its sensitivity to reflection may therefore depend strongly on the extent to which message passing distinguishes the surrounding substituents.

For instance, a circular sequence of neighbour embeddings $(a,a,b)$ is equivalent to its reversal up to a cyclic shift, so the corresponding order-sensitive aggregation is unchanged by reversal. Repeated substituent embeddings can thus limit the local reflection sensitivity of ChiENN. A tetrahedral centre with four graph-distinguishable substituents occurs in 1,148 of the 1,200 QM9-OR molecules, in 95 of 355 for BZR, in 4 of 467 for COX2, and in 86 of 750 for DHFR. The substantially higher prevalence of such centres in QM9-OR may help explain ChiENN's stronger retrieval performance on this dataset.

\begin{table}[htbp]
\centering
\caption{\textbf{Geometry-only handedness retrieval.}
Mean average precision on fold~0. All methods receive the
unlabelled bond graph and 3D coordinates. Circular descriptors
use $88$ scan directions. The spherical baselines use the
specified direction counts; Sec.~3.5 and $S^2$-conv denote
our implementations of the proposed pooling
(Appendix~\ref{app:paik}).}
\label{tab:retrieval-full}
\small
\setlength{\tabcolsep}{5pt}
\begin{tabular}{@{}lcccc@{}}
\toprule
Method & QM9-OR & BZR & COX2 & DHFR \\
\midrule
\multicolumn{5}{@{}l}{\textit{Unlearned baselines}} \\
VR-PH & 0.554 & 0.554 & 0.558 & 0.553 \\
Lab-PHT & 0.056 & 0.046 & 0.019 & 0.033 \\
Lab-ECT & 0.043 & 0.042 & 0.016 & 0.029 \\
Lab-BCT & 0.051 & 0.045 & 0.017 & 0.034 \\
Canon-PHT & 0.551 & 0.552 & 0.552 & 0.556 \\
Avg-PHT & 0.004 & 0.012 & 0.009 & 0.006 \\
\midrule
\multicolumn{5}{@{}l}{\textit{Learned baselines}} \\
GIN-Topo & 0.552 & 0.541 & 0.534 & 0.545 \\
GIN-XYZ & 0.549 & 0.529 & 0.494 & 0.541 \\
EGNN & 0.557 & 0.548 & 0.545 & 0.552 \\
PaiNN & 0.552 & 0.550 & 0.551 & 0.554 \\
GemNet-Q & 0.554 & 0.552 & 0.552 & 0.554 \\
GotenNet & 0.557 & 0.546 & 0.558 & 0.558 \\
EquiformerV2 & \textbf{1.000} & 0.998 & \textbf{1.000} & 0.999 \\
Neural $k$-Forms & 0.534 & 0.333 & 0.214 & 0.422 \\
PersLay & 0.555 & 0.560 & 0.559 & 0.555 \\
DECT & 0.547 & 0.503 & 0.486 & 0.541 \\
ChiENN & 0.952 & 0.578 & 0.467 & 0.538 \\
Paik (2023), $12$ dirs. & 0.354 & 0.292 & 0.194 & 0.329 \\
Paik, Sec.~3.5, $12$ dirs. & 0.389 & 0.310 & 0.180 & 0.350 \\
Paik, $S^2$-conv, $12$ dirs. & 0.755 & 0.713 & 0.540 & 0.771 \\
Paik (2023), $492$ dirs. & 0.556 & 0.520 & 0.487 & 0.550 \\
Paik, Sec.~3.5, $492$ dirs. & \textbf{1.000} & 0.924 & 0.957 & 0.984 \\
Paik, $S^2$-conv, $492$ dirs. & \textbf{1.000} & 0.955 & 0.988 & 0.993 \\
\midrule
\multicolumn{5}{@{}l}{\textit{Circular descriptors}} \\
\textsc{Circ-BCT} & \textbf{1.000} & \textbf{1.000} & \textbf{1.000} & \textbf{1.000} \\
\textsc{Circ-ECT} & \textbf{1.000} & \textbf{1.000} & \textbf{1.000} & \textbf{1.000} \\
\textsc{Circ-PHT} & \textbf{1.000} & \textbf{1.000} & \textbf{1.000} & \textbf{1.000} \\
\textsc{Circ-PHT}-L & \textbf{1.000} & \textbf{1.000} & \textbf{1.000} & \textbf{1.000} \\
\bottomrule
\end{tabular}
\end{table}

\begin{table*}[ht]
\centering
\caption{\textbf{Minimum order-sensitive scan, full sweep.}
Retrieval mAP (fold~0) as the number of directions $D$ on one circle is
varied; the last column is the two-circle scan with $44$ directions per
circle used in Table~\ref{tab:retrieval}. \textsc{Circ-*} rows use the
proposed frame; Lab-* rows read the same transform in fixed laboratory
directions. Reflection of a single circular scan acts by
$k\mapsto-k\bmod D$, the identity for $D\leq2$. All four datasets use the
test poses of Table~\ref{tab:retrieval} (fold~0; for QM9-OR the
$1{,}200$-molecule selection of Appendix~\ref{app:retrieval-metrics}).
Every $1.000$ is \textbf{bolded}.}
\label{tab:dirsweep}
\setlength{\tabcolsep}{1.7pt}
\renewcommand{\arraystretch}{0.93}
\scriptsize
\begin{tabular*}{\textwidth}
{@{\extracolsep{\fill}} ll cccccccccccc @{}}
\toprule
& & \multicolumn{12}{c}{\textbf{Scan directions $D$}} \\
\cmidrule(l){3-14}
\textbf{Data} & \textbf{Readout} & $1$ & $2$ & $3$ & $4$ & $6$ & $8$ & $12$ & $16$ & $24$ & $32$ & $44$ & $88$ \\
\midrule
\multirow{6}{*}{BZR}
& \textsc{Circ-PHT}  & 0.553 & 0.557 & \textbf{1.000} & \textbf{1.000} & \textbf{1.000} & \textbf{1.000} & \textbf{1.000} & \textbf{1.000} & \textbf{1.000} & \textbf{1.000} & \textbf{1.000} & \textbf{1.000} \\
& Lab-PHT            & 0.039 & 0.052 & 0.041 & 0.044 & 0.041 & 0.043 & 0.043 & 0.043 & 0.043 & 0.043 & 0.043 & 0.046 \\
& \textsc{Circ-ECT}  & 0.548 & 0.555 & 0.994 & 0.975 & 0.994 & \textbf{1.000} & 0.994 & \textbf{1.000} & \textbf{1.000} & \textbf{1.000} & \textbf{1.000} & \textbf{1.000} \\
& Lab-ECT            & 0.024 & 0.034 & 0.031 & 0.031 & 0.035 & 0.035 & 0.037 & 0.037 & 0.038 & 0.038 & 0.038 & 0.042 \\
& \textsc{Circ-BCT}  & 0.548 & 0.555 & 0.994 & 0.975 & 0.994 & \textbf{1.000} & 0.994 & \textbf{1.000} & \textbf{1.000} & \textbf{1.000} & \textbf{1.000} & \textbf{1.000} \\
& Lab-BCT            & 0.029 & 0.040 & 0.034 & 0.036 & 0.039 & 0.040 & 0.042 & 0.042 & 0.043 & 0.043 & 0.043 & 0.045 \\
\cmidrule(l){1-14}
\multirow{6}{*}{COX2}
& \textsc{Circ-PHT}  & 0.555 & 0.552 & \textbf{1.000} & \textbf{1.000} & \textbf{1.000} & \textbf{1.000} & \textbf{1.000} & \textbf{1.000} & \textbf{1.000} & \textbf{1.000} & \textbf{1.000} & \textbf{1.000} \\
& Lab-PHT            & 0.021 & 0.027 & 0.019 & 0.022 & 0.019 & 0.020 & 0.019 & 0.019 & 0.019 & 0.019 & 0.019 & 0.019 \\
& \textsc{Circ-ECT}  & 0.517 & 0.539 & \textbf{1.000} & \textbf{1.000} & \textbf{1.000} & \textbf{1.000} & \textbf{1.000} & \textbf{1.000} & \textbf{1.000} & \textbf{1.000} & \textbf{1.000} & \textbf{1.000} \\
& Lab-ECT            & 0.014 & 0.017 & 0.014 & 0.015 & 0.015 & 0.015 & 0.015 & 0.015 & 0.015 & 0.015 & 0.015 & 0.016 \\
& \textsc{Circ-BCT}  & 0.517 & 0.539 & \textbf{1.000} & \textbf{1.000} & \textbf{1.000} & \textbf{1.000} & \textbf{1.000} & \textbf{1.000} & \textbf{1.000} & \textbf{1.000} & \textbf{1.000} & \textbf{1.000} \\
& Lab-BCT            & 0.015 & 0.019 & 0.016 & 0.016 & 0.016 & 0.015 & 0.016 & 0.016 & 0.016 & 0.016 & 0.016 & 0.017 \\
\cmidrule(l){1-14}
\multirow{6}{*}{DHFR}
& \textsc{Circ-PHT}  & 0.553 & 0.551 & \textbf{1.000} & \textbf{1.000} & \textbf{1.000} & \textbf{1.000} & \textbf{1.000} & \textbf{1.000} & \textbf{1.000} & \textbf{1.000} & \textbf{1.000} & \textbf{1.000} \\
& Lab-PHT            & 0.026 & 0.040 & 0.025 & 0.032 & 0.031 & 0.030 & 0.030 & 0.030 & 0.030 & 0.030 & 0.030 & 0.033 \\
& \textsc{Circ-ECT}  & 0.555 & 0.555 & 0.994 & 0.991 & 0.994 & 0.994 & 0.994 & 0.997 & 0.997 & \textbf{1.000} & \textbf{1.000} & \textbf{1.000} \\
& Lab-ECT            & 0.015 & 0.023 & 0.018 & 0.022 & 0.023 & 0.023 & 0.024 & 0.024 & 0.025 & 0.025 & 0.025 & 0.029 \\
& \textsc{Circ-BCT}  & 0.555 & 0.555 & 0.994 & 0.991 & 0.994 & 0.994 & 0.994 & 0.997 & 0.997 & \textbf{1.000} & \textbf{1.000} & \textbf{1.000} \\
& Lab-BCT            & 0.019 & 0.030 & 0.023 & 0.027 & 0.029 & 0.028 & 0.029 & 0.029 & 0.029 & 0.030 & 0.030 & 0.034 \\
\cmidrule(l){1-14}
\multirow{6}{*}{QM9-OR}
& \textsc{Circ-PHT}  & 0.555 & 0.552 & \textbf{1.000} & \textbf{1.000} & \textbf{1.000} & \textbf{1.000} & \textbf{1.000} & \textbf{1.000} & \textbf{1.000} & \textbf{1.000} & \textbf{1.000} & \textbf{1.000} \\ 
& Lab-PHT            & 0.037 & 0.052 & 0.043 & 0.050 & 0.051 & 0.052 & 0.053 & 0.052 & 0.053 & 0.052 & 0.052 & 0.056 \\
& \textsc{Circ-ECT}  & 0.534 & 0.555 & \textbf{1.000} & 0.994 & \textbf{1.000} & \textbf{1.000} & \textbf{1.000} & \textbf{1.000} & \textbf{1.000} & \textbf{1.000} & \textbf{1.000} & \textbf{1.000} \\
& Lab-ECT            & 0.023 & 0.029 & 0.027 & 0.031 & 0.032 & 0.034 & 0.035 & 0.037 & 0.038 & 0.039 & 0.039 & 0.043 \\
& \textsc{Circ-BCT}  & 0.534 & 0.555 & \textbf{1.000} & 0.994 & \textbf{1.000} & \textbf{1.000} & \textbf{1.000} & \textbf{1.000} & \textbf{1.000} & \textbf{1.000} & \textbf{1.000} & \textbf{1.000} \\
& Lab-BCT            & 0.026 & 0.035 & 0.032 & 0.038 & 0.039 & 0.041 & 0.043 & 0.045 & 0.046 & 0.047 & 0.048 & 0.051 \\
\bottomrule
\end{tabular*}
\end{table*}

\begin{table}[htbp]
\centering
\caption{\textbf{Directional readouts at matched resolution.}
Retrieval mAP on fold~0 with the transform-guided frame and
one circle. Betti curves and one-level persistence landscapes
have the same descriptor dimension.}
\label{tab:readout}
\small
\setlength{\tabcolsep}{5pt}
\begin{tabular}{@{}lrccc@{}}
\toprule
Readout & Dimension & BZR & COX2 & DHFR \\
\midrule
\multicolumn{5}{@{}l}{\textit{Three scan directions}} \\
Euler curves & 60 & 0.994 & 1.000 & 0.994 \\
Betti curves & 120 & 0.994 & 1.000 & 0.994 \\
Landscapes, one level & 120 & 1.000 & 1.000 & 1.000 \\
\addlinespace
\multicolumn{5}{@{}l}{\textit{Four scan directions}} \\
Euler curves & 80 & 0.975 & 1.000 & 0.991 \\
Betti curves & 160 & 0.975 & 1.000 & 0.991 \\
Landscapes, one level & 160 & 1.000 & 1.000 & 1.000 \\
\bottomrule
\end{tabular}
\end{table}

\begin{table*}[ht]
\centering
\caption{\textbf{Long-range chirality, all configurations.}
Balanced handedness accuracy as graph distance $d$ increases; chance is
$0.5$. The \textsc{Circ-*} descriptors are frozen. $L$ is the number
of EquiformerV2 message-passing layers. The first four EquiformerV2 rows
use the supplied bond graph; the radius rows rebuild the graph using
the stated cutoff. The \textsc{Circ-ECT}/\textsc{Circ-BCT} rows with
$D=176$, $352$, $704$ refine the scan to $D/88$ latitude circles of $88$
directions each (Appendix~\ref{app:implementation}); the other
\textsc{Circ-*} rows use the $88$-direction scan of
Table~\ref{tab:chigeom}. Best value per column \textbf{bolded}.}
\label{tab:chigeom-full}

\setlength{\tabcolsep}{2.7pt}
\renewcommand{\arraystretch}{0.94}
\scriptsize

\begin{tabular*}{\textwidth}
{@{\extracolsep{\fill}} l ccccccccc @{}}
\toprule
\textbf{Distance $d$ (bonds)}
& $1$ & $2$ & $3$ & $4$ & $5$ & $6$ & $7$ & $8$ & $9$ \\
\midrule
\textsc{Circ-PHT}
& \textbf{1.000} & \textbf{1.000} & \textbf{1.000} & \textbf{1.000} & \textbf{1.000} & \textbf{1.000} & \textbf{1.000} & \textbf{1.000} & \textbf{1.000} \\
\textsc{Circ-PHT}-L
& \textbf{1.000} & \textbf{1.000} & \textbf{1.000} & \textbf{1.000} & \textbf{1.000} & \textbf{1.000} & \textbf{1.000} & \textbf{1.000} & \textbf{1.000} \\
\textsc{Circ-BCT}
& 0.861 & 0.793 & \textbf{1.000} & 0.682 & 0.863 & 0.822 & \textbf{1.000} & 0.904 & 0.845 \\
\textsc{Circ-ECT}
& 0.861 & 0.793 & \textbf{1.000} & 0.682 & 0.863 & 0.822 & \textbf{1.000} & 0.904 & 0.845 \\
\textsc{Circ-ECT}, \textsc{Circ-BCT}, $D=176$
& 0.779 & 0.936 & \textbf{1.000} & 0.819 & 0.806 & 0.913 & \textbf{1.000} & 0.944 & 0.801 \\
\textsc{Circ-ECT}, \textsc{Circ-BCT}, $D=352$
& 0.977 & 0.917 & \textbf{1.000} & 0.943 & 0.958 & 0.914 & \textbf{1.000} & 0.955 & 0.959 \\
\textsc{Circ-ECT}, \textsc{Circ-BCT}, $D=704$
& \textbf{1.000} & 0.983 & \textbf{1.000} & 0.923 & 0.954 & 0.990 & \textbf{1.000} & 0.976 & 0.988 \\
\midrule
\textsc{Circ-PHT}, direction order pooled
& 0.509 & 0.494 & 0.496 & 0.501 & 0.504 & 0.486 & 0.504 & 0.509 & 0.492 \\
VR-PH
& 0.500 & 0.500 & 0.496 & 0.503 & 0.505 & 0.481 & 0.500 & 0.499 & 0.490 \\
\midrule
EquiformerV2, $L=3$
& \textbf{1.000} & \textbf{1.000} & \textbf{1.000} & 0.500 & 0.508 & 0.500 & 0.523 & 0.495 & 0.504 \\
EquiformerV2, $L=4$
& \textbf{1.000} & \textbf{1.000} & \textbf{1.000} & 0.498 & 0.495 & 0.500 & 0.511 & 0.499 & 0.498 \\
EquiformerV2, $L=5$
& \textbf{1.000} & \textbf{1.000} & \textbf{1.000} & 0.500 & 0.512 & 0.503 & 0.503 & 0.496 & 0.487 \\
EquiformerV2, $L=7$
& \textbf{1.000} & \textbf{1.000} & \textbf{1.000} & 0.507 & 0.500 & 0.499 & 0.507 & 0.501 & 0.503 \\
\midrule
EquiformerV2, $L=4$, $R=1.2\,\AA$
& \textbf{1.000} & \textbf{1.000} & \textbf{1.000} & 0.498 & 0.489 & 0.498 & 0.500 & 0.496 & 0.496 \\
EquiformerV2, $L=4$, $R=2.5\,\AA$
& \textbf{1.000} & \textbf{1.000} & \textbf{1.000} & \textbf{1.000} & \textbf{1.000} & \textbf{1.000} & 0.496 & 0.507 & 0.487 \\
EquiformerV2, $L=4$, $R=5\,\AA$
& \textbf{1.000} & \textbf{1.000} & \textbf{1.000} & \textbf{1.000} & \textbf{1.000} & \textbf{1.000} & \textbf{1.000} & \textbf{1.000} & \textbf{1.000} \\
\midrule
ChiENN
& 0.507 & 0.502 & 0.482 & 0.509 & 0.484 & 0.509 & 0.489 & 0.522 & 0.496 \\
\bottomrule
\end{tabular*}
\end{table*}

\subsection{Direction and readout ablations}
\label{app:direction-ablation}

For a single circle, reflection acts on the scan indices by
$k\mapsto-k\pmod D$. The action is trivial for $D=1,2$ and
first becomes non-trivial at $D=3$. Table~\ref{tab:dirsweep}
reports single-circle scans with $D=1$ to $44$ and the
$88$-direction two-circle scan. ECT and BCT agree at the
displayed precision, with non-monotone performance at some
of the tested resolutions.

For QM9-OR, the table uses $240$ test molecules and $3{,}840$
poses from the $1{,}200$-molecule cohort. A separate full-scale
run retained $80{,}811$ of $85{,}239$ eligible records, with
$16{,}163$ base molecules and $258{,}608$ poses in fold~0.
On that cohort, \textsc{Circ-PHT} reaches mAP $1.000$ at
$D=6$ ($0.99999$ at $D=4$). At $D=1$, ECT and BCT obtain
$0.213$ and $0.239$, respectively.

Table~\ref{tab:readout} holds the frame and directions fixed
while changing the directional readout. With three directions,
one landscape level attains mAP $1.000$ using $120$ scalar
coordinates. Betti curves have the same dimension and obtain
$0.994$ on BZR and DHFR.

\subsection{Long-range chirality}
\label{app:longrange}

\paragraph{Task.}
We use the noise-free long-range chirality task from Chi-Geometry
\citep{weaver2025chigeometrylibrarybenchmarkingchirality}. The task
contains a labelled centre whose R/S class depends on species placed at
a controlled graph distance $d$. We evaluate
\[
d\in\{1,2,\ldots,9\}.
\]
Increasing $d$ therefore moves the information required to determine the
label farther from the central site. Table~\ref{tab:chigeom-full}
reports every method at every distance; Table~\ref{tab:chigeom} in the
main text shows a subset of its rows.

The noise-free geometry by itself does not determine the class: the
species occupying the distant positions are part of the task. This
experiment is therefore different from the geometry-only retrieval
experiment of Section~\ref{sec:exp-results}.

\paragraph{Species encoding for the circular descriptors.}
For the circular descriptors, species information is incorporated by a
fixed radial lift. If $x_i\in\mathbb{R}^3$ is the coordinate of atom
$i$, $Z_i$ its atomic number, and $\bar{x}$ the molecular centroid, we
use
\[
x_i'
=
(x_i-\bar{x})
\left(
1+0.2\,\frac{Z_i}{118}
\right).
\]
The map is fixed before training and is used for every distance $d$.
It introduces no learned parameter. The directional transforms are
computed from the lifted geometry $X'=\{x_i'\}$.

\paragraph{Circular readouts.}
The main long-range experiment uses the same ordered
88-direction scan for \textsc{Circ-PHT}, \textsc{Circ-ECT}, and
\textsc{Circ-BCT}. The descriptors are computed once and then frozen.

\paragraph{Refining the ECT/BCT scan.}
The Euler and Betti curves count features at the $20$ grid levels, so they
are integer vectors, and the species lift moves an atom by at most
$0.03$--$0.06$ against a grid spacing of $0.27$. On the achiral templates of
this benchmark, a lifted molecule and its mirror image therefore often
produce the same integer descriptor along every direction of the
$88$-direction scan, and no deterministic read-out of that descriptor can correctly classify both members of such a mirror pair. At $D=88$, 19\%--61\% of the
test molecules are tied with their mirror image in this way, except at
$d=3$ and $d=7$, where no ties occur. A finer scan gives more directions along which a lifted atom can
cross a grid level. The four scans in Table~\ref{tab:chigeom-full} do not form a nested sequence of refinements, so the tied fraction is not monotone in $D$, but it falls from 19\%--61\% at $D=88$ to 0\%--14\% at $D=704$, and the \textsc{Circ-ECT}/\textsc{Circ-BCT} accuracy rises from $0.682$--$0.904$ to $0.923$--$1.000$ on these seven distances. This observation is qualitatively consistent with the motivation behind Theorem~\ref{thm::completeness}, although the theorem concerns exact directional transforms and does not directly apply to discretized readouts.

The persistence-landscape read-out uses the
exact birth and death heights rather than grid counts. At $D=88$, \textsc{Circ}-PHT achieves balanced accuracy
$1.000$ at all nine tested graph distances. For \textsc{Circ}-ECT and \textsc{Circ}-BCT, we observe no mirror ties after the species lift at $d=3$ or $d=7$. These results suggest that the coarse discretization of the Euler and Betti curves contributes to the observed performance gap.

For the fixed \textsc{Circ-PHT}, \textsc{Circ-ECT}, and
\textsc{Circ-BCT} rows in Table~\ref{tab:chigeom-full}, the R/S label
is read using logistic regression fitted on the training split.
\textsc{Circ-PHT}-L instead uses the pre-declared two-layer learned
readout on the same frozen directional representation. Hyperparameter
selection is performed on the validation split; test labels are used
only for the final evaluation.

The ``direction order pooled'' control starts from the same directional
PHT blocks but averages over the direction index before classification.
It therefore retains the per-direction ingredients while removing the
ordering that changes under reflection. VR-PH is computed from
reflection-invariant Euclidean distances and provides a second
reflection-blind control.

\paragraph{EquiformerV2 on the supplied bond graph.}
For the EquiformerV2 rows on the supplied bond graph in
Table~\ref{tab:chigeom-full}, the network receives the benchmark's
supplied bond graph. We verified the edge set used by the model against
the supplied graph. In this setting, one message-passing hop corresponds
to one bond, and after $L$ layers information can propagate through at
most $L$ graph hops. Here $L$ denotes model depth, i.e., the number of
message-passing/Transformer blocks, not a spherical-harmonic degree.

On this graph, every tested depth
\[
L\in\{3,4,5,7\}
\]
is perfect through $d=3$ and approximately at chance from $d=4$.
Increasing depth over this range therefore does not move the measured
transition.

\paragraph{Radius graphs.}
The radius rows in Table~\ref{tab:chigeom-full} change the graph itself.
Rather than supplying the bond graph, we rebuild the neighbourhood graph
from coordinates at radii
\[
R\in\{1.2,\,2.5,\,5.0\}\,\AA
\]
and train an $L=4$ EquiformerV2 on the resulting graph.
The $R=1.2\,\AA$ graph reproduces the bond-graph behaviour.
At $R=2.5\,\AA$, accuracy remains perfect through $d=6$ and falls to
chance at $d\geq7$. At $R=5\,\AA$, the model is perfect at every
tested distance.

Table~\ref{tab:retrieval} already shows that the architecture can
encode reflection-sensitive information; the radius experiment shows
that changing which atoms can directly interact changes the distance
over which the label can be recovered. The larger radius comes with a
correspondingly denser graph: at $R=2.5\,\AA$ the rebuilt graph has
$8.2\times$ the bond count at $d=6$ and $9.4\times$ at $d=9$; at
$R=5\,\AA$ it has $9.5\times$ and $14\times$.

\paragraph{ChiENN.}
ChiENN \citep{gainski2023chienn} is designed to read handedness from the
circular ordering of the neighbours of an atom. The centres in this
long-range task are three-armed. Consequently, every local neighbour
cycle used by ChiENN contains at most two members. A two-element
circular ordering is unchanged by reversal, so the mirrored inputs
produce the same local ordering information for the model. We verified
this directly at the input construction. ChiENN therefore remains at
chance throughout this benchmark for a reason distinct from the
finite-range effect measured for EquiformerV2.

\subsection{3DCS stereoisomer separation}
\label{app:3dcs}

The 3DCS benchmark \citep{wang2026dcs} contains $52{,}391$
stereochemically validated molecular conformers.
For each parent molecule, ES-AUC measures the separation
between embedding distances of conformers belonging to
the same stereoisomer and those belonging to different
stereoisomers.

We compute the circular descriptors from the molecular
coordinates and unlabelled bond graph without training.
We consider the transform-guided and PCA frames,
different scan resolutions, and the ordered and pooled
readouts.

We evaluate MACE \citep{batatia2022mace},
E3FP \citep{axen2017e3fp}, Mol-AE \citep{pmlr-v235-yang24al},
and UniMol \citep{zhou2023unimol} using the 3DCS evaluator.
MACE embeddings are available for $51{,}932$ conformers.
The ES-AUC results are reported in Table~\ref{tab:3dcs},
with additional conformer retrieval experiments in
Appendix~\ref{app:3dcs-controls}. Following clarification from Xi Wang, we recomputed the baseline ES-AUC scores using the corrected 3DCS evaluation procedure.

\subsection{Comparison with Paik (2023)}
\label{app:paik}

\citet{paik2023invariantrepresentationsembeddedsimplicial} is the closest
construction that starts, like ours, from a directional transform and aims at
rotation invariance. We evaluate it on the retrieval benchmark of
Section~\ref{sec:exp-results} in three variants: the released code, and two
implementations of the reflection-sensitive pooling that the paper proposes
in its Section~3.5 but does not implement. All three receive the same
unlabelled graphs and coordinates as the other rows of
Table~\ref{tab:retrieval-full}.

\paragraph{The directional field.}
For a shape $X$ and a direction $\nu\in S^2$ let
$F(X)(\nu)=\bigl(t\mapsto\chi(X^{\nu}_t)\bigr)$ be the Euler curve. Rotations
and reflections act on this field by $F(gX)=F(X)\circ g^{-1}$ for
$g\in O(3)$. Paik samples it at the $n$ vertices $\nu_1,\ldots,\nu_n$ of a
geodesic icosahedron of subdivision frequency $k$, $n=12+10(k^2-1)$, after
dividing the coordinates by their standard deviation, on $512$ equal bins
of $(-8,8)$; for a geometric graph,
$\chi(X^{\nu}_t)=\#\{i:\nu\cdot x_i\le t\}-\#\{\{a,b\}\in E:\max(\nu\cdot x_a,\nu\cdot x_b)\le t\}$.
The released model uses $k=7$, $n=492$.

\paragraph{Released model.}
Each curve $F(X)(\nu_j)\in\mathbb{R}^{512}$ passes through a one-dimensional
CNN (three convolutions with $128$ channels, kernel $5$, stride $2$) followed
by a maximum over the height axis, yielding a per-direction feature $h_j\in\mathbb{R}^{128}$. Two SGConv layers
\citep{wu2019simplifying} on the icosphere graph follow,
$H\mapsto\sigma\bigl(S^{39}HW\bigr)$ with
$S=D^{-1/2}(A+I)D^{-1/2}$, and the output is the average of the rows of $H$
followed by a linear map.
We use the released architecture with its final $\operatorname{Linear}(128,2)$
replaced by $\operatorname{Linear}(128,128)$, so that it produces an embedding
as every other learned row.

\paragraph{The proposed pooling (Section~3.5).}
For a field $f:S^2\to\mathbb{R}$ and a learnable filter $g:S^2\to\mathbb{R}$
the paper defines
\[
(f\star g)(R)=\int_{S^2}g(R^{-1}y)\,f(y)\,dy,\qquad
f\bullet g=\max_{R\in SO(3)}(f\star g)(R),
\]
to replace the final average pool. 

\paragraph{Implementation of the pooling.}
We compute $f\star g$ with the spherical Fourier
transform \citep{cohen2018spherical}: fields and filters are expanded in real
spherical harmonics up to degree $L$ ($L=1,3,5,8,10,10,10$ for
$n=12,42,92,162,252,362,492$), and the maximum over $SO(3)$ is taken on a
fixed grid of $8{,}688$ rotations. We evaluate two variants.
\emph{Sec.~3.5} approximates the proposed pooling operator with one scalar filter per
height bin, followed by a linear map to $\mathbb{R}^{128}$.
\emph{$S^2$-conv} uses $64$ filters $g_k:S^2\to\mathbb{R}^{512}$, i.e.\ one
spherical convolution layer with maximum pooling over $SO(3)$, followed by a
linear map to $\mathbb{R}^{128}$.

\paragraph{Protocol.}
All three variants are trained exactly as the other learned rows: supervised
contrastive loss over $y=(\text{base},\text{hand})$ with temperature $0.1$,
batches of $24$ base molecules $\times$ $2$ hands $\times$ $3$ poses, AdamW
(learning rate $3\cdot10^{-4}$, weight decay $10^{-5}$), $120$ epochs,
selection by validation mAP every $5$ epochs, test fold~$0$, output
dimension $128$. The models have $214{,}400$ (released), $127{,}616$
(Sec.~3.5) and $3{,}973{,}248$ ($S^2$-conv) trainable parameters. We also
report the symmetry residuals
$\lVert z(RX)-z(X)\rVert/\lVert z(X)\rVert$ and
$\lVert z(\sigma X)-z(X)\rVert/\lVert z(X)\rVert$ of the trained embedding $z$,
maximised over $12$ test molecules and a random $R\in SO(3)$.

\begin{table*}[ht]
\centering
\caption{\textbf{Handedness retrieval at a matched direction budget, $D=12$}
(mAP / P@1 / R@7, fold~0). Paik's rows sample the Euler curve at the $12$
vertices of the icosahedron, his coarsest grid; ours scan one oriented circle
with $12$ directions (the $D=12$ column of Table~\ref{tab:dirsweep}). The
rows marked $492$ dirs.\ are the same three models at the released resolution, and the
full sweep is in Table~\ref{tab:paik-dirs}. }
\label{tab:paik-d12}
\setlength{\tabcolsep}{2.1pt}
\renewcommand{\arraystretch}{0.96}
\footnotesize
\begin{tabular*}{\textwidth}
{@{\extracolsep{\fill}} l ccc ccc ccc ccc @{}}
\toprule
& \multicolumn{3}{c}{\textbf{QM9-OR}} & \multicolumn{3}{c}{\textbf{BZR}}
& \multicolumn{3}{c}{\textbf{COX2}} & \multicolumn{3}{c}{\textbf{DHFR}} \\
\cmidrule(lr){2-4}\cmidrule(lr){5-7}\cmidrule(lr){8-10}\cmidrule(l){11-13}
\textbf{Method} & mAP & P@1 & R@7 & mAP & P@1 & R@7 & mAP & P@1 & R@7 & mAP & P@1 & R@7 \\
\midrule
Paik (2023)
& 0.354 & 0.358 & 0.309
& 0.292 & 0.263 & 0.248
& 0.194 & 0.186 & 0.159
& 0.329 & 0.314 & 0.284
\\
Paik, Sec.~3.5
& 0.389 & 0.412 & 0.351
& 0.310 & 0.303 & 0.267
& 0.180 & 0.207 & 0.163
& 0.350 & 0.395 & 0.314
\\
Paik, $S^2$-conv
& 0.755 & 0.846 & 0.693
& 0.713 & 0.768 & 0.647
& 0.540 & 0.634 & 0.483
& 0.771 & 0.830 & 0.705
\\
\midrule
Paik (2023), $492$ dirs.
& 0.556 & 0.468 & 0.467
& 0.520 & 0.421 & 0.445
& 0.487 & 0.431 & 0.411
& 0.550 & 0.471 & 0.462
\\
Paik, Sec.~3.5, $492$ dirs.
& \textbf{1.000} & \textbf{1.000} & 0.999
& 0.924 & 0.916 & 0.901
& 0.957 & 0.964 & 0.938
& 0.984 & 0.987 & 0.975
\\
Paik, $S^2$-conv, $492$ dirs.
& \textbf{1.000} & \textbf{1.000} & \textbf{1.000}
& 0.955 & 0.947 & 0.943
& 0.988 & 0.991 & 0.982
& 0.993 & 0.991 & 0.991
\\
\midrule
\textsc{Circ-PHT}
& \textbf{1.000} & \textbf{1.000} & \textbf{1.000}
& \textbf{1.000} & \textbf{1.000} & \textbf{1.000}
& \textbf{1.000} & \textbf{1.000} & \textbf{1.000}
& \textbf{1.000} & \textbf{1.000} & \textbf{1.000}
\\
\textsc{Circ-ECT}
& \textbf{1.000} & \textbf{1.000} & \textbf{1.000}
& 0.994 & 0.992 & 0.992
& \textbf{1.000} & \textbf{1.000} & \textbf{1.000}
& 0.994 & 0.993 & 0.993
\\
\textsc{Circ-BCT}
& \textbf{1.000} & \textbf{1.000} & \textbf{1.000}
& 0.994 & 0.992 & 0.992
& \textbf{1.000} & \textbf{1.000} & \textbf{1.000}
& 0.994 & 0.993 & 0.993
\\
\bottomrule
\end{tabular*}
\end{table*}

\begin{table}[ht]
\centering
\caption{\textbf{Symmetry residuals of the Paik (2023) variants after
training} with 492 directions (rotation / reflection, maximum over $12$ test molecules). \textsc{Circ}-PHT is rotation-invariant by Theorem~4.4,
with an observed rotation residual of order $10^{-15}$. Retrieval scores are in
Table~\ref{tab:paik-d12}.}
\label{tab:paik-residuals}
\setlength{\tabcolsep}{3.5pt}
\renewcommand{\arraystretch}{0.96}
\footnotesize
\begin{tabular}{@{}lcccc@{}}
\toprule
 & \textbf{QM9-OR} & \textbf{BZR} & \textbf{COX2} & \textbf{DHFR} \\
\midrule
Paik (2023)       & $0.19$ / $3\cdot10^{-7}$ & $0.32$ / $4\cdot10^{-7}$ & $0.24$ / $4\cdot10^{-7}$ & $0.13$ / $3\cdot10^{-7}$ \\
Paik, Sec.~3.5    & $0.60$ / $1.07$ & $0.66$ / $1.39$ & $0.46$ / $1.15$ & $0.57$ / $0.95$ \\
Paik, $S^2$-conv  & $0.31$ / $1.12$ & $0.50$ / $1.48$ & $0.42$ / $1.33$ & $0.27$ / $1.50$ \\
\bottomrule
\end{tabular}
\end{table}

\begin{table}[!htbp]
\centering
\caption{\textbf{Directions needed by the Paik (2023) models} 
$D$ is the number of icosphere vertices at which the Euler curve is sampled,
with band limit $L=1,3,5,8,10,10,10$ for the two pooling rows; the released
model was run at $D=12$, $42$ and $492$. \textsc{Circ-PHT} reaches $1.000$ on
every dataset with $D=3$ directions on one circle (Table~\ref{tab:dirsweep}). Dashes denote untested resolutions.
}
\label{tab:paik-dirs}
\setlength{\tabcolsep}{3.5pt}
\renewcommand{\arraystretch}{0.94}
\footnotesize
\begin{tabular}{@{}llccccccc@{}}
\toprule
 & & \multicolumn{7}{c}{\textbf{Directions $D$}} \\
\cmidrule(l){3-9}
\textbf{Row} & \textbf{Data} & $12$ & $42$ & $92$ & $162$ & $252$ & $362$ & $492$ \\
\midrule
\multirow{4}{*}{Paik (2023)} & QM9-OR & 0.354 & 0.538 & -- & -- & -- & -- & 0.556 \\
 & BZR & 0.292 & 0.433 & -- & -- & -- & -- & 0.520 \\
 & COX2 & 0.194 & 0.369 & -- & -- & -- & -- & 0.487 \\
 & DHFR & 0.329 & 0.506 & -- & -- & -- & -- & 0.550 \\
\midrule
\multirow{4}{*}{Paik, Sec.~3.5} & QM9-OR & 0.389 & 0.821 & 0.982 & 0.995 & 0.999 & \textbf{1.000} & \textbf{1.000} \\
 & BZR & 0.310 & 0.642 & 0.832 & 0.871 & 0.899 & 0.919 & 0.924 \\
 & COX2 & 0.180 & 0.687 & 0.854 & 0.900 & 0.922 & 0.940 & 0.957 \\
 & DHFR & 0.350 & 0.737 & 0.926 & 0.954 & 0.968 & 0.976 & 0.984 \\
\midrule
\multirow{4}{*}{Paik, $S^2$-conv} & QM9-OR & 0.755 & 0.999 & \textbf{1.000} & \textbf{1.000} & \textbf{1.000} & \textbf{1.000} & \textbf{1.000} \\
 & BZR & 0.713 & 0.922 & 0.941 & 0.949 & 0.951 & 0.952 & 0.955 \\
 & COX2 & 0.540 & 0.968 & 0.985 & 0.980 & 0.982 & 0.987 & 0.988 \\
 & DHFR & 0.771 & 0.989 & 0.992 & 0.992 & 0.993 & 0.993 & 0.993 \\
\bottomrule
\end{tabular}
\end{table}

\paragraph{Results.}
With $12$ directions (Table~\ref{tab:paik-d12}), \textsc{Circ-PHT} is exact on all four datasets and \textsc{Circ-ECT} and
\textsc{Circ-BCT} reach $0.994$--$1.000$, while the three Paik variants stay between
$0.180$ and $0.771$. The released model stays near or below the reflection-blind reference ($0.487$--$0.556$ with $492$ directions), with a reflection residual of $3\cdot10^{-7}$ or $4 \cdot 10^{-7}$. Both implementations of the proposed pooling learn handedness ($0.924$--$1.000$),
but a random rotation still moves their embedding by $0.27$--$0.66$ of its
norm (Table~\ref{tab:paik-residuals}), against $10^{-15}$ for
\textsc{Circ-PHT}. On BZR, COX2 and DHFR neither variant reaches $1.000$ at
any sampled resolution up to $492$ directions; on QM9-OR they reach it with
$92$ ($S^2$-conv) and $362$ (Sec.~3.5) directions
(Table~\ref{tab:paik-dirs}). With 12 directions the scalar-filter variant falls below the reference (0.180--0.389), consistent with the
reflection-blindness of the idealized pooling operator at $L=1$ under exact maximization over $\mathrm{SO}(3)$. 

\textsc{Circ-PHT} reaches $1.000$ on all four datasets with three directions, without training.

\section{Additional Experiments}
\label{app:additional}

This appendix collects the experiments added after the reviews. They use the fold-0 test sets, the poses and the tie-aware retrieval metrics of Table~\ref{tab:retrieval} unless said otherwise. Throughout we use the implementation variant of transform-guided (TG) frame of Definition~\ref{def::trg_frame} and the PCA frame of Definition~\ref{def::pca_frame}.

\subsection{Robustness to Coordinate Noise}
\label{app:robustness}

\paragraph{Protocol.}
We add isotropic Gaussian noise of standard deviation $\sigma$
to the coordinates of each test pose and evaluate retrieval
against the clean gallery, following the protocol of
Table~\ref{tab:retrieval}. For BZR, COX2 and DHFR,
$\sigma\in\{0.01,0.02,0.05,0.1,0.2,0.5\}$\,\AA{}.
For QM9-OR, the noise levels are relative to the unit RMS
radius. The noise is drawn once per level, and the same
perturbed poses are used for all methods.

We compare the transform-guided and PCA frames of
Definitions~\ref{def::trg_frame} and~\ref{def::pca_frame},
using \textsc{Circ-PHT} with three and $88$ scan directions,
and \textsc{Circ-ECT} with $88$ scan directions.

\paragraph{Frame stability.}
Table~\ref{tab:frame-stability} reports the changes in
the frames induced by coordinate perturbations.
For the transform-guided frame, the selected pair of
vertices changes on $26$--$37\%$ of the poses from BZR,
COX2 and DHFR at $\sigma=0.01$\,\AA{}.
Although the median frame rotation is below $1^\circ$,
$7$--$15\%$ of the frames rotate by more than $10^\circ$.

At $\sigma=0.05$\,\AA{}, the fractions of frames rotating
by more than $10^\circ$ are $42.0\%$, $28.9\%$ and
$32.7\%$ for the transform-guided frame on BZR, COX2
and DHFR, respectively, compared with $2.6\%$,
$1.1\%$ and $3.1\%$ for PCA.
These results illustrate the distinction between local
continuity of the frame and robustness to perturbations
of finite magnitude.

We additionally measure the change in the descriptor
relative to its distance from the descriptor of its
mirror image. On BZR at $\sigma=0.05$\,\AA{}, the median
of this ratio is $0.359$ for the transform-guided frame
and $0.115$ for the PCA frame.

\paragraph{Retrieval under perturbations.}
With three scan directions, \textsc{Circ-PHT} using the
PCA frame obtains mAP $0.955$, $0.983$ and $0.968$ on
BZR, COX2 and DHFR at $\sigma=0.05$\,\AA{}, compared
with $0.662$, $0.644$ and $0.750$ for the transform-guided
frame (Table~\ref{tab:noise-query}).

Increasing the scan resolution improves retrieval under
noise, but does not remove the difference between the
two frames. On BZR at the same noise level, increasing
the number of directions from three to $88$ improves
mAP from $0.662$ to $0.704$ with the transform-guided
frame, and from $0.955$ to $0.964$ with PCA
(Table~\ref{tab:noise-query-more}).

Thus, the robustness of the resulting descriptor depends
on both the frame and the sampling resolution.

\begin{table*}[t]
\centering
\caption{\textbf{Handedness retrieval under coordinate noise, noisy query against the clean gallery} (mAP, fold~0). Isotropic Gaussian noise of standard deviation $\sigma$ is added to every coordinate of the query pose; the gallery is the clean test set. QM9-OR coordinates are stored at unit root-mean-square radius, so its noise is given relative to that radius; the TU sets are in \AA{} (root-mean-square radii $3.9$--$4.5$\,\AA). All rows use at most $12$ directions. Both \textsc{Circ}-PHT variants use three scan directions, while the Paik $S^2$-conv variant uses its coarsest grid, the 12 vertices of the icosahedron. Every $1.000$ is \textbf{bolded}.}
\label{tab:noise-query}
\setlength{\tabcolsep}{3pt}\renewcommand{\arraystretch}{0.92}\scriptsize
\begin{tabular*}{\textwidth}{@{\extracolsep{\fill}} l ccccccc@{}}
\toprule
\textbf{QM9-OR}, $\sigma/\mathrm{rms}$ & 0 & 0.0025 & 0.005 & 0.0125 & 0.025 & 0.05 & 0.125 \\
\midrule
\textsc{Circ-PHT}, TG frame, $D=3$ & \textbf{1.000} & 0.972 & 0.946 & 0.870 & 0.761 & 0.613 & 0.270 \\
\textsc{Circ-PHT}, PCA frame, $D=3$ & \textbf{1.000} & 0.989 & 0.982 & 0.962 & 0.924 & 0.835 & 0.413 \\
Paik, $S^2$-conv trained, $D=12$ & 0.755 & 0.752 & 0.749 & 0.722 & 0.631 & 0.396 & 0.079 \\
\bottomrule
\end{tabular*}
\vspace{3pt}
\begin{tabular*}{\textwidth}{@{\extracolsep{\fill}} l ccccccc@{}}
\toprule
\textbf{BZR}, $\sigma$ (\AA) & 0 & 0.01 & 0.02 & 0.05 & 0.1 & 0.2 & 0.5 \\
\midrule
\textsc{Circ-PHT}, TG frame, $D=3$ & \textbf{1.000} & 0.872 & 0.815 & 0.662 & 0.546 & 0.395 & 0.186 \\
\textsc{Circ-PHT}, PCA frame, $D=3$ & \textbf{1.000} & 0.991 & 0.979 & 0.955 & 0.901 & 0.844 & 0.498 \\
Paik, $S^2$-conv trained, $D=12$ & 0.713 & 0.710 & 0.708 & 0.683 & 0.602 & 0.405 & 0.107 \\
\bottomrule
\end{tabular*}
\vspace{3pt}
\begin{tabular*}{\textwidth}{@{\extracolsep{\fill}} l ccccccc@{}}
\toprule
\textbf{COX2}, $\sigma$ (\AA) & 0 & 0.01 & 0.02 & 0.05 & 0.1 & 0.2 & 0.5 \\
\midrule
\textsc{Circ-PHT}, TG frame, $D=3$ & \textbf{1.000} & 0.901 & 0.806 & 0.644 & 0.478 & 0.303 & 0.095 \\
\textsc{Circ-PHT}, PCA frame, $D=3$ & \textbf{1.000} & \textbf{1.000} & 0.996 & 0.983 & 0.955 & 0.833 & 0.418 \\
Paik, $S^2$-conv trained, $D=12$ & 0.540 & 0.541 & 0.534 & 0.491 & 0.385 & 0.205 & 0.046 \\
\bottomrule
\end{tabular*}
\vspace{3pt}
\begin{tabular*}{\textwidth}{@{\extracolsep{\fill}} l ccccccc@{}}
\toprule
\textbf{DHFR}, $\sigma$ (\AA) & 0 & 0.01 & 0.02 & 0.05 & 0.1 & 0.2 & 0.5 \\
\midrule
\textsc{Circ-PHT}, TG frame, $D=3$ & \textbf{1.000} & 0.926 & 0.866 & 0.750 & 0.586 & 0.403 & 0.154 \\
\textsc{Circ-PHT}, PCA frame, $D=3$ & \textbf{1.000} & 0.992 & 0.985 & 0.968 & 0.944 & 0.870 & 0.471 \\
Paik, $S^2$-conv trained, $D=12$ & 0.771 & 0.771 & 0.767 & 0.744 & 0.668 & 0.438 & 0.086 \\
\bottomrule
\end{tabular*}
\vspace{3pt}
\end{table*}
\begin{table*}[t]
\centering
\caption{\textbf{Handedness retrieval under coordinate noise with larger direction budgets} (mAP, fold~0, noisy query against the clean gallery; same noise as Table~\ref{tab:noise-query}). Our $88$-direction scan of Table~1 with both frames. Every $1.000$ is \textbf{bolded}.}
\label{tab:noise-query-more}
\setlength{\tabcolsep}{3pt}\renewcommand{\arraystretch}{0.92}\scriptsize
\begin{tabular*}{\textwidth}{@{\extracolsep{\fill}} l ccccccc@{}}
\toprule
\textbf{QM9-OR}, $\sigma/\mathrm{rms}$ & 0 & 0.0025 & 0.005 & 0.0125 & 0.025 & 0.05 & 0.125 \\
\midrule
\textsc{Circ-PHT}, TG frame, $D=88$ & \textbf{1.000} & 0.976 & 0.954 & 0.883 & 0.785 & 0.652 & 0.368 \\
\textsc{Circ-ECT}, TG frame, $D=88$ & \textbf{1.000} & 0.973 & 0.951 & 0.872 & 0.767 & 0.626 & 0.323 \\
\textsc{Circ-PHT}, PCA frame, $D=88$ & \textbf{1.000} & 0.991 & 0.984 & 0.964 & 0.929 & 0.862 & 0.655 \\
\textsc{Circ-ECT}, PCA frame, $D=88$ & \textbf{1.000} & 0.991 & 0.984 & 0.965 & 0.930 & 0.860 & 0.618 \\
\bottomrule
\end{tabular*}
\vspace{3pt}
\begin{tabular*}{\textwidth}{@{\extracolsep{\fill}} l ccccccc@{}}
\toprule
\textbf{BZR}, $\sigma$ (\AA) & 0 & 0.01 & 0.02 & 0.05 & 0.1 & 0.2 & 0.5 \\
\midrule
\textsc{Circ-PHT}, TG frame, $D=88$ & \textbf{1.000} & 0.887 & 0.846 & 0.704 & 0.595 & 0.456 & 0.258 \\
\textsc{Circ-ECT}, TG frame, $D=88$ & \textbf{1.000} & 0.875 & 0.827 & 0.673 & 0.570 & 0.423 & 0.161 \\
\textsc{Circ-PHT}, PCA frame, $D=88$ & \textbf{1.000} & 0.993 & 0.982 & 0.964 & 0.917 & 0.866 & 0.659 \\
\textsc{Circ-ECT}, PCA frame, $D=88$ & \textbf{1.000} & 0.989 & 0.982 & 0.962 & 0.910 & 0.848 & 0.508 \\
\bottomrule
\end{tabular*}
\vspace{3pt}
\begin{tabular*}{\textwidth}{@{\extracolsep{\fill}} l ccccccc@{}}
\toprule
\textbf{COX2}, $\sigma$ (\AA) & 0 & 0.01 & 0.02 & 0.05 & 0.1 & 0.2 & 0.5 \\
\midrule
\textsc{Circ-PHT}, TG frame, $D=88$ & \textbf{1.000} & 0.919 & 0.837 & 0.692 & 0.552 & 0.389 & 0.143 \\
\textsc{Circ-ECT}, TG frame, $D=88$ & \textbf{1.000} & 0.891 & 0.785 & 0.643 & 0.497 & 0.336 & 0.092 \\
\textsc{Circ-PHT}, PCA frame, $D=88$ & \textbf{1.000} & \textbf{1.000} & 0.998 & 0.988 & 0.965 & 0.906 & 0.604 \\
\textsc{Circ-ECT}, PCA frame, $D=88$ & \textbf{1.000} & \textbf{1.000} & 0.991 & 0.966 & 0.938 & 0.859 & 0.413 \\
\bottomrule
\end{tabular*}
\vspace{3pt}
\begin{tabular*}{\textwidth}{@{\extracolsep{\fill}} l ccccccc@{}}
\toprule
\textbf{DHFR}, $\sigma$ (\AA) & 0 & 0.01 & 0.02 & 0.05 & 0.1 & 0.2 & 0.5 \\
\midrule
\textsc{Circ-PHT}, TG frame, $D=88$ & \textbf{1.000} & 0.930 & 0.878 & 0.768 & 0.623 & 0.479 & 0.238 \\
\textsc{Circ-ECT}, TG frame, $D=88$ & \textbf{1.000} & 0.926 & 0.869 & 0.758 & 0.603 & 0.444 & 0.141 \\
\textsc{Circ-PHT}, PCA frame, $D=88$ & \textbf{1.000} & 0.994 & 0.987 & 0.971 & 0.948 & 0.891 & 0.708 \\
\textsc{Circ-ECT}, PCA frame, $D=88$ & \textbf{1.000} & 0.991 & 0.985 & 0.969 & 0.947 & 0.885 & 0.532 \\
\bottomrule
\end{tabular*}
\vspace{3pt}
\end{table*}

\begin{table*}[t]
\centering
\caption{\textbf{Frame stability under coordinate noise} (fold~0). Fraction of poses whose selected atom pair changes, fraction and median of the rotation between the clean and the noisy frame, for the transform-guided frame and the PCA frame; and the stability ratio $\rho$ (median over poses of the descriptor change divided by the distance to the mirror image's descriptor) of \textsc{Circ-PHT} at $D=3$ with each frame.}
\label{tab:frame-stability}
\setlength{\tabcolsep}{3pt}\renewcommand{\arraystretch}{0.92}\scriptsize
\begin{tabular*}{\textwidth}{@{\extracolsep{\fill}} l ccccccc@{}}
\toprule
\textbf{QM9-OR}, $\sigma/\mathrm{rms}$ & 0 & 0.0025 & 0.005 & 0.0125 & 0.025 & 0.05 & 0.125 \\
\midrule
TG frame: pair changes & 0.000 & 0.075 & 0.133 & 0.295 & 0.469 & 0.666 & 0.894 \\
TG frame: rotation $>10^\circ$ & 0.000 & 0.041 & 0.075 & 0.184 & 0.330 & 0.554 & 0.919 \\
TG frame: median rotation ($^\circ$) & 0.00 & 0.29 & 0.60 & 1.72 & 4.04 & 13.20 & 89.34 \\
PCA frame: rotation $>10^\circ$ & 0.000 & 0.015 & 0.023 & 0.052 & 0.108 & 0.246 & 0.651 \\
PCA frame: median rotation ($^\circ$) & 0.00 & 0.20 & 0.40 & 1.02 & 2.12 & 4.55 & 15.71 \\
$\rho$, TG frame & 0.000 & 0.016 & 0.033 & 0.092 & 0.215 & 0.541 & 1.062 \\
$\rho$, PCA frame & 0.000 & 0.022 & 0.044 & 0.110 & 0.219 & 0.438 & 1.074 \\
\bottomrule
\end{tabular*}
\vspace{3pt}
\begin{tabular*}{\textwidth}{@{\extracolsep{\fill}} l ccccccc@{}}
\toprule
\textbf{BZR}, $\sigma$ (\AA) & 0 & 0.01 & 0.02 & 0.05 & 0.1 & 0.2 & 0.5 \\
\midrule
TG frame: pair changes & 0.000 & 0.371 & 0.504 & 0.712 & 0.849 & 0.942 & 0.991 \\
TG frame: rotation $>10^\circ$ & 0.000 & 0.149 & 0.221 & 0.420 & 0.588 & 0.775 & 0.963 \\
TG frame: median rotation ($^\circ$) & 0.00 & 0.57 & 1.32 & 5.89 & 14.91 & 34.23 & 92.37 \\
PCA frame: rotation $>10^\circ$ & 0.000 & 0.004 & 0.010 & 0.026 & 0.063 & 0.106 & 0.332 \\
PCA frame: median rotation ($^\circ$) & 0.00 & 0.10 & 0.18 & 0.49 & 1.01 & 2.08 & 6.20 \\
$\rho$, TG frame & 0.000 & 0.035 & 0.080 & 0.359 & 0.714 & 0.925 & 1.177 \\
$\rho$, PCA frame & 0.000 & 0.023 & 0.047 & 0.115 & 0.223 & 0.428 & 1.029 \\
\bottomrule
\end{tabular*}
\vspace{3pt}
\begin{tabular*}{\textwidth}{@{\extracolsep{\fill}} l ccccccc@{}}
\toprule
\textbf{COX2}, $\sigma$ (\AA) & 0 & 0.01 & 0.02 & 0.05 & 0.1 & 0.2 & 0.5 \\
\midrule
TG frame: pair changes & 0.000 & 0.255 & 0.438 & 0.675 & 0.853 & 0.941 & 0.983 \\
TG frame: rotation $>10^\circ$ & 0.000 & 0.074 & 0.152 & 0.289 & 0.470 & 0.667 & 0.932 \\
TG frame: median rotation ($^\circ$) & 0.00 & 0.37 & 0.92 & 3.60 & 8.56 & 18.53 & 41.36 \\
PCA frame: rotation $>10^\circ$ & 0.000 & 0.000 & 0.003 & 0.011 & 0.019 & 0.047 & 0.159 \\
PCA frame: median rotation ($^\circ$) & 0.00 & 0.08 & 0.17 & 0.41 & 0.85 & 1.70 & 4.52 \\
$\rho$, TG frame & 0.000 & 0.034 & 0.077 & 0.231 & 0.499 & 0.739 & 1.223 \\
$\rho$, PCA frame & 0.000 & 0.032 & 0.063 & 0.154 & 0.293 & 0.561 & 1.294 \\
\bottomrule
\end{tabular*}
\vspace{3pt}
\begin{tabular*}{\textwidth}{@{\extracolsep{\fill}} l ccccccc@{}}
\toprule
\textbf{DHFR}, $\sigma$ (\AA) & 0 & 0.01 & 0.02 & 0.05 & 0.1 & 0.2 & 0.5 \\
\midrule
TG frame: pair changes & 0.000 & 0.278 & 0.402 & 0.622 & 0.815 & 0.925 & 0.990 \\
TG frame: rotation $>10^\circ$ & 0.000 & 0.090 & 0.166 & 0.327 & 0.535 & 0.770 & 0.955 \\
TG frame: median rotation ($^\circ$) & 0.00 & 0.40 & 0.95 & 3.48 & 12.52 & 38.66 & 92.52 \\
PCA frame: rotation $>10^\circ$ & 0.000 & 0.006 & 0.013 & 0.031 & 0.058 & 0.130 & 0.373 \\
PCA frame: median rotation ($^\circ$) & 0.00 & 0.09 & 0.17 & 0.45 & 0.90 & 1.96 & 6.08 \\
$\rho$, TG frame & 0.000 & 0.032 & 0.071 & 0.229 & 0.624 & 0.957 & 1.276 \\
$\rho$, PCA frame & 0.000 & 0.030 & 0.060 & 0.146 & 0.279 & 0.540 & 1.228 \\
\bottomrule
\end{tabular*}
\vspace{3pt}
\end{table*}

\subsection{Circular Structure as an Inductive Bias}
\label{app:learned}

\paragraph{Directional placement.}
We compare a three-point circular scan with the transform evaluated
directly at the three axes of the right-handed PCA frame.
Both use the same frame, directional transform and output dimension.
For the PHT, both arrangements attain mAP $1.000$ on the four clean
retrieval datasets. At $\sigma=0.05$\,\AA{}, the circular scan obtains
$0.955$, $0.983$ and $0.968$ on BZR, COX2 and DHFR, compared with
$0.948$, $0.963$ and $0.964$ for the PCA axes.
The difference is small on QM9-OR.

For the ECT, the three-point circle performs better than the three
axes on BZR and COX2, both without noise and across the tested
perturbations (Table~\ref{tab:ect-axes}).
The circular arrangement also provides an explicit reversal action
under reflection, as described in Appendix~\ref{app:implementation}.

\begin{table}[!htbp]
\centering
\caption{\textbf{Euler curves with three directions on BZR and COX2: three fixed axes against the three-point circle} (mAP, fold~0, PCA frame, noisy query against the clean gallery; noise in \AA). Same frame, read-out, number of directions and output size in both rows. The higher value of each pair is \textbf{bolded}.}
\label{tab:ect-axes}
\setlength{\tabcolsep}{4pt}\footnotesize
\begin{tabular}{llccccccc}
\toprule
 & $\sigma$ (\AA) & 0 & 0.01 & 0.02 & 0.05 & 0.1 & 0.2 & 0.5 \\
\midrule
BZR & ECT, three PCA axes & 0.956 & 0.949 & 0.935 & 0.904 & 0.836 & 0.721 & 0.213 \\
 & \textsc{Circ-ECT}, 3-point circle & \textbf{0.987} & \textbf{0.970} & \textbf{0.959} & \textbf{0.922} & \textbf{0.878} & \textbf{0.773} & \textbf{0.220} \\
\midrule
COX2 & ECT, three PCA axes & 0.972 & 0.960 & 0.944 & 0.899 & 0.840 & 0.588 & 0.125 \\
 & \textsc{Circ-ECT}, 3-point circle & \textbf{0.991} & \textbf{0.974} & \textbf{0.953} & \textbf{0.909} & \textbf{0.854} & \textbf{0.675} & \textbf{0.193} \\
\bottomrule
\end{tabular}
\end{table}
\paragraph{Learned readouts.}
Circular sampling gives a cyclic adjacency structure that can
be used by a convolutional readout. We compare two MLPs, one
on $12$ labelled directions and one on the flattened circular
scan, with a circular CNN on the scan. All use the
transform-guided frame, PHT landscapes, $12$ scan directions
and a $128$-dimensional output. The CNN uses two one-dimensional
convolutions with circular padding, kernel size $3$, and max
pooling over scan positions. Models are trained with the
supervised contrastive objective of the retrieval experiment.

\begin{table}[ht]
\centering
\caption{\textbf{Learned readouts.}
Retrieval mAP (fold~0, full training split, seed~0).
All models attain mAP $1.000$ without noise.
Noisy queries are evaluated against the clean gallery at
$\sigma=0.0125$ relative to the RMS radius for QM9-OR and
$\sigma=0.05$\,\AA{} for the other datasets.}
\label{tab:learned}
\small
\setlength{\tabcolsep}{4pt}
\begin{tabular}{lrcccc}
\toprule
Readout & Parameters & QM9-OR & BZR & COX2 & DHFR \\
\midrule
MLP, labelled directions
& 1,049,216 & 0.874 & 0.689 & 0.727 & 0.759 \\
MLP, circular scan
& 1,049,216 & 0.863 & 0.662 & 0.671 & 0.749 \\
Circular CNN
& 127,360 & \textbf{0.912} & \textbf{0.777}
& \textbf{0.751} & \textbf{0.818} \\
\bottomrule
\end{tabular}
\end{table}

The circular CNN performs better under the reported noise
levels with fewer parameters than either MLP. This comparison
illustrates the use of circular adjacency in a learned readout;
it does not isolate directional placement from architecture.

\subsection{Conformational Robustness}
\label{app:3dcs-controls}

\paragraph{Conformer retrieval.}
We query each eligible conformer against the remaining conformers,
taking those of the same stereoisomer as relevant.
The experiment contains $46{,}969$ queries across $9{,}737$
stereoisomers and $2{,}823$ parent molecules.
The transform-guided frame selects different vertex pairs
for $93\%$ of the evaluated same-stereoisomer conformer pairs.
Using PCA increases retrieval mAP from $0.367$ to $0.796$
with four directions, and from $0.424$ to $0.826$ with $88$
directions (Table~\ref{tab:3dcs-split}).

\paragraph{Scan ordering.}
For the four-direction PCA scan $(z_0,z_1,z_2,z_3)$,
we consider reversal averaging,
\[
\frac{1}{2}
\left[(z_0,z_1,z_2,z_3)+(z_0,z_3,z_2,z_1)\right],
\]
and mean pooling,
\[
\frac{1}{4}\sum_{j=0}^{3}z_j.
\]
Table~\ref{tab:3dcs-split} reports ES-AUC separately
for enantiomers and diastereomers, together with retrieval
on exact mirror images. The ordered descriptor obtains
mAP $1.000$, compared with $0.570$ and $0.572$ for the
two averaging schemes. Exact-mirror retrieval uses stable
sorting of distances, with ties resolved by storage order.

Lab-PHT obtains ES-AUC $0.987$ on the original coordinates
and $0.517$ after randomly rotating the conformers.

\begin{table}[htbp]
\centering
\caption{\textbf{Conformational robustness and scan ordering on 3DCS.}
Conformer mAP is macro-averaged over parents.
ES-AUC follows Table~\ref{tab:3dcs}, with subgroup scores
computed over $1690$ parents with enantiomer pairs and
$2000$ with diastereomer pairs.
Exact-mirror retrieval uses $1{,}000$ sampled conformers,
their mirrors and eight rotations per hand, with ties
resolved by storage order using a stable sort.
Dashes denote unreported results.}
\label{tab:3dcs-split}
\footnotesize
\setlength{\tabcolsep}{3pt}
\begin{tabular}{@{}lccccc@{}}
\toprule
Descriptor & Conformer & ES-AUC & Enant. & Diast. & Mirror \\
& mAP & & ES-AUC & ES-AUC & mAP \\
\midrule
\multicolumn{6}{@{}l}{\textit{\textsc{Circ-PHT}, TG frame}} \\
$4$ directions & 0.367 & 0.706 & 0.690 & 0.718 & -- \\
$88$ directions & 0.424 & 0.707 & 0.692 & 0.721 & -- \\
$88$ directions, mean pooled & 0.598 & 0.820 & 0.796 & 0.838 & -- \\
\midrule
\multicolumn{6}{@{}l}{\textit{\textsc{Circ-PHT}, PCA frame}} \\
$4$ directions & 0.796 & 0.902 & 0.894 & 0.905 & 1.000 \\
$88$ directions & 0.826 & 0.897 & 0.892 & 0.899 & -- \\
$4$ directions, reversal averaged & -- & 0.911 & 0.893 & 0.921 & 0.570 \\
$4$ directions, mean pooled & -- & 0.947 & 0.923 & 0.962 & 0.572 \\
\midrule
Mol-AE & 0.505 & 0.782 & 0.753 & 0.801 & -- \\
UniMol & 0.276 & 0.622 & 0.598 & 0.637 & -- \\
Lab-PHT, stored coordinates & 0.951 & 0.987 & -- & -- & -- \\
Lab-PHT, randomly rotated & 0.026 & 0.517 & 0.514 & 0.522 & -- \\
\bottomrule
\end{tabular}
\end{table}

\subsection{Time and memory}
\label{app:cost}

Table~\ref{tab:cost} reports runtime and memory on
geometric graphs with $N$ vertices and approximately
$1.2N$ edges. With the PCA frame and a fixed number of
directions, the theoretical complexity is $O(N\log N)$.
With three directions, the full construction takes
$1.4$\,ms at $N=40$ and $128$\,ms at $N=10{,}240$,
using one CPU core and $133$\,MB at the latter size.
The transform-guided frame requires up to $2N-1$
additional directional PHT evaluations, increasing
the complexity to $O(N^2\log N)$.
At $N=10{,}240$, Paik's model requires $0.23$\,s for
the Euler curves and $8$\,ms for the GPU forward pass,
while EquiformerV2 takes $0.73$\,s with $9.9$\,GB
of GPU memory.

\begin{table*}[!htbp]
\centering
\caption{\textbf{Time per shape in seconds, and peak memory in MB, against the number of vertices $N$} (molecule-like geometric graphs, $|E|\approx1.2N$). Ours, on one CPU core with the PCA frame, with every stage counted: building the complex from the bond list, the frame, and the scan with its landscape read-out; ``total'' is their sum for a scan of $D=3$ or $D=88$ directions. Baselines on one GPU, batch size one, median of five calls: the spherical model of Appendix~\ref{app:paik} ($492$ Euler curves on one CPU core plus a forward pass) and EquiformerV2 in the configuration of Table~\ref{tab:retrieval} (radius graph, cutoff $5$\,\AA, at most $50$ neighbours), with peak GPU memory. Both baselines need training.}
\label{tab:cost}
\setlength{\tabcolsep}{2pt}\renewcommand{\arraystretch}{0.95}\scriptsize
\begin{tabular*}{\textwidth}{@{\extracolsep{\fill}} r rrrrrr rrr rrr @{}}
\toprule
 & \multicolumn{6}{c}{\textbf{Circular transform, PCA frame (one CPU core)}} & \multicolumn{3}{c}{\textbf{Paik (2023), $492$ dirs}} & \multicolumn{3}{c}{\textbf{EquiformerV2}} \\
\cmidrule(lr){2-7}\cmidrule(lr){8-10}\cmidrule(l){11-13}
$N$ & complex & frame & scan, $D=3$ & \textbf{total, $D=3$} & total, $D=88$ & MB & ECT & forward & MB & edges & forward & MB \\
\midrule
40 & 0.0002 & 0.0003 & 0.0009 & 0.0014 & 0.0137 & 30 & 0.0020 & 0.0082 & 163 & 380 & 0.0226 & 73 \\
80 & 0.0003 & 0.0004 & 0.0013 & 0.0019 & 0.0243 & 30 & 0.0032 & 0.0083 & 163 & 688 & 0.0227 & 98 \\
160 & 0.0005 & 0.0004 & 0.0019 & 0.0028 & 0.0444 & 30 & 0.0033 & 0.0082 & 163 & 1552 & 0.0230 & 174 \\
320 & 0.0009 & 0.0005 & 0.0033 & 0.0047 & 0.0853 & 30 & 0.0050 & 0.0084 & 163 & 3710 & 0.0302 & 351 \\
640 & 0.0017 & 0.0004 & 0.0062 & 0.0083 & 0.168 & 31 & 0.0099 & 0.0085 & 163 & 6974 & 0.0475 & 627 \\
1280 & 0.0039 & 0.0006 & 0.0118 & 0.0163 & 0.335 & 34 & 0.0226 & 0.0085 & 163 & 14240 & 0.0879 & 1233 \\
2560 & 0.0076 & 0.0007 & 0.0205 & 0.0289 & 0.586 & 45 & 0.0509 & 0.0083 & 163 & 28448 & 0.1718 & 2421 \\
5120 & 0.0186 & 0.0011 & 0.0411 & 0.0607 & 1.199 & 78 & 0.1033 & 0.0082 & 163 & 59052 & 0.3605 & 4979 \\
10240 & 0.0398 & 0.0018 & 0.0864 & 0.128 & 2.500 & 133 & 0.2267 & 0.0082 & 163 & 118516 & 0.7334 & 9945 \\
\bottomrule
\end{tabular*}
\end{table*}

\end{document}